%% file: arxiv_main.tex
\documentclass[11pt]{article}

\usepackage[margin=1in]{geometry}
\usepackage[T1]{fontenc}
\usepackage{lmodern}
\usepackage{microtype}

\usepackage{graphicx}
\usepackage{array}
\usepackage{multirow}
\usepackage{amsmath,amssymb,amsfonts,amsthm}
\usepackage{mathtools}
\usepackage{mathrsfs}
\usepackage{xcolor}
\usepackage{booktabs}
\usepackage{rotating}
\usepackage{url}
\usepackage[round,authoryear]{natbib}

\makeatletter
\def\cline#1{\@cline#1\@nil}
\makeatother

\newcommand{\real}{I\!\!R}

\newcommand{\balpha}{\boldsymbol{\alpha}}
\newcommand{\btheta}{\boldsymbol{\theta}}
\newcommand{\bvartheta}{\boldsymbol{\vartheta}}

\newcommand{\bSigma}{\boldsymbol{\Sigma}}

\newcommand{\bpsi}{\boldsymbol{\psi}}

\newcommand{\bmu}{\boldsymbol{\mu}}

\newcommand{\bTheta}{\boldsymbol{\Theta}}
\newcommand{\bvarTheta}{\boldsymbol{\varTheta}}
\newcommand{\bOmega}{\boldsymbol{\Omega}}

\newcommand{\bB}{\boldsymbol{B}}

\newcommand{\bD}{\boldsymbol{D}}

\newcommand{\bG}{\boldsymbol{G}}

\newcommand{\bI}{\boldsymbol{I}}

\newcommand{\bA}{\boldsymbol{A}}

\newcommand{\bU}{\boldsymbol{U}}
\newcommand{\bx}{\boldsymbol{x}}
\newcommand{\bX}{\boldsymbol{X}}

\newcommand{\bzero}{\boldsymbol{0}}

\newcommand{\apprasym}{
 \mathrel{\ooalign{$\sim$\cr\kern+1.25pt\large $\colon$}}}

\providecommand{\fitwidth}[1]{%
  \resizebox{\ifdim\width>\linewidth\linewidth\else\width\fi}{!}{#1}}

\theoremstyle{plain}
\newtheorem{theorem}{Theorem}[section]
\newtheorem{proposition}[theorem]{Proposition}

\theoremstyle{remark}

\theoremstyle{definition}
\newtheorem{definition}[theorem]{Definition}

\def\E{\mbox{${\rm E}$}}
\def\Cov{\mbox{${\rm Cov}$}}
\def\Kurt{\mbox{${\rm Kurt}$}}

\begin{document}

\title{A doubly contaminated normal distribution and its finite mixture model}

\author{Xinshu Yi\textsuperscript{1} \and
Antonio Punzo\textsuperscript{2,*} \and
Volodymyr Melnykov\textsuperscript{1}\\[0.5em]
\small\textsuperscript{1} Department of Information Systems, Statistics, and Management Science,\\
\small Culverhouse College of Business, The University of Alabama, Tuscaloosa, Alabama, USA\\
\small\textsuperscript{2} Department of Economics and Business, University of Catania, Catania, Italy\\
\small\textsuperscript{*} Corresponding author: antonio.punzo@unict.it}
\date{}

\maketitle

\begin{abstract}
The multivariate normal distribution is a standard model for elliptical data, but heavy tails and atypical observations can affect inference and clustering. We introduce a doubly contaminated normal (DCN) distribution that combines a regular Gaussian component with components having deflated and inflated covariance matrices, thereby representing inliers and outliers relative to the regular mechanism. We derive its main properties, establish identifiability, and develop an ECM algorithm for maximum-likelihood estimation and an empirical information-matrix approximation. We then introduce a finite mixture model with DCN components (DCNM), establish a sufficient identifiability condition, and develop an ECM algorithm for estimation. Simulations investigate parameter recovery, model fit, model selection, clustering, and estimation uncertainty. Applications to energy-stock returns illustrate the identification of observations with different variability and of groups with distinct dependence structures.
\end{abstract}


\section{Introduction}\label{sect.intro}

The multivariate normal distribution is a standard model for data with
approximately elliptical contours and provides the basis for many model-based
clustering procedures~\citep{mclachlan2000finite,fraley2002model}. Its
analytical tractability and interpretable parameters make it particularly
attractive in multivariate applications. However, departures from normality,
including heavy tails and observations generated by mechanisms different from
the one assumed for the regular data, can affect statistical inference and
clustering results.

The multivariate $t$ distribution is a widely used heavy-tailed alternative
to the multivariate normal distribution. Its tail behavior is controlled by a
degrees-of-freedom parameter, and mixtures of multivariate $t$ distributions
have been extensively used in model-based clustering~\citep{andrews2012model}.

Another flexible alternative is the contaminated normal (CN) distribution,
which can be traced back to the general framework of contaminated
distributions introduced by~\citet{tukey1960survey}.
In its multivariate form, the density of the CN distribution can be written,
using for example the parameterization adopted by~\citet{farcomeni2020robust}, as
\begin{equation}
f_{\mathrm{CN}}(\bx;\bmu,\bSigma,\alpha,\eta)
=
(1-\alpha)f_{\mathrm N}(\bx;\bmu,\bSigma)
+
\alpha f_{\mathrm N}(\bx;\bmu,\eta\bSigma),
\label{eq:intro_CN}
\end{equation}
where $f_{\mathrm N}$ denotes the $p$-variate normal density, $\bmu$ is a
location vector, $\bSigma$ is the covariance matrix of the regular component,
and $\eta>1$ is a relative covariance multiplier. Thus, $\alpha\in(0,1)$ in \eqref{eq:intro_CN} is
the mixing proportion of the inflated component, which is interpreted as the
outlier component, whereas $1-\alpha$ is the mixing proportion of the regular
component. 
The definition of the two components is based on their relative
covariance structures, rather than on an assumption that the outlier component
must contain a minority of the observations. 
The inflated component has the same location as the regular component but a covariance matrix equal to
$\eta\bSigma$, and therefore accommodates observations with larger
variability relative to the regular Gaussian mechanism.
The CN distribution has been widely used as a component distribution in
robust model-based clustering, where it allows each cluster to accommodate
cluster-specific mild outliers~\citep{punzo2016parsimonious,
farcomeni2020robust}.

The interpretation of atypical observations is inherently relative to an
assumed data-generating mechanism. In robust data analysis, outliers are
commonly described as observations located in regions receiving low
probability under the assumed model, whereas inliers represent a complementary
form of contamination occurring in the central part of the distribution
\citep{farcomeni2015robust}. Studies specifically concerned with inlier
detection describe inliers as central observations that appear to have been
generated by a mechanism different from that generating the remaining data
\citep{akkaya2005robust,akkaya2008short,falkenhagen2019likelihood}. In
particular, an isolated observation close to the center need not be
suspicious; rather, a concentration of observations in the central region
may indicate that the assumed distribution does not adequately describe the
entire sample.

Following this model-based interpretation, we use the term atypical
for observations that are not adequately described by the distribution
assumed for the regular data. In the present setting, the regular mechanism
is represented by the normal distribution with mean vector $\bmu$ and covariance matrix $\bSigma$. 
An inlier is associated with a covariance matrix that is deflated relative to $\bSigma$, whereas an outlier is associated with a covariance matrix that is inflated relative to $\bSigma$. 
This provides an important flexibility of the DCN model: the labels inlier and
outlier are determined by the relative covariance structures of the
components, rather than by their mixing proportions. Consequently, neither
component is required \textit{a~priori} to contain a minority of the observations;
their prevalence is estimated through mixing proportions that are constrained
only to be positive and to sum to one.
A related but distinct notion of double contamination has recently been
developed for circular data. Following the terminology used in robust cluster
analysis~\citep[see, e.g.,][pp.~79--80]{ritter2015robust},
\citet{punzo2026modelling} distinguish between mild anomalies, which share the
main directional pattern of the reference distribution but have lower
concentration, and gross anomalies, which are represented by a circular-uniform
component and therefore do not exhibit a preferred direction.

The CN distribution can accommodate observations with inflated variability
but does not provide a corresponding component for observations that are more
concentrated than the regular distribution. We therefore introduce the
doubly contaminated normal (DCN) distribution, which combines a regular
Gaussian component with a deflated component and an inflated component.
Although this construction is related in spirit to the double-contamination
framework for circular data, the notions considered here are different.
Specifically, in the DCN model, inliers and outliers are defined relative to
the covariance matrix of the regular Gaussian component: inliers have
deflated covariance, whereas outliers have inflated covariance. All three
components share the same location vector $\bmu$, and their covariance
matrices are proportional to the regular covariance matrix. The resulting
model provides a likelihood-based representation of both types of atypical
observations without defining them through their mixing proportions.

We further use DCN distributions as components of a finite mixture model,
which we call the doubly contaminated normal mixture (DCNM). The outer
mixture components accommodate heterogeneity in the location, covariance, and
prevalence of atypical observations, whereas the three Gaussian subcomponents
within each DCN component describe regular, inlier, and outlier behavior
relative to the corresponding cluster-specific regular distribution.
This construction is related to multi-layer and mixture-of-mixtures models,
in which a group may itself be represented by a mixture of lower-level
components~\citep{li2005clustering,dizio2007mixture}. Such models also
highlight the distinction between the number of mixture components needed to
represent a density and the number of substantive groups in the data
\citep{baudry2010combining}. The DCNM formulation incorporates restrictions
that preserve the interpretation of the outer components and allow its
identifiability properties to be studied.

The main contributions of this paper are developed in the following sections.
Section~\ref{sect.meth} introduces the DCN distribution and derives several of
its properties, including its hierarchical and stochastic representations and
moments of practical interest. Section~\ref{sect.ML} discusses
identifiability, presents maximum-likelihood (ML) estimation via an ECM
algorithm, and introduces the empirical information-matrix approach for
assessing the variability of the estimates. Section~\ref{sect.DCN-mixture}
develops the finite mixture model with DCN components (DCNM). Building on the
analysis of the single DCN distribution, this section establishes a sufficient
condition for identifiability of the DCNM up to label switching and presents
the corresponding ECM algorithm and standard-error approximation. The
behavior of the proposed models is investigated through simulation studies in
Section~\ref{sect.sim} and through two applications to daily stock returns
from the energy sector in Section~\ref{sect.application}. Finally,
Section~\ref{sect.disc} concludes the paper and discusses possible directions
for future work.

Detailed proofs of the main theoretical results are provided in \appendixname~\ref{supp.tech}; that appendix also contains the technical details of the empirical information-matrix construction.
Additional results for the DCN and DCNM simulations are reported in Appendices~\ref{supp.dcn} and~\ref{supp.dcnm}, respectively. 
The comparison with normal and contaminated normal mixtures is given in \appendixname~\ref{sect.sim.comp}.

\section{The doubly contaminated normal distribution}\label{sect.meth}

In this section, we introduce the doubly contaminated normal (DCN) distribution, which serves as the building block for the finite mixture model developed in Section~\ref{sect.DCN-mixture}.
Section~\ref{sect.DCN} introduces its probability density function (pdf), whereas Section~\ref{subsec:DCN-hierarchical} presents equivalent hierarchical and stochastic representations and establishes the connection between the DCN distribution and the family of multivariate normal scale mixtures.
Section~\ref{subsec:Interpretation of the model parameters} discusses the interpretation of the model parameters, while Section~\ref{sect.prop} derives moments of practical interest.

\subsection{Probability density function}\label{sect.DCN}


Let $\mathcal{J}=\{\mathrm{I},\mathrm{R},\mathrm{O}\}$ denote the set of labels associated with the inlier, regular, and outlier components of the model, respectively. 
Definition~\ref{def:DCN-pdf} introduces the pdf of the DCN distribution.
\begin{definition}[DCN: probability density function]
\label{def:DCN-pdf}
A random vector $\bX\in\real^p$ is said to follow a doubly contaminated normal (DCN) distribution with location vector $\bmu$, baseline covariance matrix $\bSigma$, mixing proportions $\balpha=(\alpha_{\mathrm{I}},\alpha_{\mathrm{R}},\alpha_{\mathrm{O}})$, and relative covariance multipliers $\boldsymbol{\eta}=(\eta_{\mathrm{I}},\eta_{\mathrm{R}},\eta_{\mathrm{O}})$, denoted by $\bX\sim\mathcal{DCN}_p(\bmu,\bSigma,\balpha,\boldsymbol{\eta})$, if its pdf is
\begin{equation}
f_{\mathrm{DCN}}(\bx;\btheta)=\sum_{j\in\mathcal{J}}\alpha_j f_{\mathrm{N}}(\bx;\bmu,\eta_j\bSigma),
\label{eq.dcn_pdf}
\end{equation}
where $f_{\mathrm{N}}(\cdot;\bmu,\bSigma)$ denotes the $p$-variate normal pdf with mean vector $\bmu$ and covariance matrix $\bSigma$, and $\btheta$ denotes the vector of free parameters. The mixing proportions satisfy $\alpha_j>0$ for $j\in\mathcal{J}$ and $\sum_{j\in\mathcal{J}}\alpha_j=1$, whereas the relative covariance multipliers satisfy $0<\eta_{\mathrm{I}}<\eta_{\mathrm{R}}=1<\eta_{\mathrm{O}}$.
\end{definition}
Definition~\ref{def:DCN-pdf} provides an indexed representation of the pdf that is convenient for deriving general results for the three components.
For subsequent developments, it is also useful to express the pdf in~\eqref{eq.dcn_pdf} in the following equivalent compact form:
\begin{equation}
f_{\mathrm{DCN}}(\bx;\btheta)
=
\alpha_{\mathrm{I}}f_{\mathrm{N}}(\bx;\bmu,\eta_{\mathrm{I}}\bSigma)
+(1-\alpha_{\mathrm{I}}-\alpha_{\mathrm{O}})f_{\mathrm{N}}(\bx;\bmu,\bSigma)
+\alpha_{\mathrm{O}}f_{\mathrm{N}}(\bx;\bmu,\eta_{\mathrm{O}}\bSigma),
\label{eq.dcn_pdf_compact}
\end{equation}
where $\alpha_{\mathrm{I}}>0$, $\alpha_{\mathrm{O}}>0$, $\alpha_{\mathrm{I}}+\alpha_{\mathrm{O}}<1$, $\eta_{\mathrm{I}}\in(0,1)$, and $\eta_{\mathrm{O}}>1$.
This representation eliminates $\alpha_{\mathrm{R}}$ through the constraint $\alpha_{\mathrm{R}}=1-\alpha_{\mathrm{I}}-\alpha_{\mathrm{O}}$ and uses $\eta_{\mathrm{R}}=1$.
This parameterization clarifies that the vector of free parameters is $\btheta=(\bmu,\bSigma,\alpha_{\mathrm{I}},\alpha_{\mathrm{O}},\eta_{\mathrm{I}},\eta_{\mathrm{O}})$.

\subsection{Hierarchical and stochastic representations}\label{subsec:DCN-hierarchical}


The pdf in~\eqref{eq.dcn_pdf} admits the following hierarchical representation.
\begin{definition}[DCN: Hierarchical representation]
\label{def:DCN-hierarchical}
A random vector
$\bX\sim\mathcal{DCN}_p(\bmu,\bSigma,\balpha,\boldsymbol{\eta})$
admits the following hierarchical representation:
\begin{align}
S &\sim \operatorname{Categorical}(\balpha),\label{eq:S}\\
\bX\mid(S=j) &\sim \mathcal{N}_p(\bmu,\eta_j\bSigma),
\qquad j\in\mathcal{J},\nonumber
\end{align}
where $S$ is a latent categorical variable taking values in
$\mathcal{J}=\{\mathrm{I},\mathrm{R},\mathrm{O}\}$, with
$\Pr(S=j)=\alpha_j$ for $j\in\mathcal{J}$.
\end{definition}
According to Definition~\ref{def:DCN-hierarchical}, the data-generating process first selects a component label $S$ according to the probability vector $\balpha$ and then generates $\bX$ from the corresponding multivariate normal distribution.
Marginalizing over the latent variable $S$ gives the pdf in~\eqref{eq.dcn_pdf}.

To facilitate the derivation of the ECM algorithm presented in Section~\ref{subsec:DCN-EM}, Definition~\ref{def:DCN-indicator} provides an equivalent hierarchical representation based on component indicators.
Here and below, $\mathbf{1}_{\{A\}}$ denotes the indicator function of an event $A$, taking the value one if $A$ occurs and zero otherwise.
\begin{definition}[DCN: Indicator-vector hierarchical representation]
\label{def:DCN-indicator}
A random vector
\[
\bX\sim\mathcal{DCN}_p(\bmu,\bSigma,\balpha,\boldsymbol{\eta})
\]
admits the following indicator-vector hierarchical representation.
Let $\bD=(D_j)_{j\in\mathcal{J}}$ be the one-hot indicator vector
associated with the latent component label $S$, where $D_j=\mathbf{1}_{\{S=j\}}$.
Then,
\begin{align*}
\bD
&\sim \operatorname{Multinomial}(1,\balpha),
\\
\bX\mid(D_j=1)
&\sim \mathcal{N}_p(\bmu,\eta_j\bSigma),
\qquad
j\in\mathcal{J},
\end{align*}
where $\mathcal{J}=\{\mathrm{I},\mathrm{R},\mathrm{O}\}$ and
$\Pr(D_j=1)=\alpha_j$ for $j\in\mathcal{J}$.
\end{definition}
The categorical and indicator-vector representations in Definitions~\ref{def:DCN-hierarchical} and \ref{def:DCN-indicator} are equivalent because $D_j=1$ if and only if $S=j$.

A random vector $\bX\sim\mathcal{DCN}_p(\bmu,\bSigma,\balpha,\boldsymbol{\eta})$ also admits the following stochastic representation.
\begin{definition}[DCN: Stochastic representation]
\label{def:DCN-stochastic}
Let $\bU\sim\mathcal{N}_p(\bzero,\bI_p)$ be independent of $S$ defined in \eqref{eq:S}.
Then, $\bX\sim\mathcal{DCN}_p(\bmu,\bSigma,\balpha,\boldsymbol{\eta})$ can be represented as
\begin{equation*}
\bX
=
\bmu+
\sqrt{\eta_S}\,\bSigma^{1/2}\bU,
\end{equation*}
where $\bSigma^{1/2}$ denotes the symmetric positive-definite square root of $\bSigma$.
\end{definition}

\subsection{Multivariate normal scale mixture representation}\label{subsubsec:DCN-MNSM}


The DCN distribution can also be interpreted as a discrete normal scale mixture.
Normal scale mixtures, as defined in Definition~\ref{def:MNSM}, are obtained by mixing multivariate normal distributions with a common location vector $\bmu$ and covariance matrices of the form $w\bSigma$, where $\bSigma$ is a positive-definite baseline matrix and $w>0$ is a scalar mixing variable \citep{efron1978broad,lee2019scalemixture,punzobagnato2022mss,punzobagnato2022dsnm}.
\begin{definition}[Normal scale mixture]
\label{def:MNSM}
Let $W$ be a positive random variable with probability distribution $G_W$ on $(0,\infty)$.
A random vector $\bX$ is said to follow a normal scale mixture (NSM) if, conditionally on $W=w$,
\begin{equation*}
\bX\mid(W=w)
\sim
\mathcal{N}_p(\bmu,w\bSigma),
\qquad w>0.
\end{equation*}
The corresponding pdf is
\begin{equation*}
f_{\mathrm{NSM}}(\bx;\bmu,\bSigma,G_W)
=
\int_{(0,\infty)}
f_{\mathrm{N}}(\bx;\bmu,w\bSigma)
\,\mathrm{d}G_W(w).
\end{equation*}
Equivalently, if $\bU\sim\mathcal{N}_p(\bzero,\bI_p)$ is independent of $W$,
then
\begin{equation*}
\bX
=
\bmu+\sqrt{W}\,\bSigma^{1/2}\bU.
\end{equation*}
\end{definition}

The DCN distribution is obtained by choosing a discrete mixing variable $W$
with support $\{\eta_{\mathrm{I}},1,\eta_{\mathrm{O}}\}$ and probability mass
function
\begin{equation}
\Pr(W=\eta_j)=\alpha_j,
\qquad
j\in\mathcal{J}=\{\mathrm{I},\mathrm{R},\mathrm{O}\},
\qquad
\eta_{\mathrm{R}}=1.
\label{eq:DCN-MNSM-mixing-variable}
\end{equation}
Indeed, conditionally on $W=\eta_j$,
$
\bX\mid(W=\eta_j)
\sim
\mathcal{N}_p(\bmu,\eta_j\bSigma)
$.
Therefore, integrating out $W$ gives
\begin{equation*}
f_{\mathrm{MNSM}}(\bx;\bmu,\bSigma,G_W)
=
\sum_{j\in\mathcal{J}}
\Pr(W=\eta_j)
f_{\mathrm{N}}(\bx;\bmu,\eta_j\bSigma)
=
\sum_{j\in\mathcal{J}}
\alpha_j
f_{\mathrm{N}}(\bx;\bmu,\eta_j\bSigma)
=
f_{\mathrm{DCN}}(\bx;\btheta).
\end{equation*}
Thus, the DCN distribution is a three-point discrete member of the NSM family.
The inlier, regular, and outlier components correspond respectively to the support points $\eta_{\mathrm{I}}<1$, $1$, and $\eta_{\mathrm{O}}>1$ of the mixing variable $W$.

\subsection{Interpretation of the model parameters}\label{subsec:Interpretation of the model parameters}


In Definition~\ref{def:DCN-pdf}, the parameters $\alpha_{\mathrm I}$, $\alpha_{\mathrm R}$, and $\alpha_{\mathrm O}$ are the
mixing proportions associated with the inlier, regular, and outlier
components, respectively. Equivalently, they are the probabilities that the
component label $S$ takes the values $\mathrm I$, $\mathrm R$, and
$\mathrm O$. The matrix $\bSigma$ is the covariance matrix of the regular
component.

The parameters $\eta_{\mathrm I}$ and $\eta_{\mathrm O}$ are dimensionless
relative covariance multipliers that determine the covariance matrices of the
inlier and outlier components relative to that of the regular component.
Specifically,
\begin{equation*}
\operatorname{Cov}(\bX\mid S=\mathrm{I})
=
\eta_{\mathrm{I}}\bSigma,
\quad
\operatorname{Cov}(\bX\mid S=\mathrm{R})
=
\bSigma,
\quad\text{and}\quad
\operatorname{Cov}(\bX\mid S=\mathrm{O})
=
\eta_{\mathrm{O}}\bSigma.
\label{eq:DCN_conditional_covariances}
\end{equation*}
Because $\eta_{\mathrm R}=1$ fixes the regular component as the reference
level, $\eta_{\mathrm I}$ and $\eta_{\mathrm O}$ can also be interpreted as
dimensionless covariance indices relative to
$\operatorname{Cov}(\bX\mid S=\mathrm R)=\bSigma$. Thus,
$\eta_{\mathrm I}$ represents the fraction of the regular covariance retained
by the inlier component, whereas $\eta_{\mathrm O}$ measures how many times
the regular covariance is inflated in the outlier component.
For example, $\eta_{\mathrm I}=0.3$ means that the covariance matrix of the
inlier component is $30\%$ of the regular covariance matrix, whereas
$\eta_{\mathrm O}=5$ means that the covariance matrix of the outlier
component is five times the regular covariance matrix. Because the multipliers
act on covariance matrices, the corresponding standard deviations are scaled
by $\sqrt{\eta_{\mathrm I}}$ and $\sqrt{\eta_{\mathrm O}}$, respectively.
The constraint $\eta_{\mathrm R}=1$ anchors the regular component, whereas
the constraints $\eta_{\mathrm I}<1<\eta_{\mathrm O}$ distinguish the inlier
and outlier components through covariance deflation and inflation,
respectively. Consequently, these parameters describe the relative covariance
structure of the components rather than their prevalence, which is determined
separately by the mixing proportions.

Therefore, a practical advantage of the DCN model is that, beyond the
location vector $\bmu$ and the regular covariance matrix $\bSigma$, its
additional parameters have a direct interpretation in terms of the prevalence
and relative covariance of the inlier, regular, and outlier components. This
provides a transparent distinction between the prevalence of each type of
observation and its covariance relative to the regular component.

\subsection{Moments of practical interest}\label{sect.prop}


Although the compact pdf representation in~\eqref{eq.dcn_pdf_compact} is useful for displaying the free parameters, the indexed representation in~\eqref{eq.dcn_pdf} is more convenient for deriving general distributional properties.
Accordingly, we use the indexed representation throughout this section, with
$\eta_{\mathrm{R}}=1$ and
$\alpha_{\mathrm{R}}=1-\alpha_{\mathrm{I}}-\alpha_{\mathrm{O}}$ understood.
This notation does not define a different parameterization, but is only a
convenient way of treating the three components uniformly.

Let $\bX\sim\mathcal{DCN}_p(\bmu,\bSigma,\balpha,\boldsymbol{\eta})$, and let
$W$ denote the three-point mixing variable defined in
\eqref{eq:DCN-MNSM-mixing-variable}.
For $r\in\{1,2\}$, define
\begin{equation*}
\nu_r
=
\E(W^r)
=
\sum_{j\in\mathcal{J}}\alpha_j\eta_j^r
=
\alpha_{\mathrm{I}}\eta_{\mathrm{I}}^r
+
\alpha_{\mathrm{R}}
+
\alpha_{\mathrm{O}}\eta_{\mathrm{O}}^r
=
\alpha_{\mathrm{I}}\eta_{\mathrm{I}}^r
+
\left(1-\alpha_{\mathrm{I}}-\alpha_{\mathrm{O}}\right)
+
\alpha_{\mathrm{O}}\eta_{\mathrm{O}}^r.
\end{equation*}
Moreover, for notational convenience, let $\bOmega=\Cov(\bX)$.
Since $W$ has finite support and the conditional distribution of $\bX$ given
$W$ is multivariate normal, the expectation below is finite.
We use Mardia's population multivariate kurtosis in its non-excess form
\citep{mardia1970measures}, defined by
\begin{equation}
\Kurt(\bX)
=
\E\left[
\left\{
(\bX-\E(\bX))^\top
\bOmega^{-1}
(\bX-\E(\bX))
\right\}^{2}
\right].
\label{eq:DCN_kurtosis_definition}
\end{equation}
\begin{proposition}[DCN: Mean, covariance matrix, and multivariate kurtosis]
\label{prop:DCN-moments}
The mean and covariance matrix of $\bX\sim\mathcal{DCN}_p(\bmu,\bSigma,\balpha,\boldsymbol{\eta})$ are
$
\E(\bX)=\bmu
$
and
$
\Cov(\bX)=\nu_1\bSigma.
$
Moreover, the multivariate kurtosis defined in
~\eqref{eq:DCN_kurtosis_definition} is
\begin{equation}
\Kurt(\bX)
=
\frac{\nu_2}{\nu_1^2}p(p+2).
\label{eq:DCN_kurtosis}
\end{equation}
\end{proposition}
\begin{proof}
 The proof is provided in Appendix~\ref{supp.proofs}.
\end{proof}

The quantity $\nu_1=\E(W)$ is the average covariance multiplier and determines the unconditional covariance matrix of the DCN distribution.
In particular, $\bSigma$ is the covariance matrix of the regular component, whereas $\nu_1\bSigma$ is the unconditional covariance matrix of $\bX$.
The quantity $\nu_2=\E(W^2)$ captures the contribution of the different component scales to the fourth-order moments.
Since
\[
\nu_2=\E(W^2)\geq\{\E(W)\}^2=\nu_1^2
\]
by Jensen's inequality, the DCN distribution has multivariate kurtosis at
least equal to that of a multivariate normal distribution with the same
covariance matrix.
The inequality is strict whenever $W$ is non-degenerate.
Under the non-degenerate DCN parameter space, all three support points of $W$ have positive probabilities and satisfy $\eta_{\mathrm{I}}<1<\eta_{\mathrm{O}}$.
Therefore, the inequality is strict.

\section{Maximum-likelihood estimation}
\label{sect.ML}

We now consider maximum-likelihood (ML) estimation for the parameters of the DCN distribution.
We first establish the global identifiability of the model in Section~\ref{subsec:DCN-identifiability}.
We then derive a variant of the expectation-maximization algorithm in Section~\ref{subsec:DCN-EM}, and finally describe the estimation of standard errors through an empirical information matrix in Section~\ref{subsec:DCN-standard-errors}.

\subsection{Identifiability of the DCN distribution}\label{subsec:DCN-identifiability}


Let $\bTheta$ denote the non-degenerate parameter space associated with the
free-parameter vector $\btheta$ introduced in
Definition~\ref{def:DCN-pdf}, with the constraints specified there. In
particular, for every $\btheta\in\bTheta$, we have
$\alpha_{\mathrm{I}}>0$, $\alpha_{\mathrm{R}}>0$,
$\alpha_{\mathrm{O}}>0$, and
$0<\eta_{\mathrm{I}}<1<\eta_{\mathrm{O}}$, where
$\alpha_{\mathrm{R}}=1-\alpha_{\mathrm{I}}-\alpha_{\mathrm{O}}$ and
$\eta_{\mathrm{R}}=1$. For symmetric matrices $\bA$ and $\bB$, we write
$\bA\prec\bB$ when $\bB-\bA$ is positive definite.

Proposition~\ref{prop:DCN-identifiability} establishes global identifiability for the non-degenerate DCN model.
\begin{proposition}[DCN: Identifiability]
\label{prop:DCN-identifiability}
The DCN model is identifiable on the parameter space $\bTheta$.
More precisely, if $\btheta,\btheta'\in\bTheta$ satisfy
\begin{equation}
f_{\mathrm{DCN}}(\bx;\btheta)
=
f_{\mathrm{DCN}}(\bx;\btheta')
\qquad\text{for all }\bx\in\real^p,
\label{eq:DCN-identifiability}
\end{equation}
then $\btheta=\btheta'$.
\end{proposition}
\begin{proof}
The proof is provided in Appendix~\ref{supp.proofs}.
\end{proof}

The positivity constraints on the mixing proportions exclude zero-weight
components, while the strict inequalities
$0<\eta_{\mathrm{I}}<1<\eta_{\mathrm{O}}$ ensure that the three component
covariance matrices are distinct and ordered.

\subsection{An EM algorithm based on conditional maximization}\label{subsec:DCN-EM}


Let $\bx_1,\ldots,\bx_n$ be independent observations from the DCN distribution in~\eqref{eq.dcn_pdf}.
For each observation $i$, let $\bD_i=(D_{ij})_{j\in\mathcal{J}}$ denote the corresponding one-hot indicator vector, where
$D_{ij}=\mathbf{1}_{\{S_i=j\}}$.
The complete-data likelihood is
\begin{equation*}
L_{\mathrm{c}}
\left(
\btheta;
\bx_1,\ldots,\bx_n,
\bD_1,\ldots,\bD_n
\right)
=
\prod_{i=1}^{n}\prod_{j\in\mathcal{J}}
\left[
\alpha_j
 f_{\mathrm{N}}(\bx_i;\bmu,\eta_j\bSigma)
\right]^{D_{ij}}.
\end{equation*}

For each observation, define the squared Mahalanobis distance by
\[
\delta(\bx_i,\bmu;\bSigma)
=
(\bx_i-\bmu)^\top\bSigma^{-1}(\bx_i-\bmu).
\]
Using $\eta_{\mathrm{R}}=1$, the complete-data log-likelihood can be written as
\begin{equation*}
\begin{aligned}
\ell_{\mathrm{c}}
\left(
\btheta;
\bx_1,\ldots,\bx_n,
\bD_1,\ldots,\bD_n
\right)
&=
\sum_{i=1}^{n}\sum_{j\in\mathcal{J}}D_{ij}
\biggl[
\log\alpha_j-\frac{p}{2}\log(2\pi)-\frac{p}{2}\log\eta_j
\\[-0.2em]
&\qquad\quad -\frac{1}{2}\log|\bSigma|
 -\frac{\delta(\bx_i,\bmu;\bSigma)}{2\eta_j}
\biggr].
\end{aligned}
\end{equation*}

The expectation-maximization (EM) algorithm alternates between the computation of the conditional expectations of the latent indicators and the maximization of the resulting expected complete-data log-likelihood~\citep{dempster1977maximum}.
Because the parameters $\bmu$, $\bSigma$, $\eta_{\mathrm{I}}$, and $\eta_{\mathrm{O}}$ are coupled in the expected complete-data log-likelihood, we implement the maximization step through a sequence of conditional maximization steps.
This yields an ECM algorithm, which is an EM-based procedure designed to replace a complicated M-step with several simpler maximization steps~\citep{meng1993maximum}.

At iteration $t$, let $\btheta^{(t)}$ denote the current parameter vector.
The expected complete-data log-likelihood is
\begin{equation*}
Q(\btheta\mid\btheta^{(t)})
=
\E_{\btheta^{(t)}}
\left[
\ell_{\mathrm{c}}
\left(
\btheta;
\bx_1,\ldots,\bx_n,
\bD_1,\ldots,\bD_n
\right)
\middle|
\bx_1,\ldots,\bx_n
\right].
\end{equation*}

\subsubsection{E-step}

At iteration $t$, the E-step computes the conditional expectations of the
latent component indicators.
Since $D_{ij}=\mathbf{1}_{\{S_i=j\}}$, define
\begin{equation*}
\nu_{ij}^{(t)}
=
\E_{\btheta^{(t)}}(D_{ij}\mid\bx_i)
=
\Pr\nolimits_{\btheta^{(t)}}(S_i=j\mid\bx_i)
=
\frac{
\alpha_j^{(t)}
f_{\mathrm{N}}
\left(
\bx_i;\bmu^{(t)},\eta_j^{(t)}\bSigma^{(t)}
\right)
}{
\displaystyle
\sum_{l\in\mathcal{J}}
\alpha_{l}^{(t)}
f_{\mathrm{N}}
\left(
\bx_i;\bmu^{(t)},\eta_{l}^{(t)}\bSigma^{(t)}
\right)
},
\qquad j\in\mathcal{J}.
\end{equation*}
The effective number of observations associated with component $j$ is then
$
n_j^{(t)}
=
\sum_{i=1}^{n}\nu_{ij}^{(t)}
$.

\subsubsection{Posterior evidence and hard classification}

The posterior probabilities in the E-step provide a soft description of the
evidence for each component. A hard classification is obtained only if the
largest posterior probability corresponds to a particular component. The
distinction is important for the inlier component, whose covariance is
smaller than that of the regular component. Let
$\delta_i=(\bx_i-\bmu)^\top\bSigma^{-1}(\bx_i-\bmu)$ denote the squared
Mahalanobis distance from the regular component. The posterior odds of the
inlier component against the regular component are
\begin{equation}
\frac{\Pr(S_i=\mathrm{I}\mid\bx_i)}
     {\Pr(S_i=\mathrm{R}\mid\bx_i)}
=
\frac{\alpha_{\mathrm{I}}}{\alpha_{\mathrm{R}}}
\eta_{\mathrm{I}}^{-p/2}
\exp\!\left\{-\frac{\delta_i}{2}
\left(\eta_{\mathrm{I}}^{-1}-1\right)\right\}.
\label{eq:DCN_inlier_regular_odds}
\end{equation}
Because $0<\eta_{\mathrm{I}}<1$, these odds decrease with $\delta_i$ and
are largest at the center of the regular component. Consequently, a
necessary condition for an observation to receive a hard maximum-a-posteriori
assignment to the inlier component is
\begin{equation}
\alpha_{\mathrm{I}}\eta_{\mathrm{I}}^{-p/2}>\alpha_{\mathrm{R}},
\qquad\text{or, equivalently,}\qquad
\alpha_{\mathrm{I}}>\alpha_{\mathrm{R}}\eta_{\mathrm{I}}^{p/2}.
\label{eq:DCN_inlier_map_condition}
\end{equation}
If this condition fails, the inlier posterior probability is smaller than the
regular posterior probability for every observation, even when the true
parameters are known. If it holds, the inlier component can still be the
hard-assigned component only over a region in which its posterior probability
also exceeds that of the outlier component. Thus, estimation of an inlier
component and its posterior probabilities should be distinguished from the
ability of a hard MAP rule to assign observations to it.

\subsubsection{Conditional maximization steps}

The mixing proportions are updated by
\begin{equation*}
\alpha_j^{(t+1)}
=
\frac{n_j^{(t)}}{n},
\qquad
j\in\mathcal{J}.
\end{equation*}
In the compact parametrization in~\eqref{eq.dcn_pdf_compact}, only
$\alpha_{\mathrm{I}}$ and $\alpha_{\mathrm{O}}$ are updated explicitly,
whereas
$\alpha_{\mathrm{R}}^{(t+1)}
=
1-\alpha_{\mathrm{I}}^{(t+1)}
-\alpha_{\mathrm{O}}^{(t+1)}$.

For fixed values of the covariance multipliers, define the observation weights
\begin{equation*}
\omega_i^{(t)}
=
\sum_{j\in\mathcal{J}}
\frac{\nu_{ij}^{(t)}}{\eta_j^{(t)}}
=
\frac{\nu_{i\mathrm{I}}^{(t)}}{\eta_{\mathrm{I}}^{(t)}}
+
\nu_{i\mathrm{R}}^{(t)}
+
\frac{\nu_{i\mathrm{O}}^{(t)}}{\eta_{\mathrm{O}}^{(t)}}.
\end{equation*}
The conditional maximizers of $Q$ with respect to $\bmu$ and $\bSigma$ are
\begin{equation*}
\bmu^{(t+1)}
=
\displaystyle\sum_{i=1}^{n}\omega_i^{(t)}\bx_i
\Bigg/
\displaystyle\sum_{i=1}^{n}\omega_i^{(t)}
\end{equation*}
and
\begin{equation*}
\bSigma^{(t+1)}
=
\frac{1}{n}
\sum_{i=1}^{n}
\omega_i^{(t)}
(\bx_i-\bmu^{(t+1)})
(\bx_i-\bmu^{(t+1)})^\top.
\end{equation*}

Using the updated location vector and covariance matrix, define
\begin{equation*}
\delta_i^{(t+1)}
=
\delta_i
\left(
\bx_i,\bmu^{(t+1)};\bSigma^{(t+1)}
\right)
=
(\bx_i-\bmu^{(t+1)})^\top
\left(\bSigma^{(t+1)}\right)^{-1}
(\bx_i-\bmu^{(t+1)}).
\end{equation*}
For $j\in\{\mathrm{I},\mathrm{O}\}$, the unconstrained conditional maximizer
of $Q$ with respect to $\eta_j$ is
\begin{equation*}
\widetilde{\eta}_j^{(t+1)}
=
\displaystyle\sum_{i=1}^{n}
\nu_{ij}^{(t)}\delta_i^{(t+1)}
\Big/
\displaystyle p\,n_j^{(t)}
.
\end{equation*}
The regular multiplier remains fixed at
$\eta_{\mathrm{R}}^{(t+1)}=1$.
To enforce the strict ordering of the covariance multipliers numerically, let
$\epsilon_{\eta}>0$ be a small fixed separation constant.
Following a strategy commonly used in contaminated normal mixture models
~\citep{punzo2018contaminatedmixt}, we set
$\epsilon_{\eta}=0.001$ and use
\begin{equation*}
\eta_{\mathrm{I}}^{(t+1)}
=
\min\left\{
\widetilde{\eta}_{\mathrm{I}}^{(t+1)},
1-\epsilon_{\eta}
\right\}
\quad\text{and}\quad
\eta_{\mathrm{O}}^{(t+1)}
=
\max\left\{
\widetilde{\eta}_{\mathrm{O}}^{(t+1)},
1+\epsilon_{\eta}
\right\}.
\end{equation*}
Thus, the updated multipliers satisfy
$0<\eta_{\mathrm{I}}^{(t+1)}\leq1-\epsilon_{\eta}$
and
$\eta_{\mathrm{O}}^{(t+1)}\geq1+\epsilon_{\eta}$.

\subsubsection{Initialization and convergence}

The E-step and the conditional maximization steps are iterated until
convergence.
Let
\begin{equation*}
\ell_{\mathrm{DCN}}(\btheta;\bx_1,\ldots,\bx_n)
=
\sum_{i=1}^{n}
\log f_{\mathrm{DCN}}(\bx_i;\btheta)
\end{equation*}
denote the observed-data log-likelihood.
The iterations are stopped when
\begin{equation}
\frac{
\left|
\ell_{\mathrm{DCN}}(\btheta^{(t+1)};\bx_1,\ldots,\bx_n)
-
\ell_{\mathrm{DCN}}(\btheta^{(t)};\bx_1,\ldots,\bx_n)
\right|
}{
1+
\left|
\ell_{\mathrm{DCN}}(\btheta^{(t)};\bx_1,\ldots,\bx_n)
\right|
}
<
\varepsilon,
\label{eq:DCN_EM_convergence}
\end{equation}
for a prespecified tolerance $\varepsilon$.
Because each conditional maximization step maximizes the $Q$-function over the numerically restricted admissible parameter space, the observed-data log-likelihood is non-decreasing, up to numerical precision.
Under the differentiability and non-degeneracy conditions required for EM-type algorithms, every accumulation point of the sequence of iterates is a stationary point of the likelihood~\citep{wu1983convergence,meng1993maximum}.
Because the likelihood may have multiple local maxima, we use multiple
initial values and retain the solution with the largest observed-data
log-likelihood.

\subsection{Assessing the variability of the DCN ML estimates}\label{subsec:DCN-standard-errors}

The uncertainty of the DCN ML estimates is assessed through the empirical
information matrix. At convergence, the posterior component probabilities are
held fixed and the outer products of the corresponding score contributions
are summed over the observations. The inverse of this matrix provides the
covariance approximation used to compute standard errors and the estimated
total variance reported in the simulations. The full score expressions and
the implementation details are given in Appendix~\ref{supp.standard-errors}.

\section{Finite mixtures of DCN distributions}
\label{sect.DCN-mixture}

Finite mixture models provide a flexible framework for representing heterogeneous populations and are widely used for model-based clustering and classification~\citep{mclachlan2000finite,fraley2002model}.
Mixtures of contaminated normal distributions have also been proposed as robust alternatives to Gaussian mixtures, allowing clusters to accommodate observations that are atypical with respect to their main covariance structure~\citep{punzo2016parsimonious,punzo2018contaminatedmixt,punzo2021multiple,farcomeni2020robust}.
In Section~\ref{subsec:DCNM-definition}, we introduce the finite mixtures of DCN distributions as a two-level mixture model in which each top-level cluster is represented by a DCN component, and in Section~\ref{subsec:DCNM-identifiability} we establish sufficient conditions for its identifiability.
Section~\ref{subsec:DCNM-ECM} develops an ECM algorithm for ML estimation, discusses the convergence of the algorithm, and describes the selection of the number of DCN components using the BIC.
Finally, Section~\ref{sect.meth.se2} describes an empirical information-matrix approach for assessing the variability of the ML estimates.


\subsection{The model}\label{subsec:DCNM-definition}

A finite mixture model for the random vector $\bX$, with $K$ DCN components, which we refer to as the doubly contaminated normal mixture (DCNM) model, has density
\begin{equation}
f_{\mathrm{DCNM}}(\bx;\bvartheta_K)
=
\sum_{k=1}^{K}
\pi_k f_{\mathrm{DCN}}(\bx;\btheta_k),
\label{eq:DCNM_density}
\end{equation}
where $\pi_k>0$, $k\in\{1,\ldots,K\}$, are mixing proportions satisfying
$\sum_{k=1}^{K}\pi_k=1$. The component-specific parameter of the $k$th DCN
component is
\begin{equation*}
\btheta_k=
\left(
\bmu_k,\bSigma_k,\alpha_{k\mathrm{I}},\alpha_{k\mathrm{O}},
\eta_{k\mathrm{I}},\eta_{k\mathrm{O}}
\right).
\end{equation*}
For each mixture component $k\in\{1,\ldots,K\}$, $\bSigma_k$ is the
covariance matrix of its regular subcomponent, whereas $\alpha_{k\mathrm{I}}$
and $\alpha_{k\mathrm{O}}$ are the mixing proportions of its inlier and
outlier subcomponents, respectively. The parameters $\eta_{k\mathrm{I}}$ and
$\eta_{k\mathrm{O}}$ are the corresponding relative covariance multipliers
with respect to $\bSigma_k$.

Using the indexed representation of the DCN density given in
Definition~\ref{def:DCN-pdf}, the remaining component-specific quantities are
determined, for each $k\in\{1,\ldots,K\}$, by
\begin{equation*}
\alpha_{k\mathrm{R}}=1-\alpha_{k\mathrm{I}}-\alpha_{k\mathrm{O}},
\qquad
\eta_{k\mathrm{R}}=1.
\end{equation*}
Therefore, the pdf in~\eqref{eq:DCNM_density} can equivalently be written as
\begin{equation}
f_{\mathrm{DCNM}}(\bx;\bvartheta_K)
=
\sum_{k=1}^{K}
\pi_k
\sum_{j\in\mathcal{J}}
\alpha_{kj}
f_{\mathrm{N}}(\bx;\bmu_k,\eta_{kj}\bSigma_k).
\label{eq:DCNM_density_expanded}
\end{equation}
Expression \eqref{eq:DCNM_density_expanded} exhibits the DCNM model as a two-level mixture, or mixture of normal mixtures: the outer mixture selects one of the $K$ DCN components with probabilities $\pi_k$, whereas the inner mixture selects the inlier,
regular, or outlier subcomponent within the selected DCN component with probabilities $\alpha_{kj}$. 
This type of layered formulation is considered in mixture-of-mixtures and
multilayer mixture models \citep{dizio2007mixture,li2005clustering}.
The resulting normal components have joint mixing weights $\pi_k\alpha_{kj}$.

The hierarchical representation of the DCNM model in \eqref{eq:DCNM_density_expanded} introduces two latent component labels.
Let $Z\in\{1,\ldots,K\}$ denote the outer component label and let $S\in\mathcal{J}$ denote the within-component label.
Then, $\Pr(Z=k)=\pi_k$, $\Pr(S=j\mid Z=k)=\alpha_{kj}$, and
\begin{equation}
\bX\mid(Z=k,S=j)
\sim
\mathcal{N}_p(\bmu_k,\eta_{kj}\bSigma_k),
\qquad
k\in\{1,\ldots,K\},\quad j\in\mathcal{J}.
\label{eq:DCNM_hierarchical}
\end{equation}
Marginalizing over $Z$ and $S$ yields the pdf in~\eqref{eq:DCNM_density_expanded}.
The label $Z$ identifies the DCN component, or top-level cluster, to which an observation belongs, whereas $S$ identifies its inlier, regular, or outlier status within that component.
In the DCNM model, each top-level cluster is represented by a single DCN distribution.
Thus, the three Gaussian subcomponents within a DCN describe the internal contamination structure of the cluster and are not interpreted as separate clusters.
Accordingly, we do not apply an additional merging step to combine several fitted components into a single cluster.
This modeling choice differs from approaches in which a cluster may be represented by multiple mixture components that are subsequently combined, as in \citet{baudry2010combining}.
It is consistent with multilayer mixture formulations in which each top-level cluster contains a structured lower-level mixture \citep{punzo2016parsimonious,li2005clustering}.

\subsection{Identifiability of the DCNM}\label{subsec:DCNM-identifiability}


Let $\bvarTheta_K$ denote the parameter space of the DCNM with a fixed number $K$ of components. 
It consists of parameter vectors $\bvartheta_K$ satisfying $\pi_k>0$, $\sum_{k=1}^{K}\pi_k=1$, and $\btheta_k\in\bTheta$, $k\in\{1,\ldots,K\}$, where $\bTheta$ is the non-degenerate parameter space of the single DCN distribution defined in Section~\ref{subsec:DCN-identifiability}.

In general, mixtures of mixtures are not identifiable without additional restrictions, because lower-level components may be regrouped into different
higher-level components~\citep{dizio2007mixture}.
For mixtures of contaminated normal distributions, a sufficient condition for identifiability is that the reference components associated with distinct clusters have either different means or non-proportional covariance matrices ~\citep{punzo2016parsimonious}.
Proposition~\ref{prop:DCNM-identifiability} establishes identifiability of the DCNM, up to the usual relabeling of the outer DCN components, under a sufficient separation condition.
\begin{proposition}[DCNM: identifiability under a separation condition]
\label{prop:DCNM-identifiability}
Let $\bvartheta_K,\bvartheta_K^{\prime}\in\bvarTheta_K$ and assume that,
for every pair $k\neq r$, there is no $c>0$ such that
\begin{equation}
\bmu_k=\bmu_r
\quad\text{and}\quad
\bSigma_k=c\bSigma_r.
\label{eq:DCNM_identifiability_condition}
\end{equation}
The same condition is assumed to hold for the primed parameterization.
If
\begin{equation*}
f_{\mathrm{DCNM}}(\bx;\bvartheta_K)
=
f_{\mathrm{DCNM}}(\bx;\bvartheta_K^{\prime})
\qquad\text{for all }\bx\in\real^p,
\end{equation*}
then there exists a bijection
$\kappa:\{1,\ldots,K\}\to\{1,\ldots,K\}$ such that, for every
$k\in\{1,\ldots,K\}$ and $j\in\mathcal{J}$,
\[
\pi_{\kappa(k)}^{\prime}=\pi_k,\quad
\alpha_{\kappa(k)j}^{\prime}=\alpha_{kj},\quad
\bmu_{\kappa(k)}^{\prime}=\bmu_k,\quad
\bSigma_{\kappa(k)}^{\prime}=\bSigma_k,\quad\text{and}\quad
\eta_{\kappa(k)j}^{\prime}=\eta_{kj}.
\]
Consequently, the $K$-component DCNM is identifiable up to a relabeling of the outer DCN components.
\end{proposition}
\begin{proof}
 The proof is provided in Appendix~\ref{supp.proofs}.
\end{proof}

The separation condition in~\eqref{eq:DCNM_identifiability_condition} rules
out the usual non-identifiability of mixtures of mixtures. The only remaining
ambiguity is label switching among the outer DCN components; a deterministic
ordering constraint would remove it.

\subsection{An ECM algorithm for maximum-likelihood estimation}\label{subsec:DCNM-ECM}


The ECM algorithm for the DCNM model is a direct extension of the procedure
developed for the single DCN distribution in Section~\ref{subsec:DCN-EM}.
The within-component maximization steps are therefore obtained by applying the
single-DCN updates separately to each DCN component.
The only additional latent layer concerns the outer cluster membership, and
the corresponding additional parameters are the outer mixing proportions
$\pi_1,\ldots,\pi_K$.

\subsubsection{Latent labels and E-step}

For each observation $\bX_i$, let $Z_i\in\{1,\ldots,K\}$ denote the outer
DCN component, or cluster, and let $S_i\in\mathcal{J}$ denote the
within-component status.
Thus, $\Pr(Z_i=k)=\pi_k$, $\Pr(S_i=j\mid Z_i=k)=\alpha_{kj}$, and
$\bX_i\mid(Z_i=k,S_i=j)\sim\mathcal{N}_p(\bmu_k,\eta_{kj}\bSigma_k)$.

Let $D_{ik}=\mathbf{1}_{\{Z_i=k\}}$ and
$H_{ikj}=\mathbf{1}_{\{Z_i=k,S_i=j\}}$ denote the outer and joint
component indicators, respectively.
The complete-data log-likelihood is obtained from the single-DCN
log-likelihood by summing over the outer components and adding the term
$\sum_{i=1}^{n}\sum_{k=1}^{K}D_{ik}\log\pi_k$.
The terms involving the within-component parameters are replicated for each
DCN component and weighted by $H_{ikj}$.

At iteration $t$, the E-step evaluates the posterior probabilities at the two latent levels under the current parameter vector $\bvartheta_K^{(t)}$.
The posterior probability of membership of observation $\bx_i$ in the $k$th outer component is
\begin{equation*}
\tau_{ik}^{(t)}
=
\Pr\nolimits_{\bvartheta_K^{(t)}}(Z_i=k\mid\bX_i=\bx_i)
=\E_{\bvartheta_K^{(t)}}(D_{ik}\mid\bx_i)
=
\frac{
\pi_k^{(t)}
f_{\mathrm{DCN}}(\bx_i;\btheta_k^{(t)})
}{
\displaystyle
\sum_{r=1}^{K}
\pi_r^{(t)}
f_{\mathrm{DCN}}(\bx_i;\btheta_r^{(t)})
},
\qquad k\in\{1,\ldots,K\}.
\end{equation*}
Conditional on belonging to the $k$th DCN component, the posterior probability that $\bX_i$ belongs to subcomponent $j$ is
\begin{equation*}
\nu_{ikj}^{(t)}
=
\Pr\nolimits_{\bvartheta_K^{(t)}}(S_i=j\mid Z_i=k,\bX_i=\bx_i)
=
\frac{
\alpha_{kj}^{(t)}
f_{\mathrm{N}}
\left(
\bx_i;\bmu_k^{(t)},\eta_{kj}^{(t)}\bSigma_k^{(t)}
\right)
}{
\displaystyle
\sum_{l\in\mathcal{J}}
\alpha_{kl}^{(t)}
f_{\mathrm{N}}
\left(
\bx_i;\bmu_k^{(t)},\eta_{kl}^{(t)}\bSigma_k^{(t)}
\right)
},
\qquad j\in\mathcal{J}.
\end{equation*}
The joint posterior probability associated with the pair $(k,j)$ is
\begin{equation*}
\xi_{ikj}^{(t)}
=
\Pr\nolimits_{\bvartheta_K^{(t)}}(Z_i=k,S_i=j\mid\bX_i=\bx_i)
=
\E_{\bvartheta_K^{(t)}}(H_{ikj}\mid\bx_i)= \tau_{ik}^{(t)}\nu_{ikj}^{(t)}.
\end{equation*}

\subsubsection{Conditional maximization steps}

The conditional maximization steps are performed componentwise.
Define the effective numbers of observations assigned to the $k$th DCN
component and to its $j$th subcomponent by
\begin{equation*}
n_k^{(t)}
=
\sum_{i=1}^{n}\tau_{ik}^{(t)}
\quad \text{and}\quad
n_{kj}^{(t)}
=
\sum_{i=1}^{n}\xi_{ikj}^{(t)}.
\end{equation*}
The outer mixing proportions and the within-component mixing proportions are
updated as
\begin{equation*}
\pi_k^{(t+1)}
=
\frac{n_k^{(t)}}{n}
\quad\text{and}\quad
\alpha_{kj}^{(t+1)}
=
\frac{n_{kj}^{(t)}}{n_k^{(t)}},
\qquad
k\in\{1,\ldots,K\},\quad j\in\mathcal{J}.
\end{equation*}
Under the compact parameterization, only
$\alpha_{k\mathrm{I}}$ and $\alpha_{k\mathrm{O}}$ are updated explicitly, with
$\alpha_{k\mathrm{R}}^{(t+1)}
=
1-\alpha_{k\mathrm{I}}^{(t+1)}
-\alpha_{k\mathrm{O}}^{(t+1)}$.

For the updates of the component-specific location and covariance parameters, define
\begin{equation*}
\omega_{ik}^{(t)}
=
\sum_{j\in\mathcal{J}}
\frac{\xi_{ikj}^{(t)}}{\eta_{kj}^{(t)}}
=
\tau_{ik}^{(t)}
\sum_{j\in\mathcal{J}}
\frac{\nu_{ikj}^{(t)}}{\eta_{kj}^{(t)}}.
\end{equation*}
The conditional maximizers of the $k$th component location and covariance
matrix are
\begin{equation*}
\bmu_k^{(t+1)}
=
\displaystyle\sum_{i=1}^{n}
\omega_{ik}^{(t)}\bx_i \bigg/ \displaystyle\sum_{i=1}^{n}
\omega_{ik}^{(t)}
,
\qquad
k\in\{1,\ldots,K\},
\end{equation*}
and
\begin{equation*}
\bSigma_k^{(t+1)}
=
\frac{1}{n_k^{(t)}}
\sum_{i=1}^{n}
\omega_{ik}^{(t)}
\left(\bx_i-\bmu_k^{(t+1)}\right)
\left(\bx_i-\bmu_k^{(t+1)}\right)^\top,
\qquad
k\in\{1,\ldots,K\}.
\end{equation*}

Using the updated location and covariance matrices, define
\begin{equation*}
\delta_{ik}^{(t+1)}
=
\left(\bx_i-\bmu_k^{(t+1)}\right)^\top
\left(\bSigma_k^{(t+1)}\right)^{-1}
\left(\bx_i-\bmu_k^{(t+1)}\right).
\end{equation*}
For each $k\in\{1,\ldots,K\}$ and $j\in\{\mathrm{I},\mathrm{O}\}$, the unconstrained update of the relative covariance multiplier is obtained from the corresponding single-DCN update by replacing $\nu_{ij}^{(t)}$, $n_j^{(t)}$, and $\delta_i^{(t+1)}$ with $\xi_{ikj}^{(t)}$, $n_{kj}^{(t)}$, and $\delta_{ik}^{(t+1)}$, respectively.
Thus,
\begin{equation*}
\widetilde{\eta}_{kj}^{(t+1)}
=
\displaystyle\sum_{i=1}^{n}
\xi_{ikj}^{(t)}\delta_{ik}^{(t+1)}
\Big/\displaystyle p\,n_{kj}^{(t)}
,
\qquad
j\in\{\mathrm{I},\mathrm{O}\},\quad k\in\{1,\ldots,K\}.
\end{equation*}
The regular multiplier remains fixed at
$\eta_{k\mathrm{R}}^{(t+1)}=1$.
Using the same separation constant $\epsilon_{\eta}$ as for the single DCN
model, we apply the corresponding constrained updates:
\begin{equation}
\eta_{k\mathrm{I}}^{(t+1)}
=
\min\left\{
\widetilde{\eta}_{k\mathrm{I}}^{(t+1)},
1-\epsilon_{\eta}
\right\}
\quad\text{and}\quad
\eta_{k\mathrm{O}}^{(t+1)}
=
\max\left\{
\widetilde{\eta}_{k\mathrm{O}}^{(t+1)},
1+\epsilon_{\eta}
\right\},
\qquad
k\in\{1,\ldots,K\}.
\label{eq:DCNM_eta_update}
\end{equation}

\subsubsection{Convergence}

The E-step and the conditional maximization steps are iterated using the
relative log-likelihood criterion in~\eqref{eq:DCN_EM_convergence}. In the
DCNM case, the single-DCN log-likelihood is replaced by the observed-data
log-likelihood
\[
\ell_{\mathrm{DCNM}}(\bvartheta_K;\bx_1,\ldots,\bx_n),
\]
associated with~\eqref{eq:DCNM_density}.
The convergence properties and the multiple-start strategy are the same as
those described for the single DCN model.
Because the DCNM likelihood may have multiple local maxima, the solution with
the largest final observed-data log-likelihood is retained.

\subsubsection{Model selection}

In addition to estimating the model parameters, the DCNM analysis requires selecting the number $K$ of DCN components, which determines the clusters.
As is standard in model-based clustering, this choice can be based on the Bayesian information criterion~\citep[BIC;][]{schwarz1978estimating}.
For a fitted DCNM model with $K$ outer DCN components, the BIC is
\begin{equation}
\mathrm{BIC}(K)
=
-2\ell_{\mathrm{DCNM}}
\left(
\widehat{\bvartheta}_K;\bx_1,\ldots,\bx_n
\right)
+
m_K\log n,
\label{eq:DCNM_BIC}
\end{equation}
where $\ell_{\mathrm{DCNM}}$ denotes the observed-data log-likelihood and
$\widehat{\bvartheta}_K$ is the ML estimate obtained for a given value of $K$. 
For the parameterization adopted here, the number of free scalar parameters is
\begin{equation}
m_K
=
(K-1)
+
K\left[
p+\frac{p(p+1)}{2}+4
\right].
\label{eq:DCNM_number_parameters}
\end{equation}
The first term accounts for the free outer mixing proportions, whereas the
quantity in square brackets is the number of free parameters in each DCN
component. The selected model is the one corresponding to the smallest BIC
value.

\subsection{Assessing the variability of the DCNM ML estimates}\label{sect.meth.se2}


Following the approach described for the single DCN model in
Section~\ref{subsec:DCN-standard-errors}, we assess the variability of the
ML estimates using an empirical outer-product-of-gradients approximation to
the observed information matrix.

Let $\bpsi_k$ denote the vector of free scalar parameters associated with the
$k$th DCN component, as defined in
Section~\ref{subsec:DCN-standard-errors}. The vector of free scalar
parameters of the DCNM is
$
\bpsi
=
\left(
\pi_1,\ldots,\pi_{K-1},
\bpsi_1^\top,\ldots,\bpsi_K^\top
\right)^\top
$, where $\pi_K=1-\sum_{k=1}^{K-1}\pi_k$ and
$\alpha_{k\mathrm{R}}
=1-\alpha_{k\mathrm{I}}-\alpha_{k\mathrm{O}}$.
The fixed multipliers $\eta_{k\mathrm{R}}=1$ are not included in $\bpsi$.

Let $\widehat{\bvartheta}_K$ denote the final estimate obtained by the ECM algorithm, and let $\widehat{\tau}_{ik}$ and $\widehat{\xi}_{ikj}$ denote
the corresponding posterior probabilities. Keeping these quantities fixed,
define the contribution of observation $\bx_i$ to the expected
complete-data log-likelihood by
\begin{equation*}
q_i(\bpsi)
=
\sum_{k=1}^{K}\widehat{\tau}_{ik}\log\pi_k
+
\sum_{k=1}^{K}\sum_{j\in\mathcal{J}}
\widehat{\xi}_{ikj}
\left[
\log\alpha_{kj}
+
\log f_{\mathrm{N}}
\left(
\bx_i;\bmu_k,\eta_{kj}\bSigma_k
\right)
\right].
\end{equation*}

The empirical information matrix is approximated by
\begin{equation*}
\bI_{\mathrm{e}}(\widehat{\bpsi})
=
\sum_{i=1}^{n}
\nabla_{\bpsi}q_i(\widehat{\bpsi})
\nabla_{\bpsi}q_i(\widehat{\bpsi})^\top.
\end{equation*}
The score contributions for the free outer mixing proportions are
\begin{equation*}
\frac{\partial q_i(\widehat{\bpsi})}{\partial\pi_k}
=
\frac{\widehat{\tau}_{ik}}{\widehat{\pi}_k}
-
\frac{\widehat{\tau}_{iK}}{\widehat{\pi}_K},
\qquad
k\in\{1,\ldots,K-1\},
\end{equation*}
where
$
\widehat{\pi}_K
=
1-\sum_{k=1}^{K-1}\widehat{\pi}_k$.
The remaining score blocks are obtained componentwise from the expressions given for the single DCN model in Section~\ref{subsec:DCN-standard-errors}, by applying,
for the $k$th component, the replacements
$\widehat{\nu}_{ij}
\longrightarrow
\widehat{\xi}_{ikj}$,
$\bmu\longrightarrow\bmu_k$,
$\bSigma\longrightarrow\bSigma_k$,
and 
$\eta_j\longrightarrow\eta_{kj}$.
This is valid because
$
\sum_{j\in\mathcal{J}}\widehat{\xi}_{ikj}
=
\widehat{\tau}_{ik}$.
Consequently, no additional derivative formulas are required for the
component-specific parameters
$\alpha_{k\mathrm{I}}$, $\alpha_{k\mathrm{O}}$, $\bmu_k$,
$\operatorname{vech}(\bSigma_k)$, $\eta_{k\mathrm{I}}$, and
$\eta_{k\mathrm{O}}$.

Provided that $\bI_{\mathrm{e}}(\widehat{\bpsi})$ is nonsingular, the
covariance matrix of the free-parameter estimator is approximated by
\begin{equation}
\widehat{\operatorname{Cov}}(\widehat{\bpsi})
=
\bI_{\mathrm{e}}(\widehat{\bpsi})^{-1}.
\label{eq:DCNM_covariance_estimator}
\end{equation}
Thus, the estimated standard error of the $r$th free-parameter estimate is
\begin{equation}
\widehat{\operatorname{SE}}(\widehat{\psi}_r)
=
\sqrt{
\left[
\widehat{\operatorname{Cov}}(\widehat{\bpsi})
\right]_{rr}
}.
\end{equation}
Standard errors for the derived quantities $\widehat{\pi}_K$ and $\widehat{\alpha}_{k\mathrm{R}}$ can be obtained by the delta method.
 
\section{Experiments on simulated data}
\label{sect.sim}

In this section, we report the results of simulation studies conducted in
\textsf{R}~\citep{RCoreTeam} to evaluate various aspects of the DCN and DCNM
models. The DCN study in Section~\ref{sect.expDCN} focuses on parameter
recovery and subsequently evaluates model fit and model selection. The DCNM
study in Section~\ref{sect.expDCNM} focuses on model fit, clustering
performance, estimation uncertainty, and the selection of the number ($K$) of outer
DCN components. 
Each simulation configuration is replicated $N=1000$ times and considers the sample sizes $n\in\{100,1000,10000\}$.

Parameter recovery is assessed through the empirical means and standard
deviations of the estimates across replications. Model fit is evaluated using
the maximized observed-data log-likelihood and the Bayesian information
criterion (BIC), as defined in Sections~\ref{sect.ML} and \ref{sect.DCN-mixture}. 
The accuracy of the fitted density is assessed through the density mean squared error (dMSE). 
Specifically, let $f_0$ denote the true data-generating density and $\widehat{f}$ the fitted density. For independent Monte Carlo draws $\widetilde{\bx}_1,\ldots,\widetilde{\bx}_R$ from $f_0$, we define
\begin{equation*}
\mathrm{dMSE}
=
\frac{1}{R}
\sum_{r=1}^{R}
\left\{
\widehat{f}(\widetilde{\bx}_r)
-
f_0(\widetilde{\bx}_r)
\right\}^{2},
\end{equation*}
where $R=1000$ throughout the simulation study.

Classification performance is measured by the adjusted Rand index (ARI;
\citealp{hubertandarabie85}). Estimation uncertainty is summarized by the
estimated total variance (TV), defined as the trace of the estimated
covariance matrix of the relevant free-parameter vector, namely
$\operatorname{tr}\{\bI_{\mathrm e}(\widehat{\bpsi})^{-1}\}$. Model-selection
performance is evaluated through the proportions of replications in which the
correct candidate model is selected and, for the DCNM, through the empirical
distribution of the selected number of outer components.

To facilitate the comparison between covariance deflation and inflation, we express the inlier covariance-deflation effect through
$\eta_{\mathrm I}^{\ast}=1/\eta_{\mathrm I}>1$. 
Under this equivalent parameterization, the inlier covariance matrix is $\bSigma/\eta_{\mathrm I}^{\ast}$, whereas the outlier covariance matrix is $\eta_{\mathrm O}\bSigma$. 
Thus, $\eta_{\mathrm I}^{\ast}$ and $\eta_{\mathrm O}$ are on the same scale and can be compared directly as measures of covariance deflation and inflation. 
This notation is used for describing the simulation configurations and reporting the corresponding parameter estimates; the fitted models and likelihood-based calculations retain the original parameterization in terms of $\eta_{\mathrm I}$ and $\eta_{\mathrm O}$.

The following sections describe the model-specific simulation designs and report the corresponding results.
An additional simulation study comparing the normal mixture (NM), contaminated normal mixture (CNM), and DCNM is reported in Appendix~\ref{sect.sim.comp}.

\subsection{Experiments for the DCN model}\label{sect.expDCN}


Additional results from the DCN simulations are reported in Appendix~\ref{supp.dcn}.

\subsubsection{Simulation design}

In this series of simulations, we generate data from the DCN model under two dimensionality settings, $p=2$ and $p=10$. We consider two configurations of the mixing proportions, $(\alpha_{\mathrm I},\alpha_{\mathrm R},\alpha_{\mathrm O})=(0.1,0.8,0.1)$ and $(\alpha_{\mathrm I},\alpha_{\mathrm R},\alpha_{\mathrm O})=(0.2,0.6,0.2)$. 
Both configurations assign most of the probability mass to the regular component but differ in the overall prevalence of the inlier and outlier components.
We also vary the relative covariance multipliers over $(\eta_{\mathrm I},\eta_{\mathrm O})\in\{(0.5,2),(0.5,5),(0.2,2),(0.2,5)\}$. Under the reparameterization introduced in Section~\ref{sect.sim}, these settings correspond to $(\eta_{\mathrm I}^{\ast},\eta_{\mathrm O})\in\{(2,2),(2,5),(5,2),(5,5)\}$.

The hard-classification condition in~\eqref{eq:DCN_inlier_map_condition} is
useful for interpreting these bivariate settings. For $p=2$, it fails in six
of the eight combinations of mixing proportions and covariance multipliers.
Consequently, in those settings no observation can receive a hard
maximum-a-posteriori assignment to the inlier component, even under the true
parameter values. These configurations are nevertheless informative for
parameter estimation and density fit: they represent cases in which the
inlier component is part of the data-generating distribution but is not
separated enough from the regular component to support hard inlier labels.
Accordingly, hard classifications are interpreted together with the
posterior probabilities and the likelihood-based measures reported below.

For $p=2$, the true location vector and baseline covariance matrix are
\begin{equation*}
\bmu=(6.987,\;5.565)^\top
\quad\text{and}\quad
\bSigma=
\begin{pmatrix}
0.434 & 0.383\\
0.383 & 1.524
\end{pmatrix}.
\end{equation*}
For $p=10$, the true location vector and baseline covariance matrix are
reported in Appendix~\ref{supp.dcn.p10}.
The simulated data are fitted using three candidate models: the multivariate normal, contaminated normal (CN), and DCN
models. 
The model with the smallest BIC value is selected. 

\subsubsection{Parameter estimation}

Detailed parameter estimates for $p=2$ and $p=10$ are reported in
Appendices~\ref{supp.dcn.p2} and~\ref{supp.dcn.p10},
respectively. The corresponding numerical results are given in
Tables~\ref{tab:dcn_params_p2} and~\ref{tab:dcn_params_p10}, which report
the empirical means and standard deviations of the parameter estimates over
$N=1{,}000$ replications.

For $p=2$, $\bmu$ is accurately estimated across all configurations. 
Even for the smallest sample
size, $n=100$, the estimates of the mean vector are close to the true value
$(6.987,5.565)^\top$. 
The corresponding standard deviations are approximately
$0.070$ and $0.130$, respectively, across all configurations. When the sample
size increases to $n=10000$, these standard deviations decrease by
approximately a factor of ten, to about $0.007$ and $0.013$. Similar behavior
is observed for the other parameters. For example, under the configuration
$(\alpha_{\mathrm I},\alpha_{\mathrm R},\alpha_{\mathrm O})
=(0.1,0.8,0.1)$ and
$(\eta_{\mathrm I}^\ast,\eta_{\mathrm O})=(5,5)$, the standard deviation of
$\widehat{\alpha}_{\mathrm I}$ decreases from $0.111$ for $n=100$ to
$0.057$ for $n=1000$ and $0.029$ for $n=10000$. Overall, increasing the
sample size improves the estimation precision for the location, covariance,
and mixing-proportion parameters.
The estimates of the two covariance multipliers follow the same general
pattern, with their precision improving as the sample size increases.
However, their variability is noticeably higher than that of the other
parameters. In particular, for $n=100$, the estimates of the reciprocal
deflation factor $\eta_{\mathrm I}^\ast$ are highly unstable. Their means range from
$7.637$ to $46.070$, compared with the true values $\eta_{\mathrm I}^\ast=2$ and
$\eta_{\mathrm I}^\ast=5$, and their standard deviations can be as large as $566.8$.
This behavior is explained by the relatively small number of observations
assigned to the inlier component, which makes the deflation factor difficult
to estimate. The instability of $\widehat{\eta}_{\mathrm I}^\ast$ decreases
substantially for $n=1000$ and disappears for $n=10000$.
According to \tablename~\ref{tab:dcn_params_p2}, the estimates of the inflation multiplier $\eta_{\mathrm O}$ are also difficult to obtain accurately, although they do not exhibit the same degree of instability. 
Increasing the amount of contamination from
$(\alpha_{\mathrm I},\alpha_{\mathrm R},\alpha_{\mathrm O}) =(0.1,0.8,0.1)$ to $(0.2,0.6,0.2)$ improves the estimation of both covariance multipliers, because the larger mixing proportions of the inlier and outlier components provide more observations for estimating them.

For $p=10$, we observe similar trends. 
The detailed estimates of $\bmu$ and $\bSigma$ for $p=10$ are reported in
Appendices~\ref{SM:DCN 100}, \ref{SM:DCN 1000}, and
\ref{SM:DCN 10000}, corresponding to $n=100$, $n=1000$, and $n=10000$, respectively.
The location vector $\bmu$ is recovered
accurately across all $24$ configurations. The largest absolute deviation of
$\widehat{\mu}_j$ from the true value $\mu_j$, over
$j=1,\ldots,p$, is $0.009$ for $n=100$, $0.004$ for $n=1000$, and $0.001$
for $n=10000$. The standard deviations fall within the ranges
$0.080$--$0.149$, $0.026$--$0.047$, and $0.008$--$0.015$ for
$n=100$, $1000$, and $10000$, respectively. The accuracy of the covariance
estimates also improves as the sample size increases.

The main difference between the $p=2$ and $p=10$ settings concerns the deflation factor $\eta_{\mathrm I}^\ast$. 
The instability observed for $p=2$ and
$n=100$ is not present when $p=10$. 
The means of $\widehat{\eta}_{\mathrm I}^\ast$ range from $2.119$ to $2.668$ when the true value is
$\eta_{\mathrm I}^\ast=2$, and from $5.272$ to $5.675$ when the true value is
$\eta_{\mathrm I}^\ast=5$. The largest standard deviation is $3.30$, compared with
$566.8$ for $p=2$. This behavior can be explained by the fact that Mahalanobis
distances accumulate over more coordinates as the dimension increases, making
the covariance deflation easier to distinguish and estimate.

\subsubsection{Model fit and selection}
\label{sect.fit}

Appendix~\ref{supp.dcn.fit} and Tables~\ref{tab:dcn_main_p2} and~\ref{tab:dcn_main_p10} report the
log-likelihood, BIC, ARI, estimated TV, and dMSE for all $48$ configurations with $p=2$ and $p=10$, respectively.
For $p=2$, the dMSE decreases as the sample size increases in all configurations. Specifically, it is of the order of $10^{-3}$--$10^{-2}$, $10^{-5}$--$10^{-4}$, and $10^{-6}$--$10^{-5}$ for $n=100$, $1000$, and $10000$, respectively. 
The same pattern is observed for $p=10$.

Another summary of estimation uncertainty is provided by the estimated TV. 
For $p=2$ and $n=100$, the estimated TV is very large, reaching values of up to $10^{11}$ in some replications. 
This behavior is explained by the near-singularity of the empirical information matrix observed in a number of replications. For $n=1000$, the TV decreases substantially but
can still be large. For $n=10000$, it ranges from $0.16$ to $3.0$ for $p=2$ and from $0.024$ to $0.048$ for $p=10$.
The results also indicate that estimation is substantially more challenging when the contamination proportions are smaller, namely, when
$(\alpha_{\mathrm I},\alpha_{\mathrm R},\alpha_{\mathrm O})=(0.1,0.8,0.1)$.
Accordingly, the approximation $\bI_{\mathrm{e}}(\widehat{\bpsi})^{-1}$ should be interpreted with caution for small sample sizes.

The observed ARI is below $0.04$ for $p=2$ and
$(\eta_{\mathrm I}^\ast,\eta_{\mathrm O})=(2,2)$, whereas it reaches values between
$0.22$ and $0.25$ for $(\eta_{\mathrm I}^\ast,\eta_{\mathrm O})=(5,5)$.
The corresponding dMSE values are small in both cases, suggesting
that the low ARI reflects poor classification caused by substantial overlap
among the components of the contaminated mixture rather than inadequate model
fit.
Dimensionality also plays an important role. 
For $p=10$, the ARI increases from $0.765$ to $0.831$ in the $(\eta_{\mathrm I}^\ast,\eta_{\mathrm O})=(5,5)$ setting.
In general, the larger dimension improves the separation between the components and facilitates their classification.

In the second part of the simulation study, we use BIC to select the best model among the multivariate normal (N), CN, and DCN models. 
For each of the $48$ configurations, the three models are fitted in every replication, and the model with the smallest BIC is selected. 
The proportions of correct selections and the mean BIC values are reported in Table~\ref{tab:model_comparison_supp}.
The selection of the DCN model depends strongly on the sample size. 
For $n=100$, the normal and CN models are preferred in the vast majority of the
configurations. For $n=1000$, the DCN selection rates increase for most
configurations. Finally, for $n=10000$, the DCN model is selected in
$100\%$ of the replications for all configurations with $p=10$. For $p=2$,
the DCN model is most frequently selected when $\eta_{\mathrm I}^\ast=5$, for which
the inlier component is easier to detect.
The DCN selection rate is primarily driven by the deflation factor
$\eta_{\mathrm I}^\ast$. In particular, for $p=2$ and $n=10000$, the four
configurations with $\eta_{\mathrm I}^\ast=5$ yield DCN selection rates between
$91.0\%$ and $100\%$. In contrast, the four configurations with
$\eta_{\mathrm I}^\ast=2$ yield selection rates between $0.2\%$ and $11.0\%$.
The inflation multiplier $\eta_{\mathrm O}$ has a less pronounced effect on
the DCN selection rate. These results suggest that the additional evidence
in favor of the DCN model is mainly associated with the inlier component.
This conclusion is also supported by the higher DCN selection rates obtained
when the contamination proportions increase from
$(\alpha_{\mathrm I},\alpha_{\mathrm R},\alpha_{\mathrm O})
=(0.1,0.8,0.1)$ to
$(0.2,0.6,0.2)$.

\subsection{Experiments for the DCNM model}\label{sect.expDCNM}


\subsubsection{Simulation design}

In this section, we simulate data from a DCNM with three components. 
We denote by $K_{\mathrm{TRUE}}=3$ the number of components in the data-generating model. 
The corresponding outer mixing proportions are $\pi_1=0.35$, $\pi_2=0.40$, and $\pi_3=0.25$.
Across replications, the component-specific location vectors $\bmu_k$ and baseline covariance matrices $\bSigma_k$ are kept fixed for both
$p=2$ and $p=10$.

For $p=2$, the true location vectors are
\begin{equation*}
\bmu_1 =
\begin{pmatrix*}[r]
6.987\\
5.565
\end{pmatrix*},
\quad
\bmu_2 =
\begin{pmatrix*}[r]
1.401\\
2.857
\end{pmatrix*},
\quad\text{and}\quad
\bmu_3 =
\begin{pmatrix*}[r]
5.554\\
0.251
\end{pmatrix*},
\end{equation*}
and the baseline covariance matrices are
\begin{equation*}
\bSigma_1 =
\begin{pmatrix*}[r]
3.180 & 0.234\\
0.234 & 0.630
\end{pmatrix*},
\quad
\bSigma_2 =
\begin{pmatrix*}[r]
0.780 & -0.503\\
-0.503 & 3.548
\end{pmatrix*},
\quad\text{and}\quad
\bSigma_3 =
\begin{pmatrix*}[r]
0.888 & 0.701\\
0.701 & 1.233
\end{pmatrix*}.
\end{equation*}
For $p=10$, the true location vectors are
\begin{equation*}
\begin{split}
\bmu_1
&=
(6.987,\ 5.565,\ 1.401,\ 2.857,\ 5.554,\ 0.251,\ 4.662,\ 8.610,\ 2.525,\ 5.808)^\top,\\
\bmu_2
&=
(0.059,\ 6.919,\ 2.311,\ 8.485,\ 1.538,\ 3.568,\ 5.452,\ 0.012,\ 3.178,\ 0.173)^\top,\\
\bmu_3
&=
(3.416,\ 3.434,\ 2.326,\ 0.614,\ 4.124,\ 1.855,\ 4.107,\ 1.401,\ 0.054,\ 6.017)^\top.
\end{split}
\end{equation*}
The three $10\times10$ baseline covariance matrices are reported in Appendix~\ref{supp.dcnm}.

The contamination proportions are chosen to match those used in the DCN simulations in Section~\ref{sect.expDCN}. Specifically, for every component $k\in\{1,2,3\}$, we consider
$
(\alpha_{k\mathrm I},\alpha_{k\mathrm R},\alpha_{k\mathrm O})
=
(0.1,0.8,0.1)$ and $(\alpha_{k\mathrm I},\alpha_{k\mathrm R},\alpha_{k\mathrm O})
=
(0.2,0.6,0.2)
$.
The relative covariance multipliers are varied according to $(\eta_{k\mathrm I},\eta_{k\mathrm O})\in\{(0.5,2),(0.5,5),(0.2,2),(0.2,5)\}$, for $k\in\{1,2,3\}$.
Thus, the location and covariance parameters vary across the mixture components, whereas the mixing proportions and relative covariance multipliers are common to all three DCN components.

For each configuration, we consider the sample sizes $n\in\{100,1000,10000\}$. 
In every replication, we fit DCNM models with $K\in\{1,2,3,4\}$ and select the number of components corresponding to the smallest BIC value.

\subsubsection{Model fit and selection}

The detailed results are reported in Appendix~\ref{supp.dcnm}, in Tables~\ref{tab:DCNM_p2_n100}--\ref{tab:DCNM_p10_n10000}.
These tables report the means and standard deviations of the maximized observed-data log-likelihood, BIC, ARI, estimated total variance (TV), and dMSE for each fitted value $K\in\{1,2,3,4\}$ and each simulation
configuration. 
The statistics are computed over $1{,}000$ replications per configuration. 
The $48$ configurations arise from combining the two dimensionality settings, the two mixing-proportion configurations, the four covariance-multiplier configurations, and the three sample sizes.

Table~\ref{tab:icl_supp} reports the proportion of replications in which the BIC selects each of the four candidate values $K\in\{1,2,3,4\}$. 
As shown in the table, the BIC most frequently selects $K=3$, i.e., the true value, in $40$ of the $48$ settings. 
The remaining eight exceptions occur for $p=10$ and $n=100$, where $K=1$ is selected most frequently.
For $p=2$, the correct number of components, $K_{\mathrm{TRUE}}=3$, is selected in $100\%$ of the replications for both $n=1000$ and $n=10000$, across all settings. 
For $n=100$, the corresponding selection rates range from $84.3\%$ to $98.9\%$. 
For $p=10$, the selection rate increases markedly with the sample size. At $n=1000$, the correct number of components is selected in at least $99.5\%$ of the replications, whereas at $n=10000$ it is selected in $100\%$ of the replications. At $n=100$, however, the BIC selects $K=1$ in the vast majority of replications. 
This pattern is primarily attributable to the penalty imposed by the BIC rather than to a failure of parameter estimation. 
For $p=10$, each additional DCN component introduces $p+p(p+1)/2+4=69$ free component-specific parameters. Consequently, increasing the number of components from $K=1$ to $K=3$ adds approximately $140$ free parameters to the model, including the additional outer mixing-proportion parameters.

When the DCNM is fitted with the data-generating number of components, $K=3$, the true partition is recovered accurately and the estimation precision improves with the sample size. 
For
$p=2$, the mean ARI ranges from $0.829$ to $0.939$ at $n=100$ and from $0.864$ to $0.956$ at $n=10000$. 
For $p=10$, it ranges from $0.794$ to
$0.908$ at $n=100$ and from $0.924$ to $0.971$ at $n=10000$.
As expected, classification accuracy deteriorates when $K$ is misspecified.
For $K=2$, two of the three true clusters are merged, resulting in ARI values
that are approximately half those obtained under the correct specification.
For $K=4$, one of the true clusters is split into two fitted components,
with ARI values ranging from $0.76$ to $0.84$.

The dMSE results are consistent with these findings. For $p=2$ and the correct value $K=3$, the dMSE decreases from the range $0.281$--$0.363$ for $n=100$ to $0.002$--$0.003$ for $n=10000$. 
Similarly, for $p=10$, it decreases from $0.222$--$0.230$ for $n=1000$ to $0.021$--$0.023$ for $n=10000$.

\section{Applications to log-returns of energy companies}
\label{sect.application}

In this section, we present two applications based on the daily log-returns of $p=5$ major energy companies: Chevron (CVX), ExxonMobil (XOM), BP p.l.c.\ (BP), Shell plc (SHEL), and Devon Energy (DVN). 
The two applications use different observation windows, which are described in Sections \ref{sect.appl1} and \ref{sect.appl2}.
Adjusted closing prices were obtained from Yahoo Finance using the \texttt{quantmod} \textsf{R} package~\citep{quantmod}, and daily log-returns were computed as $r_t=\log(P_t/P_{t-1})$, where $P_t$ denotes the adjusted closing price on the $t$th trading day.

The five companies operate primarily in the oil and natural-gas sector, so their returns are influenced by common market and energy-price factors.
Consequently, the corresponding return series exhibit substantial positive dependence. 
At the same time, the data contain periods of relatively low volatility interspersed with days characterized by unusually large positive or negative returns. 
These features provide a natural setting for comparing models that differ in their ability to accommodate observations with different levels of variability.

The first application (Section~\ref{sect.appl1}) focuses on the DCN model and its ability to identify inlier and outlier trading days. 
The second application (Section~\ref{sect.appl2}) focuses on the DCNM model and examines whether groups of trading days with distinct dependence structures can be identified. 

\subsection{Application in 2021--2022}\label{sect.appl1}


This first application considers the period from January 2021 to December
2022, which comprises $n=501$ trading days. Pairwise correlations range from
$0.69$ to $0.89$.

\subsubsection{Model comparison}

The N, CN, and DCN models are fitted to the five-dimensional data set of daily log-returns. 
The results are reported in \tablename~\ref{tab:perf_summary}.
The DCN model attains the highest log-likelihood, $7522.51$, and the lowest BIC, $-14895.77$, and is therefore selected as the best-fitting model.
The CN model substantially improves upon the normal model, reducing the BIC by $382.96$ points. 
The additional two parameters of the DCN model lead to a further reduction of $20.98$ BIC points relative to the CN model.
\begin{table}[!ht]
\centering
\caption{Comparison of the normal (N), CN, and DCN models for the five energy
stocks observed in 2021--2022. 
$\Delta\mathrm{BIC}$ denotes the difference
between the BIC of each model and the smallest BIC value.}
\label{tab:perf_summary}
\begin{tabular}{lrrrr}
\toprule
Model & \# Parameters ($m$) & Log-likelihood & BIC & $\Delta\mathrm{BIC}$ \\
\midrule
N      & 20 & 7308.10 & $-14491.83$ & $+403.94$ \\
CN     & 22 & 7505.80 & $-14874.79$ & $+20.98$  \\
DCN    & 24 & $\mathbf{7522.51}$ & $\mathbf{-14895.77}$ & \textemdash \\
\bottomrule
\end{tabular}
\end{table}

According to the fitted DCN model, the regular component accounts for
$63.5\%$ of the observations
($\widehat{\alpha}_{\mathrm R}=0.635$). The inlier and outlier components
account for $24.7\%$
($\widehat{\alpha}_{\mathrm I}=0.247$) and $11.7\%$
($\widehat{\alpha}_{\mathrm O}=0.117$) of the observations, respectively.
The estimated relative covariance multipliers are $\widehat{\eta}_{\mathrm I}=0.306$ and $\widehat{\eta}_{\mathrm O}=4.807$.
Thus, the covariance matrix of the inlier component is approximately $30.6\%$
of the regular covariance matrix $\bSigma$, whereas that of the outlier
component is approximately $4.8$ times larger than $\bSigma$. In terms of
standard deviations, these multipliers correspond to approximately $0.553$
and $2.192$, respectively.
Hence, approximately one quarter of the trading days are associated with a
substantially less variable component, whereas roughly one day in nine is
associated with a component exhibiting substantially greater variability than
the regular component.

\begin{figure}[!ht]
\centering
\includegraphics[width=0.60\textwidth]{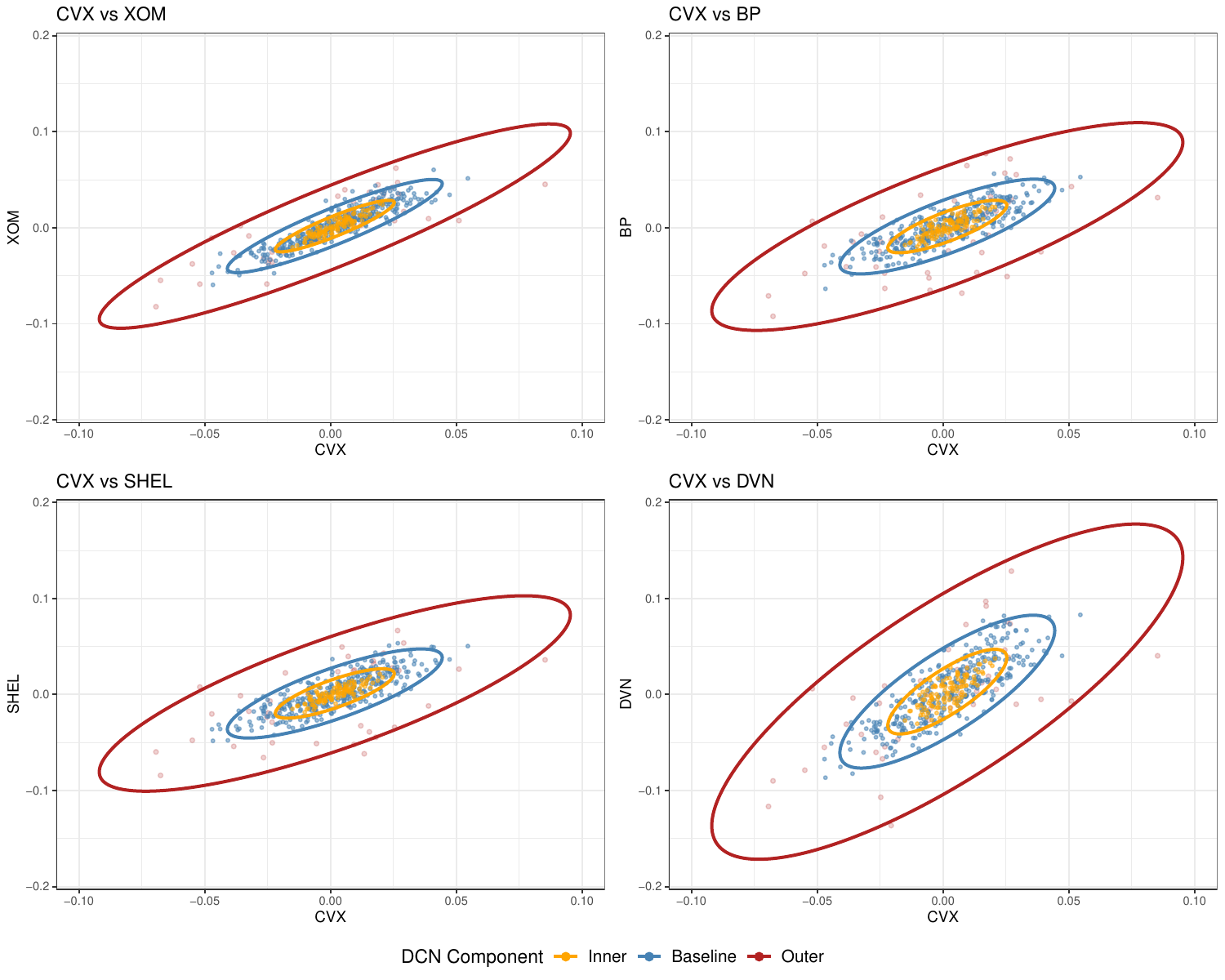}
\caption{Pairwise scatterplots of the CVX returns and the returns of the other
four equities considered in Section~\ref{sect.appl1}. Point colors indicate the
maximum-a-posteriori DCN component assignments: orange, blue, and red denote
the inlier, regular, and outlier components, respectively. The corresponding
$95\%$ probability ellipses are shown using the same color scheme.}
\label{fig:contours}
\end{figure}

To visualize the fit produced by the DCN model, we consider pairwise scatterplots of the CVX returns against the returns of each of the other four
equities, as shown in \figurename~\ref{fig:contours}. 
In each panel, the observations are colored according to their maximum-a-posteriori component assignments: orange, blue,
and red correspond to the inlier, regular, and outlier components,
respectively. The three concentric ellipses represent $95\%$ probability
regions for the corresponding marginal component distributions.
Many inlier observations lie within the orange ellipse, whereas a small
number of observations fall outside the blue ellipse. These patterns suggest
that the DCN model effectively identifies both unusually concentrated and
highly variable trading days.

\subsubsection{Outliers}

The DCN model assigns $46$ trading days, corresponding to $9.2\%$ of the sample, to the outlier component. 
This hard-assignment fraction is slightly below the estimated outlier mixing proportion, $\widehat{\alpha}_{\mathrm O}=0.117$ (or $11.7\%$), because the latter is based
on the average posterior membership probability assigned to the outlier component rather than on the final hard assignments.

\tablename~\ref{tab:extreme_days} reports the five days with the largest absolute
CVX log-returns among those classified as outliers. All five dates occurred in
2022, a year characterized by substantial uncertainty in energy markets
following Russia's invasion of Ukraine, high inflation, and an aggressive
monetary tightening cycle. These common industry-wide shocks provide a
plausible context for the observed extreme returns, although the table does
not establish a specific causal attribution for each event.
The five dates are associated with different types of market news, including
an earnings-related rally, inflation and interest-rate shocks, concerns about
an economic recession, and developments related to the Russia--Ukraine war.
On all five dates, CVX and XOM moved in the same direction, consistent with
the strong positive dependence observed between the two stock-return series.
\begin{table}[!ht]
\centering
\footnotesize
\caption{Five days classified as outliers by the DCN model, ranked by the
absolute CVX log-return. Percentage changes are computed as
$100(e^{r}-1)$ from the log-returns $r$.}
\label{tab:extreme_days}
\setlength{\tabcolsep}{5pt}
\begin{tabular}{lrrrrl}
\toprule
Date & CVX log-return & CVX (\%) & XOM log-return & XOM (\%) & Event context \\
\midrule
2022-07-29 & $+0.0853$ & $+8.90$ & $+0.0453$ & $+4.63$
& Post-earnings rally \\
2022-05-09 & $-0.0694$ & $-6.70$ & $-0.0821$ & $-7.89$
& Inflation and rate shock \\
2022-09-23 & $-0.0676$ & $-6.53$ & $-0.0547$ & $-5.32$
& Hawkish monetary-policy shift \\
2022-06-16 & $-0.0549$ & $-5.35$ & $-0.0376$ & $-3.69$
& Recession concerns \\
2022-03-15 & $-0.0519$ & $-5.06$ & $-0.0586$ & $-5.69$
& Russia--Ukraine escalation \\
\bottomrule
\end{tabular}
\end{table}

\subsubsection{Inliers and quiet periods}

\begin{figure}[!ht]
\centering
\includegraphics[width=0.60\textwidth]{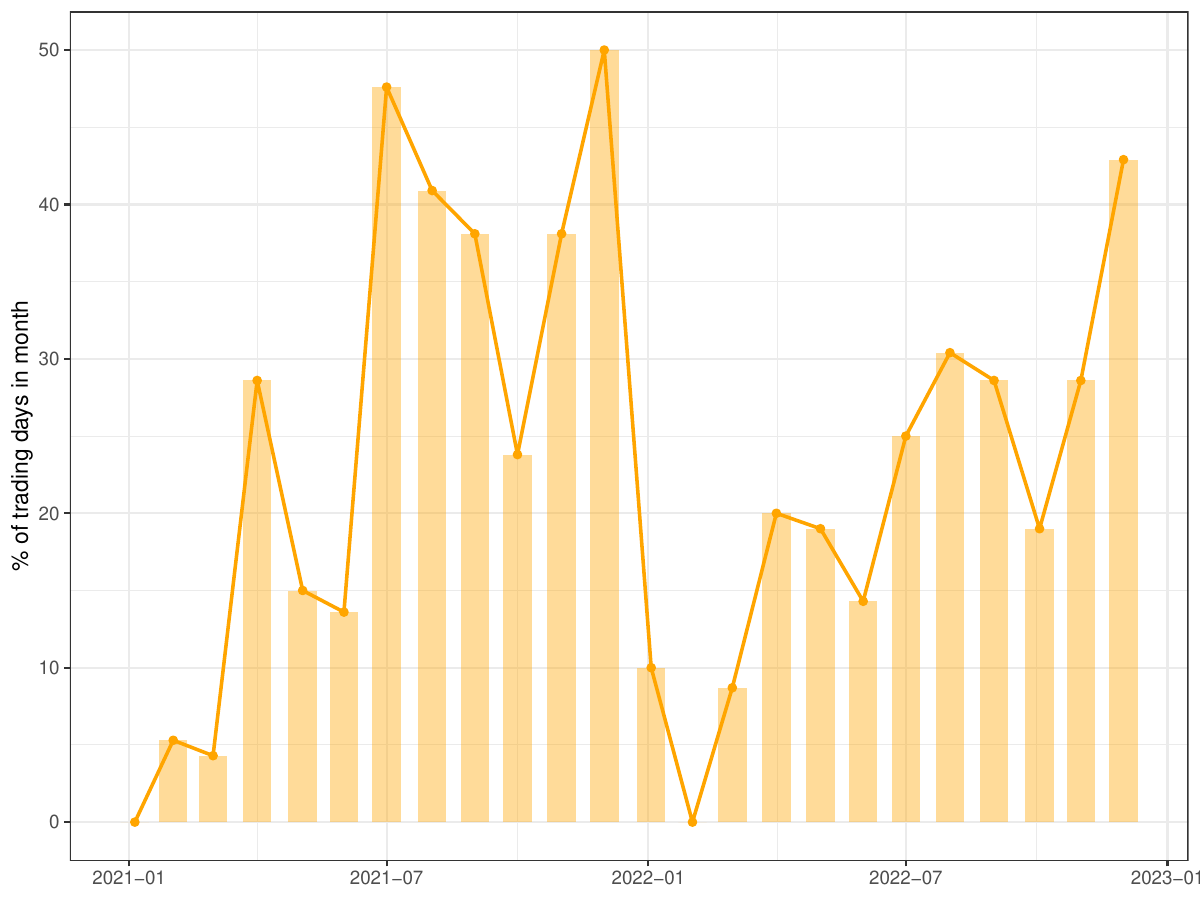}
\caption{Monthly percentage of trading days assigned to the inlier component
by the DCN model for the stock-return data considered in
Section~\ref{sect.appl1}.}
\label{fig:quiet}
\end{figure}

A distinctive feature of the DCN model relative to the CN model is the
additional inlier component, which can identify observations associated with
unusually low variability. In the present application,
$\widehat{\eta}_{\mathrm I}=0.306$, so the estimated covariance matrix of the
inlier component is approximately $30.6\%$ of the estimated regular covariance
matrix. To investigate whether low-volatility trading days tend to occur in
sustained periods, we aggregate the maximum-a-posteriori classifications by
calendar month. The resulting percentages are shown in
\figurename~\ref{fig:quiet}.
Three months exhibit noticeably high proportions of days assigned to the
inlier component: July 2021, with $47.6\%$, December 2021, with $50.0\%$, and
December 2022, with $42.9\%$. More generally, the second half of 2021 appears
to have been relatively calm, followed by a more volatile period at the
beginning of 2022. The proportion of low-volatility days increases again
towards the end of 2022.

The relatively calm period in the second half of 2021 coincided with the
progressive easing of pandemic restrictions, increasing vaccination coverage,
and the recovery of economic activity. The associated recovery in oil demand
may also have contributed to more stable conditions in the energy market.
December 2022 provides another example of a relatively calm period at the end
of an otherwise turbulent year. Following the initial shock associated with
the invasion of Ukraine and sanctions on Russian energy exports, concerns
about possible oil shortages gradually eased as demand weakened and oil prices
declined. These developments provide a plausible economic context for the
higher proportion of days classified as inliers at the end of the sample.

\subsection{Application in 2009--2014}\label{sect.appl2}


This second application considers the period from January 2009 to December 2014, yielding $n=1507$ trading days. 
This period includes the Deepwater Horizon disaster, which began on April 20,
2010, when BP's Macondo well exploded. The resulting oil spill continued for
several months, and the well was eventually sealed on September 19, 2010. The
legal and financial consequences extended over subsequent years, including
major settlements involving BP in 2012 and 2014.

This company-specific shock provides a relevant setting for the DCNM model.
Although the returns of the five companies are strongly influenced by common
energy-market factors, the consequences of the disaster may have generated a
distinct return pattern for BP relative to the other companies. The
application therefore examines whether the DCNM model identifies heterogeneous
groups of trading days associated with different market conditions.

\subsubsection{Model comparison}

DCNM models with $K\in\{1,2,3\}$ outer components were fitted to the five-dimensional data set of daily log-returns. 
The results are reported in \tablename~\ref{tab:dcnm_perf_summary}. The model with $K=2$ attains the smallest
BIC, equal to $-48182.14$, and is therefore selected as the best-fitting
model. Relative to the single-component DCN model, adding a second DCN
component reduces the BIC by $50.49$ points. Although the model with $K=3$
achieves a larger log-likelihood, its BIC is $97.80$ points higher than that
of the model with $K=2$ because of the additional complexity.
\begin{table}[!ht]
\centering
\caption{Comparison of DCNM models for the five energy stocks observed in
2009--2014. $\Delta\mathrm{BIC}$ denotes the difference between the BIC of
each model and the smallest BIC value.}
\label{tab:dcnm_perf_summary}
\begin{tabular}{lrrrr}
\toprule
$K$ & \# Parameters ($m_K$) & Log-likelihood & BIC & $\Delta\mathrm{BIC}$ \\
\midrule
$1$ (DCN) & 24 & 24153.64 & $-48131.65$ & $+50.49$ \\
$2$       & 49 & 24270.36 & $\mathbf{-48182.14}$ & \textemdash \\
$3$       & 74 & 24312.93 & $-48084.34$ & $+97.80$ \\
\bottomrule
\end{tabular}
\end{table}

For the selected model with $K=2$, the estimated outer mixing proportions are $\widehat{\pi}_1=0.914$ and $\widehat{\pi}_2=0.086$. Within the first DCN component, the estimated proportions of the inlier, regular, and outlier subcomponents are $(\widehat{\alpha}_{1\mathrm I},\widehat{\alpha}_{1\mathrm R},\widehat{\alpha}_{1\mathrm O})=(0.353,\,0.498,\,0.150)$, with covariance multipliers $\widehat{\eta}_{1\mathrm I}=0.398$ and $\widehat{\eta}_{1\mathrm O}=3.34$. Within the second DCN component, the corresponding estimates are $(\widehat{\alpha}_{2\mathrm I},\widehat{\alpha}_{2\mathrm R},\widehat{\alpha}_{2\mathrm O})=(0.350,\,0.570,\,0.080)$, with covariance multipliers $\widehat{\eta}_{2\mathrm I}=0.295$ and $\widehat{\eta}_{2\mathrm O}=6.21$.
Thus, the covariance matrix of the inlier subcomponent is approximately
$39.8\%$ of $\widehat{\bSigma}_1$ in the first DCN component and $29.5\%$ of
$\widehat{\bSigma}_2$ in the second. The covariance matrices of the outlier
subcomponents are, respectively, $3.34$ and $6.21$ times larger than the
corresponding regular covariance matrices. In terms of standard deviations,
these factors correspond to approximately $1.83$ and $2.49$.
The second DCN component is therefore associated with a more dispersed
distribution, particularly through its larger outlier covariance multiplier.
This result is consistent with the possibility that the Deepwater Horizon
disaster and its subsequent consequences generated a return pattern for BP
that differed from the common movement of the other energy companies. We
refer to the two fitted clusters as the co-movement and BP-decoupled
clusters, respectively.

The estimated mixing proportions are posterior quantities and need not
coincide with the proportions obtained from hard maximum-a-posteriori
classifications. The temporal distribution of the latter is examined in
\tablename~\ref{tab:years}, which reports the number of trading days assigned to
the BP-decoupled cluster in each year. Among the $69$ days assigned to this
cluster, $32$ occurred in 2010, and $28$ of these fell between April 20 and
September 19, 2010, the period spanning the Deepwater Horizon disaster.
\begin{table}
\centering
\caption{Number of trading days assigned to the BP-decoupled cluster in each year.}
\label{tab:years}
\begin{tabular}{lrrrrrr}
\toprule
Year & 2009 & 2010 & 2011 & 2012 & 2013 & 2014 \\
\midrule
Days & 2 & 32 & 13 & 7 & 8 & 7 \\
\bottomrule
\end{tabular}
\end{table}

\begin{figure}[!ht]
\centering
\includegraphics[width=0.60\textwidth]{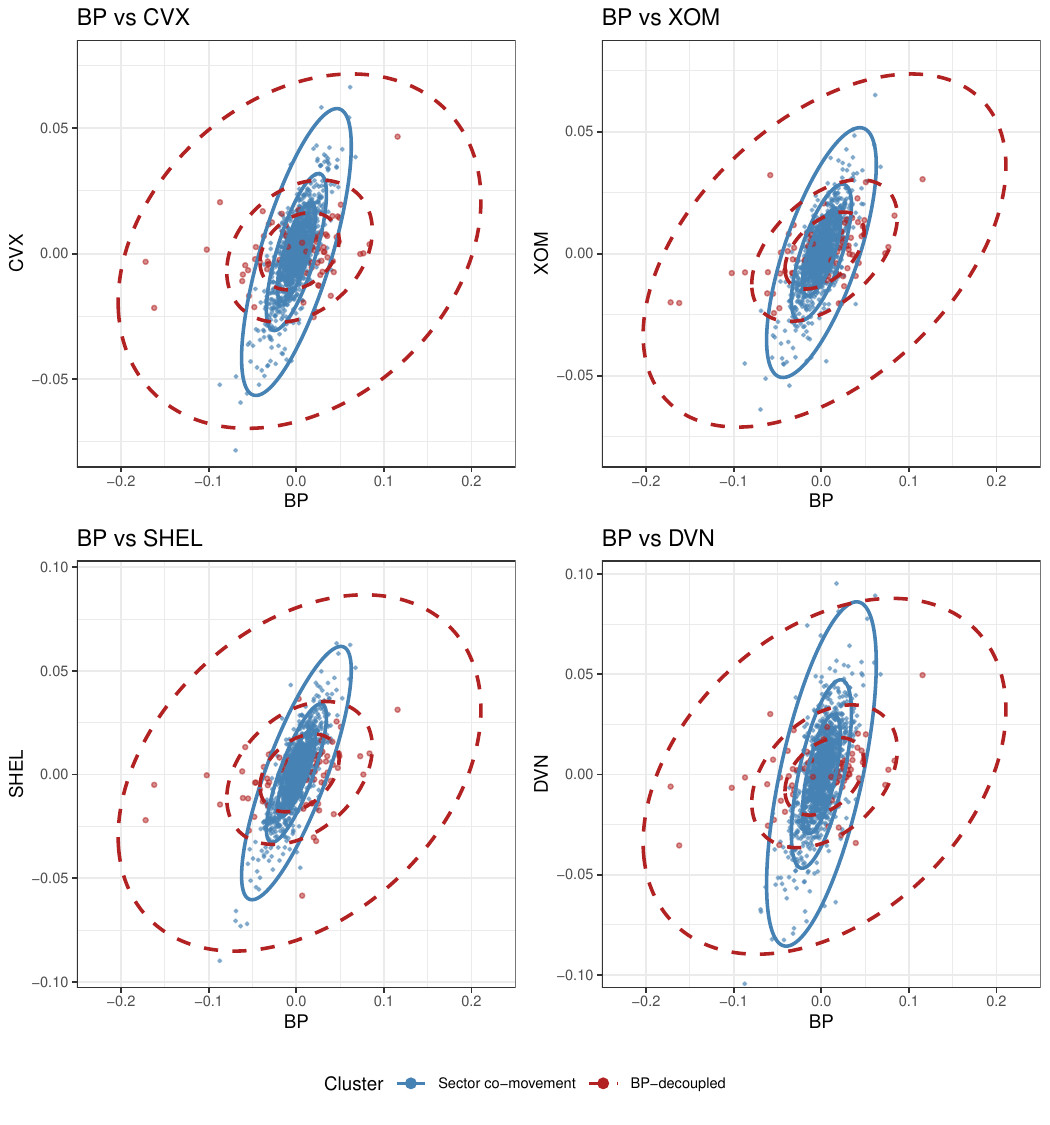}
\caption{Pairwise scatterplots of BP returns against the returns of the other
four energy companies considered in Section~\ref{sect.appl2}. Point colors
indicate the DCNM outer-cluster assignments: blue and red denote the
co-movement and BP-decoupled clusters, respectively. Solid and dashed
ellipses correspond to the co-movement and BP-decoupled clusters,
respectively. Within each cluster, the three ellipses represent the inlier,
regular, and outlier subcomponents.}
\label{fig:dcnm_contours}
\end{figure}

To visualize the fitted DCNM model, we consider biplots of BP returns
against the returns of each of the other four companies, as shown in
\figurename~\ref{fig:dcnm_contours}. The observations are colored according to
their estimated outer-cluster assignment: blue and red represent the
co-movement and BP-decoupled clusters, respectively. The solid and dashed
ellipses correspond to the first and second DCN clusters, respectively, and
the three ellipses within each cluster represent the inlier, regular, and
outlier subcomponents. All ellipses are $95\%$ probability regions for the
corresponding bivariate marginal distributions.
The ellipses associated with the co-movement cluster are generally narrower
and oriented along the positive association between BP and the other
companies. In contrast, those associated with the BP-decoupled cluster are
wider, particularly in the BP direction, and indicate weaker co-movement
between BP and the other stocks.

\subsubsection{Outliers}

In addition to assigning each trading day to one of the two outer DCN
components, the DCNM model assigns it to one of the three subcomponents
within the selected DCN component. \tablename~\ref{tab:dcnm_sub} summarizes these
assignments. Overall, $158$ trading days are assigned to an outlier
subcomponent: $152$ belong to the co-movement cluster and $6$ to the
BP-decoupled cluster.
The outlier assignments in the two clusters exhibit different temporal
patterns. The outlier days within the co-movement cluster are mostly
associated with broad market shocks. In particular, $65$ of the $152$ such
days occurred in 2009, during the aftermath of the global financial crisis.
The months with the largest numbers of outlier assignments were March 2009,
with $15$ days, February 2009, with $11$ days, and January 2009, with
$10$ days.
By contrast, the six outlier days assigned to the BP-decoupled cluster appear
to be more closely associated with the Deepwater Horizon disaster than with
general market turbulence. Five of these six days---April 29 and June 1, 8,
9, and 10, 2010---fall within the period between the explosion of the
Macondo well and its final sealing. They also correspond to some of the
largest absolute BP log-returns observed in the sample.
\begin{table}[!ht]
\centering
\caption{Number of trading days assigned to each subcomponent within the two
DCN components. The values in parentheses are the corresponding fitted mixing
proportions and need not coincide with the proportions obtained from hard
assignments.}
\label{tab:dcnm_sub}
\footnotesize
\setlength{\tabcolsep}{3pt}
\begin{tabular}{lrrrr}
\toprule
Cluster & Inlier & Regular & Outlier & Total \\
\midrule
Co-movement
& 564 ($\widehat{\alpha}_{1\mathrm I}=0.353$)
& 722 ($\widehat{\alpha}_{1\mathrm R}=0.498$)
& 152 ($\widehat{\alpha}_{1\mathrm O}=0.150$)
& 1438 ($\widehat{\pi}_1=0.914$) \\
BP-decoupled
& 21 ($\widehat{\alpha}_{2\mathrm I}=0.350$)
& 42 ($\widehat{\alpha}_{2\mathrm R}=0.570$)
& 6 ($\widehat{\alpha}_{2\mathrm O}=0.080$)
& 69 ($\widehat{\pi}_2=0.086$) \\
\bottomrule
\end{tabular}
\end{table}

\subsubsection{Inliers}

\begin{figure}
\centering
\includegraphics[width=0.60\textwidth]{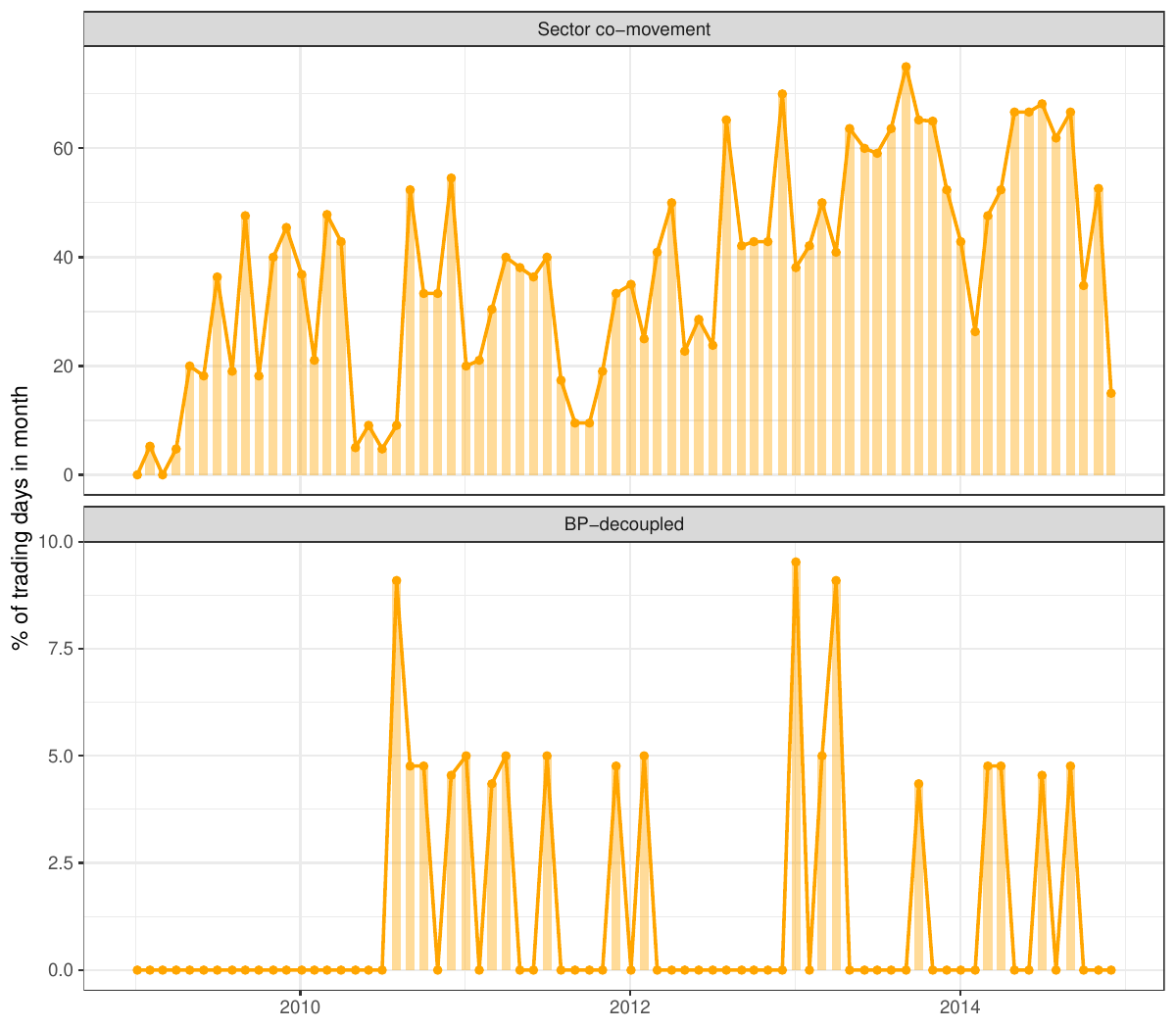}
\caption{Monthly percentage of trading days assigned to the inlier
subcomponent of the co-movement cluster (top) and of the BP-decoupled cluster
(bottom) by the DCNM model for the stock-return data considered in
Section~\ref{sect.appl2}.}
\label{fig:dcnm.quiet}
\end{figure}

As shown in \tablename~\ref{tab:dcnm_sub}, the two inlier subcomponents contain
$585$ trading days under the hard maximum-a-posteriori assignments: $564$
belong to the co-movement cluster and $21$ to the BP-decoupled cluster. As in
the DCN application, we aggregate these classifications by calendar month to
investigate whether inlier days tend to occur in sustained periods. The
results are presented in \figurename~\ref{fig:dcnm.quiet}.

In the co-movement cluster, shown in the top panel of
\figurename~\ref{fig:dcnm.quiet}, the proportion of inlier days generally
increases over the observation period. The three months with the highest
proportions are September 2013, with $75.0\%$, December 2012, with $70.0\%$,
and July 2014, with $68.2\%$. By contrast, the lowest proportions occur in
January, March, and April 2009, around the aftermath of the global financial
crisis. The extended calm period observed during 2013--2014 is consistent with
the period of relatively low volatility and sustained stock-market gains
discussed by~\citet{bekaert2014}. The bottom panel of
\figurename~\ref{fig:dcnm.quiet} shows a different pattern for the
BP-decoupled cluster: its $21$ inlier days are distributed over $18$ different
months and therefore do not form similarly sustained periods. Moreover, these
days need not correspond to globally calm trading days, since their mean
absolute BP log-return is still $2.43\%$.


\section{Discussion}
\label{sect.disc}

In this paper, we introduced the doubly contaminated normal (DCN) distribution. 
It combines a regular Gaussian component with an inlier component
having a deflated covariance matrix and an outlier component having an
inflated covariance matrix. The terms inlier and outlier are defined relative
to the regular Gaussian mechanism and do not require either component to
represent a minority of the observations. 
We also introduced the DCN mixture (DCNM) model, in which the outer mixture components accommodate heterogeneous groups while
the three DCN subcomponents describe regular, inlier, and outlier behavior within each group.
We established identifiability results for both models under appropriate
non-degeneracy and separation conditions. We also developed ECM algorithms
for ML estimation and an empirical information-matrix approach for assessing the variability of the resulting estimates. 


The simulation studies reported in Section~\ref{sect.sim} and Appendix~\ref{sect.sim.comp} show that the proposed models become increasingly reliable as the sample size grows. Parameter recovery and BIC-based model selection improve with sample size, while the DCN model is particularly favored when the inlier component exhibits stronger covariance deflation. For the DCNM, BIC recovers the data-generating number of outer components in most settings and almost systematically for moderate and large sample sizes.

The two applications to daily log-returns of five energy companies, covering
the periods 2021--2022 and 2009--2014, respectively, illustrate the practical
interpretation of the proposed models. In the 2021--2022 application discussed in
Section~\ref{sect.appl1}, the DCN model provides a better fit than both the
normal and CN models. Its inlier and outlier components identify trading days
and periods with relatively lower and higher variability, respectively,
relative to the regular covariance structure. In the 2009--2014 application
discussed in Section~\ref{sect.appl2}, the DCNM model identifies two groups of
trading days with distinct dependence patterns: a predominant co-movement
group and a smaller BP-decoupled group. The latter is associated with a return
pattern consistent with the company-specific consequences of the Deepwater
Horizon disaster, although the statistical analysis alone does not establish a
causal relationship. These results are consistent with the broader use of
CN components for robust model-based clustering
\citep{punzo2016parsimonious,farcomeni2020robust,punzo2021multiple}.

Several extensions of the DCNM are possible. Three natural directions are
parsimonious covariance structures, time-varying outer-component memberships,
and covariates. Because the baseline covariance matrices contribute
$Kp(p+1)/2$ free parameters, eigen-, factor-analytic, and
variance--correlation decompositions could be used for parsimonious DCNM
formulations, following the corresponding normal- and CN-mixture literature
\citep{banfield1993,Cele:Gova:Gaus:1995,mcnicholas2008,biernacki2014stable,
punzo2016parsimonious,punzo2020high}. For longitudinal or time-series data, a
hidden Markov formulation could let the outer DCN label evolve over time and
represent persistent regimes; CN-HMM models provide a direct starting point
\citep{punzo2016hmm}. Fixed covariates could enter DCN regression mixtures
through component means, mixing proportions, or covariance multipliers,
whereas random covariates could be modelled jointly with the responses, as in
related CN regression mixtures \citep{mazza2020mixtures,punzo2017robust}.
These blocks may also be combined, building on CN models that combine hidden
Markov structures with fixed or random covariates
\citep{maruotti2017timevarying,punzo2021hmrm}. A unified dynamic DCNM would
be useful for heterogeneous longitudinal and financial data, but its
estimation, identifiability, and model-selection properties would require
further study.

\clearpage
\appendix
\setcounter{section}{0}
\renewcommand{\thesection}{\Alph{section}}
\renewcommand{\theequation}{\thesection\arabic{equation}}
\renewcommand{\thetable}{\thesection\arabic{table}}
\renewcommand{\thefigure}{\thesection\arabic{figure}}
\makeatletter
\@addtoreset{equation}{section}
\@addtoreset{table}{section}
\@addtoreset{figure}{section}
\makeatother

\input{Appendices.tex}

%
%
%

\bibliographystyle{abbrvnat}
\bibliography{References}

\end{document}

%% file: Appendices.tex
\section{Proofs and technical details}
\label{supp.tech}

The proofs of the main theoretical results and the detailed construction of
the empirical information matrix are collected here to keep the main text
focused on the model, its estimation procedure, and its empirical behavior.
\input{Proofs.tex}
\input{StandardErrors.tex}

\section{Additional results for the DCN simulations}
\label{supp.dcn}

\subsection{Parameter estimates for $p = 2$}
\label{supp.dcn.p2}

\tablename~\ref{tab:dcn_params_p2} reports the mean and standard deviation of the parameter estimates over $N = 1000$ replications for $p = 2$, discussed in Section~\ref{sect.expDCN} of the main paper.
\begin{sidewaystable}[!ht]
\centering
\caption{DCN parameter estimates for $p=2$: mean (SD)}
\label{tab:dcn_params_p2}
\scriptsize
\setlength{\tabcolsep}{6pt}
\renewcommand{\arraystretch}{1.2}
\begin{tabular}{c|l|cc|cc|cc|cc}
\toprule
\multirow{3}{*}{$n$} & \multirow{3}{*}{Parameter} & \multicolumn{8}{c}{$(\eta_{\mathrm{I}}^\ast, \eta_{\mathrm{O}})$} \\
\cline{3-10}
& & \multicolumn{2}{c|}{$(2,2)$} & \multicolumn{2}{c|}{$(2,5)$} & \multicolumn{2}{c|}{$(5,2)$} & \multicolumn{2}{c}{$(5,5)$} \\
\cline{3-10}
& & {\scriptsize $(0.1,0.8,0.1)$} & {\scriptsize $(0.2,0.6,0.2)$} &
    {\scriptsize $(0.1,0.8,0.1)$} & {\scriptsize $(0.2,0.6,0.2)$} &
    {\scriptsize $(0.1,0.8,0.1)$} & {\scriptsize $(0.2,0.6,0.2)$} &
    {\scriptsize $(0.1,0.8,0.1)$} & {\scriptsize $(0.2,0.6,0.2)$} \\
\midrule
\multirow{10}{*}{100} & $\widehat{\mu}_1$ (6.987) &
6.984 (0.067) & 6.989 (0.071) & 6.987 (0.071) & 6.985 (0.076) & 6.984 (0.069) & 6.986 (0.062) & 6.983 (0.067) & 6.986 (0.067) \\
 & $\widehat{\mu}_2$ (5.565) &
5.567 (0.127) & 5.562 (0.127) & 5.563 (0.131) & 5.563 (0.142) & 5.562 (0.123) & 5.568 (0.120) & 5.563 (0.129) & 5.557 (0.123) \\
 & $\widehat{\Sigma}_{11}$ (0.434) &
0.452 (0.100) & 0.458 (0.122) & 0.447 (0.135) & 0.481 (0.202) & 0.449 (0.110) & 0.457 (0.144) & 0.455 (0.136) & 0.486 (0.208) \\
 & $\widehat{\Sigma}_{21}$ (0.383) &
0.399 (0.116) & 0.406 (0.135) & 0.393 (0.151) & 0.424 (0.199) & 0.399 (0.132) & 0.400 (0.153) & 0.402 (0.150) & 0.428 (0.203) \\
 & $\widehat{\Sigma}_{22}$ (1.524) &
1.586 (0.345) & 1.604 (0.428) & 1.574 (0.469) & 1.673 (0.700) & 1.577 (0.382) & 1.603 (0.504) & 1.600 (0.481) & 1.706 (0.714) \\
 & $\widehat{\alpha}_{\mathrm{I}}$ (0.1/0.2) &
0.142 (0.077) & 0.163 (0.090) & 0.181 (0.094) & 0.235 (0.116) & 0.158 (0.088) & 0.208 (0.112) & 0.196 (0.111) & 0.250 (0.126) \\
 & $\widehat{\alpha}_{\mathrm{R}}$ (0.8/0.6) &
0.724 (0.105) & 0.686 (0.124) & 0.687 (0.129) & 0.567 (0.148) & 0.696 (0.116) & 0.614 (0.153) & 0.671 (0.137) & 0.548 (0.155) \\
 & $\widehat{\alpha}_{\mathrm{O}}$ (0.1/0.2) &
0.134 (0.061) & 0.151 (0.080) & 0.132 (0.086) & 0.198 (0.094) & 0.147 (0.069) & 0.178 (0.102) & 0.133 (0.087) & 0.202 (0.097) \\
 & $\widehat{\eta}_{\mathrm{I}}^\ast$ (2 or 5) &
14.59 (135.0) & 10.06 (48.77) & 9.473 (77.84) & 7.637 (73.45) & 20.19 (171.4) & 26.71 (139.7) & 46.07 (566.8) & 13.61 (93.77) \\
 & $\widehat{\eta}_{\mathrm{O}}$ (2 or 5) &
1.865 (1.508) & 2.182 (1.458) & 5.373 (3.300) & 5.387 (2.229) & 1.812 (1.442) & 2.191 (1.495) & 5.236 (3.061) & 5.254 (2.167) \\
\midrule

\multirow{10}{*}{1000} & $\widehat{\mu}_1$ (6.987) &
6.986 (0.022) & 6.988 (0.022) & 6.987 (0.021) & 6.987 (0.023) & 6.987 (0.021) & 6.987 (0.019) & 6.986 (0.021) & 6.987 (0.020) \\
 & $\widehat{\mu}_2$ (5.565) &
5.564 (0.040) & 5.567 (0.041) & 5.567 (0.041) & 5.565 (0.042) & 5.565 (0.038) & 5.566 (0.036) & 5.565 (0.042) & 5.563 (0.038) \\
 & $\widehat{\Sigma}_{11}$ (0.434) &
0.441 (0.031) & 0.449 (0.048) & 0.450 (0.042) & 0.448 (0.055) & 0.445 (0.036) & 0.454 (0.060) & 0.454 (0.042) & 0.452 (0.061) \\
 & $\widehat{\Sigma}_{21}$ (0.383) &
0.390 (0.036) & 0.396 (0.048) & 0.398 (0.045) & 0.396 (0.055) & 0.392 (0.041) & 0.401 (0.058) & 0.400 (0.046) & 0.401 (0.061) \\
 & $\widehat{\Sigma}_{22}$ (1.524) &
1.545 (0.108) & 1.573 (0.164) & 1.583 (0.148) & 1.573 (0.195) & 1.562 (0.126) & 1.595 (0.206) & 1.588 (0.150) & 1.588 (0.209) \\
 & $\widehat{\alpha}_{\mathrm{I}}$ (0.1/0.2) &
0.129 (0.023) & 0.157 (0.046) & 0.172 (0.033) & 0.218 (0.045) & 0.130 (0.043) & 0.206 (0.056) & 0.150 (0.057) & 0.218 (0.056) \\
 & $\widehat{\alpha}_{\mathrm{R}}$ (0.8/0.6) &
0.757 (0.046) & 0.701 (0.072) & 0.729 (0.040) & 0.588 (0.056) & 0.746 (0.062) & 0.630 (0.074) & 0.751 (0.058) & 0.588 (0.055) \\
 & $\widehat{\alpha}_{\mathrm{O}}$ (0.1/0.2) &
0.115 (0.034) & 0.141 (0.048) & 0.099 (0.027) & 0.194 (0.035) & 0.124 (0.037) & 0.164 (0.059) & 0.099 (0.027) & 0.195 (0.037) \\
 & $\widehat{\eta}_{\mathrm{I}}^\ast$ (2 or 5) &
2.365 (3.737) & 2.643 (1.307) & 2.129 (4.253) & 2.269 (1.178) & 5.189 (3.722) & 5.565 (1.602) & 6.105 (36.01) & 5.231 (1.628) \\
 & $\widehat{\eta}_{\mathrm{O}}$ (2 or 5) &
2.007 (0.795) & 2.216 (0.595) & 4.971 (0.797) & 5.003 (0.573) & 1.962 (0.883) & 2.100 (0.576) & 4.961 (0.797) & 4.961 (0.603) \\
\midrule

\multirow{10}{*}{10000} & $\widehat{\mu}_1$ (6.987) &
6.987 (0.007) & 6.987 (0.007) & 6.987 (0.007) & 6.987 (0.007) & 6.987 (0.007) & 6.987 (0.006) & 6.987 (0.007) & 6.987 (0.006) \\
 & $\widehat{\mu}_2$ (5.565) &
5.564 (0.013) & 5.565 (0.013) & 5.565 (0.013) & 5.566 (0.013) & 5.565 (0.012) & 5.566 (0.012) & 5.565 (0.012) & 5.566 (0.012) \\
 & $\widehat{\Sigma}_{11}$ (0.434) &
0.439 (0.010) & 0.449 (0.009) & 0.457 (0.011) & 0.453 (0.016) & 0.438 (0.011) & 0.446 (0.013) & 0.455 (0.015) & 0.455 (0.021) \\
 & $\widehat{\Sigma}_{21}$ (0.383) &
0.388 (0.011) & 0.396 (0.012) & 0.403 (0.012) & 0.400 (0.016) & 0.387 (0.012) & 0.394 (0.014) & 0.402 (0.015) & 0.402 (0.020) \\
 & $\widehat{\Sigma}_{22}$ (1.524) &
1.542 (0.035) & 1.576 (0.034) & 1.604 (0.039) & 1.589 (0.058) & 1.536 (0.040) & 1.566 (0.045) & 1.599 (0.053) & 1.599 (0.071) \\
 & $\widehat{\alpha}_{\mathrm{I}}$ (0.1/0.2) &
0.131 (0.004) & 0.150 (0.004) & 0.174 (0.004) & 0.220 (0.007) & 0.128 (0.021) & 0.196 (0.013) & 0.149 (0.029) & 0.223 (0.020) \\
 & $\widehat{\alpha}_{\mathrm{R}}$ (0.8/0.6) &
0.746 (0.008) & 0.718 (0.008) & 0.731 (0.009) & 0.589 (0.014) & 0.742 (0.026) & 0.648 (0.017) & 0.756 (0.029) & 0.585 (0.018) \\
 & $\widehat{\alpha}_{\mathrm{O}}$ (0.1/0.2) &
0.123 (0.006) & 0.132 (0.005) & 0.094 (0.008) & 0.191 (0.011) & 0.130 (0.009) & 0.156 (0.006) & 0.095 (0.009) & 0.191 (0.012) \\
 & $\widehat{\eta}_{\mathrm{I}}^\ast$ (2 or 5) &
1.977 (0.277) & 2.515 (0.177) & 1.907 (0.177) & 2.115 (0.194) & 4.139 (0.793) & 5.269 (0.304) & 3.942 (0.756) & 4.834 (0.332) \\
 & $\widehat{\eta}_{\mathrm{O}}$ (2 or 5) &
1.839 (0.137) & 2.164 (0.099) & 4.886 (0.255) & 4.912 (0.173) & 1.824 (0.138) & 2.094 (0.119) & 4.895 (0.264) & 4.873 (0.191) \\
\bottomrule
\end{tabular}
\vspace{0.5em}
\end{sidewaystable}

\clearpage

\subsection{Parameter estimates for $p = 10$}
\label{supp.dcn.p10}

\input{DCN_p10_truth.tex}
The estimates of the mixing proportions and deflation/inflation parameters are reported in \tablename~\ref{tab:dcn_params_p10}.

\begin{sidewaystable}[!h]
\centering
\caption{DCN parameter estimates for $p = 10$: Monte Carlo mean (standard deviation) of the mixing proportions and the inflate/deflate parameters over $N = 1000$ replications.}
\label{tab:dcn_params_p10}

\scriptsize
\setlength{\tabcolsep}{4pt}
\renewcommand{\arraystretch}{1.2}
\begin{tabular}{c|l|cc|cc|cc|cc}
\toprule
\multirow{3}{*}{$n$} & \multirow{3}{*}{Parameter} & \multicolumn{8}{c}{$(\eta_{\mathrm{I}}^\ast, \eta_{\mathrm{O}})$} \\
\cline{3-10}
& & \multicolumn{2}{c|}{$(2,2)$} & \multicolumn{2}{c|}{$(2,5)$} & \multicolumn{2}{c|}{$(5,2)$} & \multicolumn{2}{c}{$(5,5)$} \\
\cline{3-10}
& & {\scriptsize $(0.1,0.8,0.1)$} & {\scriptsize $(0.2,0.6,0.2)$} &
    {\scriptsize $(0.1,0.8,0.1)$} & {\scriptsize $(0.2,0.6,0.2)$} &
    {\scriptsize $(0.1,0.8,0.1)$} & {\scriptsize $(0.2,0.6,0.2)$} &
    {\scriptsize $(0.1,0.8,0.1)$} & {\scriptsize $(0.2,0.6,0.2)$} \\
\midrule
\multirow{5}{*}{100} & $\widehat{\alpha}_{\mathrm{I}}$ (0.1/0.2) &
0.099 (0.086) & 0.197 (0.125) & 0.154 (0.123) & 0.327 (0.189) & 0.105 (0.044) & 0.203 (0.051) & 0.107 (0.045) & 0.201 (0.050) \\
 & $\widehat{\alpha}_{\mathrm{R}}$ (0.8/0.6) &
0.810 (0.121) & 0.637 (0.162) & 0.747 (0.131) & 0.479 (0.202) & 0.792 (0.105) & 0.608 (0.126) & 0.793 (0.054) & 0.601 (0.060) \\
 & $\widehat{\alpha}_{\mathrm{O}}$ (0.1/0.2) &
0.091 (0.076) & 0.166 (0.107) & 0.099 (0.036) & 0.195 (0.046) & 0.103 (0.103) & 0.189 (0.129) & 0.100 (0.036) & 0.198 (0.046) \\
 & $\widehat{\eta}_{\mathrm{I}}^\ast$ (2 or 5) &
2.668 (3.296) & 2.548 (1.798) & 2.119 (1.784) & 2.254 (2.269) & 5.675 (2.644) & 5.435 (1.006) & 5.522 (1.961) & 5.272 (0.923) \\
 & $\widehat{\eta}_{\mathrm{O}}$ (2 or 5) &
2.096 (0.983) & 2.151 (0.748) & 5.131 (1.019) & 4.872 (0.914) & 2.076 (0.958) & 2.064 (0.667) & 5.090 (1.027) & 5.073 (0.729) \\
\midrule

\multirow{5}{*}{1000} & $\widehat{\alpha}_{\mathrm{I}}$ (0.1/0.2) &
0.099 (0.027) & 0.203 (0.046) & 0.178 (0.052) & 0.300 (0.107) & 0.101 (0.013) & 0.201 (0.014) & 0.101 (0.013) & 0.201 (0.014) \\
 & $\widehat{\alpha}_{\mathrm{R}}$ (0.8/0.6) &
0.810 (0.042) & 0.616 (0.056) & 0.723 (0.054) & 0.502 (0.105) & 0.802 (0.027) & 0.615 (0.037) & 0.800 (0.016) & 0.599 (0.017) \\
 & $\widehat{\alpha}_{\mathrm{O}}$ (0.1/0.2) &
0.090 (0.030) & 0.180 (0.039) & 0.098 (0.010) & 0.198 (0.013) & 0.097 (0.026) & 0.184 (0.037) & 0.100 (0.011) & 0.200 (0.014) \\
 & $\widehat{\eta}_{\mathrm{I}}^\ast$ (2 or 5) &
2.070 (0.295) & 2.059 (0.171) & 1.791 (0.312) & 1.917 (0.187) & 5.018 (0.357) & 5.077 (0.264) & 5.018 (0.361) & 4.995 (0.217) \\
 & $\widehat{\eta}_{\mathrm{O}}$ (2 or 5) &
2.059 (0.186) & 2.029 (0.131) & 4.890 (0.259) & 4.737 (0.327) & 2.013 (0.167) & 2.028 (0.112) & 5.011 (0.266) & 5.007 (0.193) \\
\midrule

\multirow{5}{*}{10000} & $\widehat{\alpha}_{\mathrm{I}}$ (0.1/0.2) &
0.099 (0.005) & 0.202 (0.012) & 0.197 (0.011) & 0.277 (0.035) & 0.101 (0.004) & 0.201 (0.005) & 0.101 (0.004) & 0.201 (0.005) \\
 & $\widehat{\alpha}_{\mathrm{R}}$ (0.8/0.6) &
0.818 (0.010) & 0.624 (0.017) & 0.705 (0.013) & 0.525 (0.035) & 0.802 (0.006) & 0.622 (0.012) & 0.799 (0.005) & 0.599 (0.006) \\
 & $\widehat{\alpha}_{\mathrm{O}}$ (0.1/0.2) &
0.083 (0.007) & 0.174 (0.012) & 0.098 (0.003) & 0.198 (0.004) & 0.097 (0.005) & 0.177 (0.011) & 0.100 (0.003) & 0.200 (0.004) \\
 & $\widehat{\eta}_{\mathrm{I}}^\ast$ (2 or 5) &
2.066 (0.065) & 2.062 (0.049) & 1.698 (0.043) & 1.879 (0.058) & 4.979 (0.111) & 5.075 (0.079) & 4.972 (0.108) & 4.985 (0.069) \\
 & $\widehat{\eta}_{\mathrm{O}}$ (2 or 5) &
2.078 (0.049) & 2.032 (0.041) & 4.851 (0.077) & 4.801 (0.104) & 2.011 (0.044) & 2.033 (0.034) & 5.001 (0.081) & 5.005 (0.062) \\
\bottomrule
\end{tabular}
\end{sidewaystable}




%

The estimates of $\bmu$ and $\bSigma$ are reported in
Sections~\ref{SM:DCN 100}, \ref{SM:DCN 1000}, and
\ref{SM:DCN 10000}, corresponding to the sample sizes $n=100$,
$n=1000$, and $n=10000$, respectively. They are presented using the
notation introduced in Section~\ref{sect.sim}. 
In particular, the simulation configurations are indexed by the mixing proportions $(\alpha_{\mathrm I},\alpha_{\mathrm R},\alpha_{\mathrm O})$ and by the equivalent covariance-scale factors
$(\eta_{\mathrm I}^{\ast},\eta_{\mathrm O})$, where
$\eta_{\mathrm I}^{\ast}=1/\eta_{\mathrm I}>1$.
The entries of $\widehat{\bmu}$ are reported as empirical means over
$N=1000$ replications, with the corresponding empirical standard
deviations given in parentheses. For $\widehat{\bSigma}$, the lower-triangular
entries report the empirical means of the covariance estimates, whereas the
corresponding entries in the strict upper triangle report their empirical
standard deviations. Each diagonal entry is reported as mean (standard
deviation).

\subsubsection{Estimates of $\bmu$ and $\bSigma$ for $n = 100$}
\label{SM:DCN 100}

\noindent $(\alpha_{\mathrm I},\alpha_{\mathrm R},\alpha_{\mathrm O}) = (0.1,0.8,0.1)\quad \text{and}\quad(\eta_{\mathrm I}^{\ast},\eta_{\mathrm O}) = (2,2)$:

\begingroup\setlength{\arraycolsep}{4pt}
\[
\fitwidth{$\displaystyle
\widehat{\bmu} = 

$}
\]
\endgroup


\subsubsection{Estimates of $\bmu$ and $\bSigma$ for $n = 1000$}
\label{SM:DCN 1000}

\noindent $(\alpha_{\mathrm I},\alpha_{\mathrm R},\alpha_{\mathrm O}) = (0.1,0.8,0.1)\quad \text{and}\quad(\eta_{\mathrm I}^{\ast},\eta_{\mathrm O}) = (2,2)$:
\begingroup\setlength{\arraycolsep}{4pt}
\[
\fitwidth{$\displaystyle
\widehat{\bmu} = %
$}
\]
\endgroup


\subsubsection{Estimates of $\bmu$ and $\bSigma$ for $n = 10000$}
\label{SM:DCN 10000}

$(\alpha_{\mathrm I},\alpha_{\mathrm R},\alpha_{\mathrm O}) = (0.1,0.8,0.1)\quad \text{and}\quad (\eta_{\mathrm I}^{\ast},\eta_{\mathrm O}) = (2,2)$:
\begingroup\setlength{\arraycolsep}{4pt}
\[
\fitwidth{$\displaystyle
\widehat{\bmu} = %
$}
\]
\endgroup

\clearpage

\subsection{Model fit}
\label{supp.dcn.fit}

\tablename s~\ref{tab:dcn_main_p2} and~\ref{tab:dcn_main_p10} report the log-likelihood, BIC, ARI, total variance, and dMSE for all configurations with $p = 2$ and $p = 10$, respectively, as discussed in Section~\ref{sect.fit} of the main paper.
\begin{sidewaystable}[!ht]
\centering
\caption{DCN simulation results ($p=2$): mean with SD below}
\label{tab:dcn_main_p2}
\scriptsize
\setlength{\tabcolsep}{4pt}
\renewcommand{\arraystretch}{1.2}
\begin{tabular}{c|l|cc|cc|cc|cc}
\toprule
\multirow{3}{*}{$n$} & \multirow{3}{*}{Metric} & \multicolumn{8}{c}{$(\eta_{\mathrm{I}}^\ast, \eta_{\mathrm{O}})$} \\
\cline{3-10}
& & \multicolumn{2}{c|}{$(2,2)$} & \multicolumn{2}{c|}{$(2,5)$} & \multicolumn{2}{c|}{$(5,2)$} & \multicolumn{2}{c}{$(5,5)$} \\
\cline{3-10}
& & {\scriptsize (0.1,0.8,0.1)} & {\scriptsize (0.2,0.6,0.2)} &
    {\scriptsize (0.1,0.8,0.1)} & {\scriptsize (0.2,0.6,0.2)} &
    {\scriptsize (0.1,0.8,0.1)} & {\scriptsize (0.2,0.6,0.2)} &
    {\scriptsize (0.1,0.8,0.1)} & {\scriptsize (0.2,0.6,0.2)} \\
\midrule
\multirow{5}{*}{100} & Log-lik &
\shortstack{-252.1 \\ (11.16)} &
\shortstack{-255.2 \\ (11.67)} &
\shortstack{-268.4 \\ (13.50)} &
\shortstack{-285.9 \\ (14.60)} &
\shortstack{-247.3 \\ (11.62)} &
\shortstack{-246.0 \\ (12.95)} &
\shortstack{-264.6 \\ (14.16)} &
\shortstack{-276.2 \\ (15.90)} \\
 & BIC &
\shortstack{545.7 \\ (22.31)} &
\shortstack{551.9 \\ (23.34)} &
\shortstack{578.3 \\ (27.00)} &
\shortstack{613.2 \\ (29.21)} &
\shortstack{535.9 \\ (23.24)} &
\shortstack{533.4 \\ (25.90)} &
\shortstack{570.6 \\ (28.32)} &
\shortstack{593.8 \\ (31.81)} \\
 & ARI &
\shortstack{0.028 \\ (0.058)} &
\shortstack{0.027 \\ (0.037)} &
\shortstack{0.184 \\ (0.114)} &
\shortstack{0.151 \\ (0.072)} &
\shortstack{0.062 \\ (0.080)} &
\shortstack{0.085 \\ (0.064)} &
\shortstack{0.193 \\ (0.116)} &
\shortstack{0.186 \\ (0.076)} \\
 & TV &
\shortstack{$1.1 \times 10^{11}$ \\ ($5.7 \times 10^{11}$)} &
\shortstack{$8.9 \times 10^{10}$ \\ ($5.7 \times 10^{11}$)} &
\shortstack{$6.0 \times 10^{10}$ \\ ($5.4 \times 10^{11}$)} &
\shortstack{$1.2 \times 10^{10}$ \\ ($1.1 \times 10^{11}$)} &
\shortstack{$1.3 \times 10^{11}$ \\ ($7.2 \times 10^{11}$)} &
\shortstack{$5.5 \times 10^{10}$ \\ ($3.3 \times 10^{11}$)} &
\shortstack{$4.5 \times 10^{10}$ \\ ($4.6 \times 10^{11}$)} &
\shortstack{$5.5 \times 10^{9}$ \\ ($1.4 \times 10^{11}$)} \\
 & dMSE &
\shortstack{0.018 \\ (0.415)} &
\shortstack{0.004 \\ (0.036)} &
\shortstack{0.011 \\ (0.268)} &
\shortstack{0.002 \\ (0.017)} &
\shortstack{0.010 \\ (0.129)} &
\shortstack{0.015 \\ (0.141)} &
\shortstack{0.025 \\ (0.377)} &
\shortstack{0.015 \\ (0.320)} \\
\midrule

\multirow{5}{*}{1000} & Log-lik &
\shortstack{-2545.5 \\ (34.59)} &
\shortstack{-2584.3 \\ (36.53)} &
\shortstack{-2721.8 \\ (42.35)} &
\shortstack{-2896.8 \\ (47.28)} &
\shortstack{-2512.1 \\ (35.56)} &
\shortstack{-2500.7 \\ (40.08)} &
\shortstack{-2687.2 \\ (42.42)} &
\shortstack{-2812.0 \\ (49.45)} \\
 & BIC &
\shortstack{5153.2 \\ (69.17)} &
\shortstack{5230.7 \\ (73.06)} &
\shortstack{5505.7 \\ (84.71)} &
\shortstack{5855.8 \\ (94.55)} &
\shortstack{5086.3 \\ (71.11)} &
\shortstack{5063.5 \\ (80.16)} &
\shortstack{5436.6 \\ (84.85)} &
\shortstack{5686.1 \\ (98.89)} \\
 & ARI &
\shortstack{0.034 \\ (0.025)} &
\shortstack{0.029 \\ (0.016)} &
\shortstack{0.223 \\ (0.043)} &
\shortstack{0.181 \\ (0.028)} &
\shortstack{0.045 \\ (0.035)} &
\shortstack{0.115 \\ (0.036)} &
\shortstack{0.227 \\ (0.043)} &
\shortstack{0.239 \\ (0.030)} \\
 & TV &
\shortstack{$3.4 \times 10^{8}$ \\ ($1.8 \times 10^{10}$)} &
\shortstack{61811.5 \\ ($1.1 \times 10^{6}$)} &
\shortstack{26076.8 \\ (373282.6)} &
\shortstack{1337.0 \\ (11898.1)} &
\shortstack{$1.7 \times 10^{7}$ \\ ($3.5 \times 10^{8}$)} &
\shortstack{151949.5 \\ ($3.9 \times 10^{6}$)} &
\shortstack{464.8 \\ (14054.7)} &
\shortstack{2.901 \\ (9.794)} \\
 & dMSE &
\shortstack{$5.5 \times 10^{-5}$ \\ ($1.0 \times 10^{-4}$)} &
\shortstack{$6.3 \times 10^{-5}$ \\ ($7.2 \times 10^{-5}$)} &
\shortstack{$4.8 \times 10^{-5}$ \\ ($8.1 \times 10^{-5}$)} &
\shortstack{$5.4 \times 10^{-5}$ \\ ($6.3 \times 10^{-5}$)} &
\shortstack{$1.2 \times 10^{-4}$ \\ ($1.5 \times 10^{-4}$)} &
\shortstack{$1.7 \times 10^{-4}$ \\ ($2.5 \times 10^{-4}$)} &
\shortstack{$1.4 \times 10^{-4}$ \\ ($6.8 \times 10^{-4}$)} &
\shortstack{$1.5 \times 10^{-4}$ \\ ($1.6 \times 10^{-4}$)} \\
\midrule
\multirow{5}{*}{10000} & Log-lik &
\shortstack{-25491.4 \\ (110.2)} &
\shortstack{-25871.8 \\ (117.1)} &
\shortstack{-27257.2 \\ (129.4)} &
\shortstack{-29001.8 \\ (148.3)} &
\shortstack{-25137.5 \\ (113.7)} &
\shortstack{-25047.1 \\ (125.1)} &
\shortstack{-26897.8 \\ (133.1)} &
\shortstack{-28145.3 \\ (157.1)} \\
 & BIC &
\shortstack{51065.6 \\ (220.4)} &
\shortstack{51826.4 \\ (234.3)} &
\shortstack{54597.3 \\ (258.8)} &
\shortstack{58086.6 \\ (296.7)} &
\shortstack{50358.0 \\ (227.4)} &
\shortstack{50177.2 \\ (250.3)} &
\shortstack{53878.5 \\ (266.3)} &
\shortstack{56373.6 \\ (314.2)} \\
 & ARI &
\shortstack{0.038 \\ (0.009)} &
\shortstack{0.027 \\ (0.004)} &
\shortstack{0.224 \\ (0.013)} &
\shortstack{0.186 \\ (0.009)} &
\shortstack{0.039 \\ (0.009)} &
\shortstack{0.123 \\ (0.012)} &
\shortstack{0.224 \\ (0.014)} &
\shortstack{0.253 \\ (0.008)} \\
 & TV &
\shortstack{2.982 \\ (5.875)} &
\shortstack{0.604 \\ (0.149)} &
\shortstack{1.348 \\ (1.744)} &
\shortstack{0.827 \\ (0.683)} &
\shortstack{0.625 \\ (0.310)} &
\shortstack{0.268 \\ (0.052)} &
\shortstack{0.426 \\ (0.207)} &
\shortstack{0.161 \\ (0.024)} \\
 & dMSE &
\shortstack{$5.3 \times 10^{-6}$ \\ ($5.7 \times 10^{-6}$)} &
\shortstack{$6.3 \times 10^{-6}$ \\ ($5.5 \times 10^{-6}$)} &
\shortstack{$4.5 \times 10^{-6}$ \\ ($4.0 \times 10^{-6}$)} &
\shortstack{$5.2 \times 10^{-6}$ \\ ($4.4 \times 10^{-6}$)} &
\shortstack{$1.5 \times 10^{-5}$ \\ ($1.3 \times 10^{-5}$)} &
\shortstack{$1.5 \times 10^{-5}$ \\ ($1.4 \times 10^{-5}$)} &
\shortstack{$1.7 \times 10^{-5}$ \\ ($1.3 \times 10^{-5}$)} &
\shortstack{$1.6 \times 10^{-5}$ \\ ($1.2 \times 10^{-5}$)} \\
\bottomrule
\end{tabular}
\end{sidewaystable}
\begin{sidewaystable}[!ht]
\centering
\caption{DCN simulation results ($p=10$): mean with SD below}
\label{tab:dcn_main_p10}
\scriptsize
\setlength{\tabcolsep}{4pt}
\renewcommand{\arraystretch}{1.2}
\begin{tabular}{c|l|cc|cc|cc|cc}
\toprule
\multirow{3}{*}{$n$} & \multirow{3}{*}{Metric} & \multicolumn{8}{c}{$(\eta_{\mathrm{I}}^\ast, \eta_{\mathrm{O}})$} \\
\cline{3-10}
& & \multicolumn{2}{c|}{$(2,2)$} & \multicolumn{2}{c|}{$(2,5)$} & \multicolumn{2}{c|}{$(5,2)$} & \multicolumn{2}{c}{$(5,5)$} \\
\cline{3-10}
& & {\scriptsize (0.1,0.8,0.1)} & {\scriptsize (0.2,0.6,0.2)} &
    {\scriptsize (0.1,0.8,0.1)} & {\scriptsize (0.2,0.6,0.2)} &
    {\scriptsize (0.1,0.8,0.1)} & {\scriptsize (0.2,0.6,0.2)} &
    {\scriptsize (0.1,0.8,0.1)} & {\scriptsize (0.2,0.6,0.2)} \\
\midrule
\multirow{5}{*}{100} & Log-lik &
\shortstack{-1478.5 \\ (29.10)} &
\shortstack{-1491.9 \\ (32.35)} &
\shortstack{-1541.3 \\ (40.60)} &
\shortstack{-1607.4 \\ (47.97)} &
\shortstack{-1447.5 \\ (33.37)} &
\shortstack{-1424.0 \\ (42.55)} &
\shortstack{-1510.1 \\ (45.39)} &
\shortstack{-1538.4 \\ (55.71)} \\
 & BIC &
\shortstack{3274.7 \\ (58.20)} &
\shortstack{3301.5 \\ (64.70)} &
\shortstack{3400.4 \\ (81.19)} &
\shortstack{3532.6 \\ (95.94)} &
\shortstack{3212.7 \\ (66.75)} &
\shortstack{3165.7 \\ (85.10)} &
\shortstack{3338.0 \\ (90.79)} &
\shortstack{3394.5 \\ (111.4)} \\
 & ARI &
\shortstack{0.164 \\ (0.113)} &
\shortstack{0.177 \\ (0.077)} &
\shortstack{0.486 \\ (0.132)} &
\shortstack{0.432 \\ (0.103)} &
\shortstack{0.485 \\ (0.140)} &
\shortstack{0.469 \\ (0.105)} &
\shortstack{0.765 \\ (0.102)} &
\shortstack{0.768 \\ (0.086)} \\
 & TV &
\shortstack{$1.0 \times 10^{10}$ \\ ($1.3 \times 10^{11}$)} &
\shortstack{$4.6 \times 10^{9}$ \\ ($6.2 \times 10^{10}$)} &
\shortstack{$3.1 \times 10^{8}$ \\ ($3.3 \times 10^{9}$)} &
\shortstack{$2.0 \times 10^{7}$ \\ ($4.8 \times 10^{8}$)} &
\shortstack{$1.3 \times 10^{8}$ \\ ($3.2 \times 10^{9}$)} &
\shortstack{$8.5 \times 10^{6}$ \\ ($1.8 \times 10^{8}$)} &
\shortstack{14511.7 \\ (405094.7)} &
\shortstack{10.88 \\ (3.299)} \\
 & dMSE &
\shortstack{$4.5 \times 10^{-5}$ \\ (0.001)} &
\shortstack{$8.7 \times 10^{-7}$ \\ ($1.9 \times 10^{-5}$)} &
\shortstack{$6.8 \times 10^{-9}$ \\ ($1.2 \times 10^{-7}$)} &
\shortstack{$1.7 \times 10^{-4}$ \\ (0.005)} &
\shortstack{0.019 \\ (0.608)} &
\shortstack{$2.6 \times 10^{-6}$ \\ ($1.3 \times 10^{-5}$)} &
\shortstack{$3.7 \times 10^{-5}$ \\ (0.001)} &
\shortstack{$2.7 \times 10^{-6}$ \\ ($1.4 \times 10^{-5}$)} \\
\midrule
\multirow{5}{*}{1000} & Log-lik &
\shortstack{-15105.6 \\ (88.36)} &
\shortstack{-15232.8 \\ (103.1)} &
\shortstack{-15733.8 \\ (124.5)} &
\shortstack{-16398.6 \\ (144.9)} &
\shortstack{-14811.9 \\ (105.9)} &
\shortstack{-14560.8 \\ (135.5)} &
\shortstack{-15437.8 \\ (136.1)} &
\shortstack{-15709.1 \\ (171.0)} \\
 & BIC &
\shortstack{30687.8 \\ (176.7)} &
\shortstack{30942.2 \\ (206.1)} &
\shortstack{31944.2 \\ (249.1)} &
\shortstack{33273.8 \\ (289.8)} &
\shortstack{30100.4 \\ (211.8)} &
\shortstack{29598.1 \\ (271.0)} &
\shortstack{31352.3 \\ (272.1)} &
\shortstack{31894.7 \\ (341.9)} \\
 & ARI &
\shortstack{0.233 \\ (0.044)} &
\shortstack{0.256 \\ (0.029)} &
\shortstack{0.541 \\ (0.039)} &
\shortstack{0.456 \\ (0.087)} &
\shortstack{0.579 \\ (0.035)} &
\shortstack{0.555 \\ (0.029)} &
\shortstack{0.825 \\ (0.024)} &
\shortstack{0.823 \\ (0.022)} \\
 & TV &
\shortstack{0.748 \\ (0.785)} &
\shortstack{0.586 \\ (0.443)} &
\shortstack{0.605 \\ (0.385)} &
\shortstack{0.537 \\ (0.320)} &
\shortstack{0.386 \\ (0.053)} &
\shortstack{0.307 \\ (0.031)} &
\shortstack{0.369 \\ (0.033)} &
\shortstack{0.260 \\ (0.010)} \\
 & dMSE &
\shortstack{$4.4 \times 10^{-12}$ \\ ($2.4 \times 10^{-11}$)} &
\shortstack{$7.4 \times 10^{-12}$ \\ ($1.4 \times 10^{-11}$)} &
\shortstack{$3.1 \times 10^{-12}$ \\ ($1.1 \times 10^{-11}$)} &
\shortstack{$8.6 \times 10^{-12}$ \\ ($1.9 \times 10^{-11}$)} &
\shortstack{$8.9 \times 10^{-9}$ \\ ($1.7 \times 10^{-8}$)} &
\shortstack{$3.8 \times 10^{-8}$ \\ ($5.3 \times 10^{-8}$)} &
\shortstack{$9.0 \times 10^{-9}$ \\ ($1.7 \times 10^{-8}$)} &
\shortstack{$3.3 \times 10^{-8}$ \\ ($4.2 \times 10^{-8}$)} \\
\midrule

\multirow{5}{*}{10000} & Log-lik &
\shortstack{-151348.6 \\ (276.5)} &
\shortstack{-152708.6 \\ (312.6)} &
\shortstack{-157612.6 \\ (399.1)} &
\shortstack{-164280.1 \\ (458.8)} &
\shortstack{-148403.9 \\ (324.1)} &
\shortstack{-145937.3 \\ (414.3)} &
\shortstack{-154650.9 \\ (434.4)} &
\shortstack{-157464.7 \\ (545.8)} \\
 & BIC &
\shortstack{303332.7 \\ (553.1)} &
\shortstack{306052.6 \\ (625.2)} &
\shortstack{315860.8 \\ (798.2)} &
\shortstack{329195.7 \\ (917.6)} &
\shortstack{297443.2 \\ (648.2)} &
\shortstack{292510.2 \\ (828.5)} &
\shortstack{309937.2 \\ (868.8)} &
\shortstack{315564.8 \\ (1091.6)} \\
 & ARI &
\shortstack{0.241 \\ (0.014)} &
\shortstack{0.269 \\ (0.009)} &
\shortstack{0.552 \\ (0.013)} &
\shortstack{0.495 \\ (0.032)} &
\shortstack{0.589 \\ (0.010)} &
\shortstack{0.564 \\ (0.008)} &
\shortstack{0.831 \\ (0.008)} &
\shortstack{0.826 \\ (0.007)} \\
 & TV &
\shortstack{0.048 \\ (0.004)} &
\shortstack{0.042 \\ (0.004)} &
\shortstack{0.046 \\ (0.004)} &
\shortstack{0.038 \\ (0.005)} &
\shortstack{0.033 \\ (0.0099)} &
\shortstack{0.027 \\ (0.0071)} &
\shortstack{0.033 \\ (0.0084)} &
\shortstack{0.024 \\ (0.0003)} \\
 & dMSE &
\shortstack{$2.5 \times 10^{-13}$ \\ ($3.0 \times 10^{-13}$)} &
\shortstack{$5.8 \times 10^{-13}$ \\ ($5.9 \times 10^{-13}$)} &
\shortstack{$6.4 \times 10^{-13}$ \\ ($3.3 \times 10^{-13}$)} &
\shortstack{$2.0 \times 10^{-12}$ \\ ($1.6 \times 10^{-12}$)} &
\shortstack{$6.8 \times 10^{-10}$ \\ ($7.2 \times 10^{-10}$)} &
\shortstack{$2.8 \times 10^{-9}$ \\ ($2.3 \times 10^{-9}$)} &
\shortstack{$6.5 \times 10^{-10}$ \\ ($6.4 \times 10^{-10}$)} &
\shortstack{$2.8 \times 10^{-9}$ \\ ($2.6 \times 10^{-9}$)} \\
\bottomrule

\end{tabular}
\end{sidewaystable}

\subsection{Model selection for the DCN simulations}
\label{supp.dcn.selection}

Table~\ref{tab:model_comparison_supp} reports the complete
model-selection proportions and mean BIC values for the normal, CN, and DCN
models discussed in Section~\ref{sect.expDCN} of the main paper.
\input{Table_model_comparison_supp.tex}

\clearpage

\section{Additional details and results for the DCNM simulations}
\label{supp.dcnm}

For $p=10$, the mean vectors $\bmu_1$, $\bmu_2$, and $\bmu_3$ are given in the simulation design described in Section~\ref{sect.expDCNM} of the main paper. 
The corresponding covariance matrices are
\begingroup
\setlength{\arraycolsep}{2pt}
\[
\fitwidth{$\displaystyle
\bSigma_1 =
%
.
$}
\]
\endgroup

\tablename s~\ref{tab:DCNM_p2_n100}--\ref{tab:DCNM_p10_n10000} report the means and standard deviations of the log-likelihood, BIC, ARI, total variance, and dMSE obtained by fitting the DCNM model with $K = 1, 2, 3, 4$ over $1000$ replications.
\begin{sidewaystable}[!ht]
\centering
\scriptsize
\setlength{\tabcolsep}{3pt}
\renewcommand{\arraystretch}{1.2}
\caption{DCNM simulation results ($p = 2$, $n = 100$, $K_{\text{TRUE}}=3$): mean with SD below}
\label{tab:DCNM_p2_n100}

\begin{tabular}{clr@{\hspace{3pt}}rr@{\hspace{3pt}}rr@{\hspace{3pt}}rr@{\hspace{3pt}}r}
\toprule
  & & \multicolumn{2}{c}{$(\eta_{\mathrm{I}}^\ast,\eta_{\mathrm{O}})=(2,2)$} & \multicolumn{2}{c}{$(\eta_{\mathrm{I}}^\ast,\eta_{\mathrm{O}})=(2,5)$} & \multicolumn{2}{c}{$(\eta_{\mathrm{I}}^\ast,\eta_{\mathrm{O}})=(5,2)$} & \multicolumn{2}{c}{$(\eta_{\mathrm{I}}^\ast,\eta_{\mathrm{O}})=(5,5)$} \\
\cmidrule(lr){3-4} \cmidrule(lr){5-6} \cmidrule(lr){7-8} \cmidrule(lr){9-10}
$K$ & Metric & $(0.1,0.8,0.1)$ & $(0.2,0.6,0.2)$ & $(0.1,0.8,0.1)$ & $(0.2,0.6,0.2)$ & $(0.1,0.8,0.1)$ & $(0.2,0.6,0.2)$ & $(0.1,0.8,0.1)$ & $(0.2,0.6,0.2)$ \\
\midrule
\multirow{10}{*}{$K=1$} & Log-lik & -473.7 & -475.2 & -480.8 & -489.3 & -473.4 & -473.8 & -480.3 & -487.5 \\
 & & (6.5) & (6.8) & (8.5) & (9.0) & (6.7) & (6.7) & (7.7) & (9.0) \\
 & BIC & 988.9 & 991.8 & 1003.1 & 1020.0 & 988.3 & 989.1 & 1002.0 & 1016.5 \\
 & & (13.0) & (13.6) & (16.9) & (18.0) & (13.4) & (13.5) & (15.5) & (18.0) \\
 & ARI & 0.000 & 0.000 & 0.000 & 0.000 & 0.000 & 0.000 & 0.000 & 0.000 \\
 & & (0.000) & (0.000) & (0.000) & (0.000) & (0.000) & (0.000) & (0.000) & (0.000) \\
\bottomrule
\end{tabular}%
\end{sidewaystable}

\begin{sidewaystable}[!ht]
\centering
\scriptsize
\setlength{\tabcolsep}{3pt}
\renewcommand{\arraystretch}{1.2}
\caption{DCNM simulation results ($p = 2$, $n = 1,000$, $K_{\text{TRUE}}=3$): mean with SD below}
\label{tab:DCNM_p2_n1000}

\begin{tabular}{clr@{\hspace{3pt}}rr@{\hspace{3pt}}rr@{\hspace{3pt}}rr@{\hspace{3pt}}r}
\toprule
 & & \multicolumn{2}{c}{$(\eta_{\mathrm{I}}^\ast,\eta_{\mathrm{O}})=(2,2)$} & \multicolumn{2}{c}{$(\eta_{\mathrm{I}}^\ast,\eta_{\mathrm{O}})=(2,5)$} & \multicolumn{2}{c}{$(\eta_{\mathrm{I}}^\ast,\eta_{\mathrm{O}})=(5,2)$} & \multicolumn{2}{c}{$(\eta_{\mathrm{I}}^\ast,\eta_{\mathrm{O}})=(5,5)$} \\
\cmidrule(lr){3-4} \cmidrule(lr){5-6} \cmidrule(lr){7-8} \cmidrule(lr){9-10}
$K$ & Metric & $(0.1,0.8,0.1)$ & $(0.2,0.6,0.2)$ & $(0.1,0.8,0.1)$ & $(0.2,0.6,0.2)$ & $(0.1,0.8,0.1)$ & $(0.2,0.6,0.2)$ & $(0.1,0.8,0.1)$ & $(0.2,0.6,0.2)$ \\
\midrule
\multirow{10}{*}{$K=1$} & Log-lik & -4757.1 & -4771.0 & -4834.5 & -4913.8 & -4749.8 & -4754.9 & -4826.8 & -4902.1 \\
 & & (20.2) & (21.5) & (26.7) & (28.0) & (20.4) & (21.6) & (25.8) & (29.8) \\
 & BIC & 9576.5 & 9604.2 & 9731.1 & 9889.8 & 9561.8 & 9571.9 & 9715.8 & 9866.3 \\
 & & (40.4) & (42.9) & (53.5) & (56.0) & (40.7) & (43.1) & (51.6) & (59.5) \\
 & ARI & 0.000 & 0.000 & 0.000 & 0.000 & 0.000 & 0.000 & 0.000 & 0.000 \\
 & & (0.000) & (0.000) & (0.000) & (0.000) & (0.000) & (0.000) & (0.000) & (0.000) \\
\bottomrule
\end{tabular}%
\end{sidewaystable}

\begin{sidewaystable}[!ht]
\centering
\scriptsize
\setlength{\tabcolsep}{3pt}
\renewcommand{\arraystretch}{1.2}
\caption{DCNM simulation results ($p = 2$, $n = 10000$, $K_{\text{TRUE}}=3$): Mean with SD below}
\label{tab:DCNM_p2_n10000}

\begin{tabular}{clr@{\hspace{3pt}}rr@{\hspace{3pt}}rr@{\hspace{3pt}}rr@{\hspace{3pt}}r}
\toprule
& & \multicolumn{2}{c}{$(\eta_{\mathrm{I}}^\ast,\eta_{\mathrm{O}})=(2,2)$} & \multicolumn{2}{c}{$(\eta_{\mathrm{I}}^\ast,\eta_{\mathrm{O}})=(2,5)$} & \multicolumn{2}{c}{$(\eta_{\mathrm{I}}^\ast,\eta_{\mathrm{O}})=(5,2)$} & \multicolumn{2}{c}{$(\eta_{\mathrm{I}}^\ast,\eta_{\mathrm{O}})=(5,5)$} \\
\cmidrule(lr){3-4} \cmidrule(lr){5-6} \cmidrule(lr){7-8} \cmidrule(lr){9-10}
$K$ & Metric & $(0.1,0.8,0.1)$ & $(0.2,0.6,0.2)$ & $(0.1,0.8,0.1)$ & $(0.2,0.6,0.2)$ & $(0.1,0.8,0.1)$ & $(0.2,0.6,0.2)$ & $(0.1,0.8,0.1)$ & $(0.2,0.6,0.2)$ \\
\midrule
\multirow{10}{*}{$K=1$} & Log-lik & -47595.1 & -47730.8 & -48369.7 & -49177.0 & -47508.1 & -47561.2 & -48293.0 & -49033.4 \\
 & & (63.4) & (64.4) & (79.9) & (93.1) & (64.1) & (67.1) & (78.4) & (91.9) \\
 & BIC & 95273.0 & 95544.5 & 96822.2 & 98436.8 & 95099.1 & 95205.3 & 96668.8 & 98149.6 \\
 & & (126.7) & (128.8) & (159.8) & (186.2) & (128.1) & (134.1) & (156.8) & (183.8) \\
 & ARI & 0.000 & 0.000 & 0.000 & 0.000 & 0.000 & 0.000 & 0.000 & 0.000 \\
 & & (0.000) & (0.000) & (0.000) & (0.000) & (0.000) & (0.000) & (0.000) & (0.000) \\
\bottomrule
\end{tabular}%
\end{sidewaystable}

\begin{sidewaystable}[!ht]
\centering
\scriptsize
\setlength{\tabcolsep}{3pt}
\renewcommand{\arraystretch}{1.2}
\caption{DCNM simulation results ($p = 10$, $n = 100$, $K_{\text{TRUE}}=3$): mean with SD below}
\label{tab:DCNM_p10_n100}

\begin{tabular}{clr@{\hspace{3pt}}rr@{\hspace{3pt}}rr@{\hspace{3pt}}rr@{\hspace{3pt}}r}
\toprule

& & \multicolumn{2}{c}{$(\eta_{\mathrm{I}}^\ast,\eta_{\mathrm{O}})=(2,2)$} & \multicolumn{2}{c}{$(\eta_{\mathrm{I}}^\ast,\eta_{\mathrm{O}})=(2,5)$} & \multicolumn{2}{c}{$(\eta_{\mathrm{I}}^\ast,\eta_{\mathrm{O}})=(5,2)$} & \multicolumn{2}{c}{$(\eta_{\mathrm{I}}^\ast,\eta_{\mathrm{O}})=(5,5)$} \\
\cmidrule(lr){3-4} \cmidrule(lr){5-6} \cmidrule(lr){7-8} \cmidrule(lr){9-10}
$K$ & Metric & $(0.1,0.8,0.1)$ & $(0.2,0.6,0.2)$ & $(0.1,0.8,0.1)$ & $(0.2,0.6,0.2)$ & $(0.1,0.8,0.1)$ & $(0.2,0.6,0.2)$ & $(0.1,0.8,0.1)$ & $(0.2,0.6,0.2)$ \\
\midrule
\multirow{10}{*}{$K=1$} & Log-lik & -2466.5 & -2480.1 & -2524.8 & -2586.9 & -2448.5 & -2437.4 & -2507.2 & -2545.9 \\
 & & (29.3) & (30.8) & (38.1) & (45.2) & (33.5) & (37.5) & (40.6) & (50.8) \\
 & BIC & 5250.8 & 5278.0 & 5367.3 & 5491.5 & 5214.7 & 5192.6 & 5332.1 & 5409.5 \\
 & & (58.7) & (61.7) & (76.3) & (90.4) & (66.9) & (75.1) & (81.1) & (101.5) \\
 & ARI & 0.000 & 0.000 & 0.000 & 0.000 & 0.000 & 0.000 & 0.000 & 0.000 \\
 & & (0.000) & (0.000) & (0.000) & (0.000) & (0.000) & (0.000) & (0.000) & (0.000) \\
\bottomrule
\end{tabular}%
\end{sidewaystable}

\begin{sidewaystable}[!ht]
\centering
\scriptsize
\setlength{\tabcolsep}{3pt}
\renewcommand{\arraystretch}{1.2}
\caption{DCNM simulation results ($p = 10$, $n = 1,000$, $K_{\text{TRUE}}=3$): mean with SD below}
\label{tab:DCNM_p10_n1000}

\begin{tabular}{clr@{\hspace{3pt}}rr@{\hspace{3pt}}rr@{\hspace{3pt}}rr@{\hspace{3pt}}r}
\toprule
 & & \multicolumn{2}{c}{$(\eta_{\mathrm{I}}^\ast,\eta_{\mathrm{O}})=(2,2)$} & \multicolumn{2}{c}{$(\eta_{\mathrm{I}}^\ast,\eta_{\mathrm{O}})=(2,5)$} & \multicolumn{2}{c}{$(\eta_{\mathrm{I}}^\ast,\eta_{\mathrm{O}})=(5,2)$} & \multicolumn{2}{c}{$(\eta_{\mathrm{I}}^\ast,\eta_{\mathrm{O}})=(5,5)$} \\
\cmidrule(lr){3-4} \cmidrule(lr){5-6} \cmidrule(lr){7-8} \cmidrule(lr){9-10}
$K$ & Metric & $(0.1,0.8,0.1)$ & $(0.2,0.6,0.2)$ & $(0.1,0.8,0.1)$ & $(0.2,0.6,0.2)$ & $(0.1,0.8,0.1)$ & $(0.2,0.6,0.2)$ & $(0.1,0.8,0.1)$ & $(0.2,0.6,0.2)$ \\
\midrule
\multirow{10}{*}{$K=1$} & Log-lik & -24988.6 & -25116.4 & -25581.1 & -26222.0 & -24814.5 & -24706.8 & -25410.8 & -25805.6 \\
 & & (92.2) & (97.0) & (121.6) & (141.9) & (95.3) & (121.3) & (124.2) & (161.5) \\
 & BIC & 50453.9 & 50709.5 & 51638.7 & 52920.7 & 50105.7 & 49890.2 & 51298.3 & 52087.8 \\
 & & (184.4) & (193.9) & (243.2) & (283.9) & (190.6) & (242.5) & (248.3) & (322.9) \\
 & ARI & 0.000 & 0.000 & 0.000 & 0.000 & 0.000 & 0.000 & 0.000 & 0.000 \\
 & & (0.000) & (0.000) & (0.000) & (0.000) & (0.000) & (0.000) & (0.000) & (0.000) \\
\bottomrule
\end{tabular}%
\end{sidewaystable}

\begin{sidewaystable}[!ht]
\centering
\scriptsize
\setlength{\tabcolsep}{3pt}
\renewcommand{\arraystretch}{1.2}

\caption{DCNM simulation results ($p = 10$, $n = 10000$, $K_{\text{TRUE}}=3$): mean with SD below}
\label{tab:DCNM_p10_n10000}

\begin{tabular}{clr@{\hspace{3pt}}rr@{\hspace{3pt}}rr@{\hspace{3pt}}rr@{\hspace{3pt}}r}
\toprule
  & & \multicolumn{2}{c}{$(\eta_{\mathrm{I}}^\ast,\eta_{\mathrm{O}})=(2,2)$} & \multicolumn{2}{c}{$(\eta_{\mathrm{I}}^\ast,\eta_{\mathrm{O}})=(2,5)$} & \multicolumn{2}{c}{$(\eta_{\mathrm{I}}^\ast,\eta_{\mathrm{O}})=(5,2)$} & \multicolumn{2}{c}{$(\eta_{\mathrm{I}}^\ast,\eta_{\mathrm{O}})=(5,5)$} \\
\cmidrule(lr){3-4} \cmidrule(lr){5-6} \cmidrule(lr){7-8} \cmidrule(lr){9-10}
$K$ & Metric & $(0.1,0.8,0.1)$ & $(0.2,0.6,0.2)$ & $(0.1,0.8,0.1)$ & $(0.2,0.6,0.2)$ & $(0.1,0.8,0.1)$ & $(0.2,0.6,0.2)$ & $(0.1,0.8,0.1)$ & $(0.2,0.6,0.2)$ \\
\midrule
\multirow{10}{*}{$K=1$} & Log-lik & -250155.7 & -251485.6 & -256180.0 & -262535.2 & -248438.1 & -247327.1 & -254413.2 & -258407.8 \\
 & & (270.8) & (318.2) & (368.1) & (448.8) & (298.2) & (380.4) & (395.3) & (501.3) \\
 & BIC & 500946.9 & 503606.8 & 512995.6 & 525705.8 & 497511.7 & 495289.8 & 509461.9 & 517451.2 \\
 & & (541.7) & (636.3) & (736.3) & (897.5) & (596.3) & (760.9) & (790.6) & (1002.6) \\
 & ARI & 0.000 & 0.000 & 0.000 & 0.000 & 0.000 & 0.000 & 0.000 & 0.000 \\
 & & (0.000) & (0.000) & (0.000) & (0.000) & (0.000) & (0.000) & (0.000) & (0.000) \\
\bottomrule
\end{tabular}%
\end{sidewaystable}

\subsection{Selection of the number of DCN components}
\label{supp.dcnm.selection}

Table~\ref{tab:icl_supp} reports the complete distribution of
the BIC-selected number of outer DCN components discussed in
Section~\ref{sect.expDCNM} of the main paper.
\input{Table_icl_supp.tex}

\section{Comparison with normal and contaminated normal mixtures}
\label{sect.sim.comp}

In the final experiment, we compare three candidate models: the normal mixture (NM), fitted using \texttt{mclust}~\citep{fraley2002model,Scrucca2016,Scrucca2023} with $K\in\{1,\ldots,10\}$; the contaminated normal mixture \citep[CNM][]{punzo2016parsimonious,punzo2018contaminatedmixt} with $K\in\{1,\ldots,7\}$; and the DCN mixture (DCNM) with $K\in\{1,\ldots,4\}$.
The different upper bounds for $K$ reflect the increasing complexity of the
respective model families. Within each model family, the number of components
is selected using the BIC, and the three fitted models corresponding to the
smallest BIC values are then compared.

As shown in \tablename~\ref{tab:model_comp}, the results depend strongly on the sample size. 
For $n=100$ and $p=2$, the DCNM is never selected, whereas the
normal mixture is most frequently preferred, with selection rates ranging from $63.3\%$ to $99.6\%$.
For $p=10$ and $n=100$, the CN mixture is selected most often, although all three model families typically select approximately one component, consistent with the results reported in the preceding model-fit and selection discussion.
\begin{sidewaystable}[!ht]
\centering
\scriptsize
\setlength{\tabcolsep}{3pt}
\renewcommand{\arraystretch}{0.82}
\caption{Comparison of the normal mixture (NM), contaminated normal mixture (CNM), and DCN mixture (DCNM) over $1000$ replications for $p=2$ and $p=10$. 
The data-generating model has $K_{\mathrm{TRUE}}=3$ components. The table reports model-selection proportions, mean BIC values, and the average number of components selected by BIC. 
The best model in each setting is shown in bold. 
}
\label{tab:model_comp}
\begin{tabular}{crccrrrrrrrrr}
\toprule
 & & & & \multicolumn{3}{c}{Selection (\%)} &
\multicolumn{3}{c}{Mean BIC} & \multicolumn{3}{c}{Mean selected $K$} \\
\cmidrule(lr){5-7} \cmidrule(lr){8-10} \cmidrule(lr){11-13}
$p$ & $n$ & $(\eta_{\mathrm I}^{\ast},\eta_{\mathrm O})$
& $(\alpha_{\mathrm I},\alpha_{\mathrm O})$
& NM & CNM & DCNM & NM & CNM & DCNM & NM & CNM & DCNM \\
\midrule

\multirow{24}{*}{2} & \multirow{8}{*}{100}
& \multirow{2}{*}{$(2,2)$}
& $(0.1,0.1)$
& \textbf{99.6} & 0.2 & 0.2
& \textbf{893.1} & 918.0 & 942.6
& 3.03 & 2.99 & 2.96 \\
& & & $(0.2,0.2)$
& \textbf{99.5} & 0.3 & 0.2
& \textbf{897.7} & 921.1 & 945.5
& 3.02 & 3.00 & 2.94 \\

& & \multirow{2}{*}{$(2,5)$}
& $(0.1,0.1)$
& \textbf{93.5} & 6.2 & 0.3
& \textbf{922.6} & 939.6 & 964.1
& 3.11 & 2.99 & 2.93 \\
& & & $(0.2,0.2)$
& \textbf{84.7} & 15.1 & 0.2
& \textbf{952.1} & 962.9 & 986.8
& 3.15 & 2.98 & 2.82 \\

& & \multirow{2}{*}{$(5,2)$}
& $(0.1,0.1)$
& \textbf{99.5} & 0.5 & 0.0
& \textbf{885.1} & 908.5 & 932.5
& 3.03 & 3.00 & 2.97 \\
& & & $(0.2,0.2)$
& \textbf{97.5} & 2.2 & 0.3
& \textbf{882.7} & 901.6 & 925.0
& 3.05 & 3.00 & 2.98 \\

& & \multirow{2}{*}{$(5,5)$}
& $(0.1,0.1)$
& \textbf{90.4} & 9.1 & 0.5
& \textbf{916.9} & 931.8 & 954.9
& 3.13 & 3.00 & 2.94 \\
& & & $(0.2,0.2)$
& \textbf{63.3} & 36.1 & 0.6
& \textbf{943.3} & 947.2 & 969.9
& 3.33 & 3.03 & 2.94 \\

\cmidrule(l){2-13}

& \multirow{8}{*}{$1000$}
& \multirow{2}{*}{$(2,2)$}
& $(0.1,0.1)$
& \textbf{99.8} & 0.2 & 0.0
& \textbf{8419.1} & 8451.3 & 8490.5
& 3.00 & 3.00 & 3.00 \\
& & & $(0.2,0.2)$
& \textbf{94.1} & 5.9 & 0.0
& \textbf{8485.1} & 8503.8 & 8543.0
& 3.01 & 3.00 & 3.00 \\

& & \multirow{2}{*}{$(2,5)$}
& $(0.1,0.1)$
& 4.6 & \textbf{95.4} & 0.0
& 8725.2 & \textbf{8703.0} & 8741.9
& 4.01 & 3.00 & 3.00 \\
& & & $(0.2,0.2)$
& 0.1 & \textbf{99.9} & 0.0
& 9002.5 & \textbf{8960.0} & 8998.2
& 4.51 & 3.00 & 3.00 \\

& & \multirow{2}{*}{$(5,2)$}
& $(0.1,0.1)$
& 4.6 & \textbf{95.4} & 0.0
& 8385.3 & \textbf{8363.7} & 8420.8
& 3.00 & 3.00 & 3.00 \\
& & & $(0.2,0.2)$
& 4.5 & \textbf{95.5} & 0.0
& 8367.8 & \textbf{8341.0} & 8377.6
& 3.26 & 3.00 & 3.00 \\

& & \multirow{2}{*}{$(5,5)$}
& $(0.1,0.1)$
& 1.3 & \textbf{98.7} & 0.0
& 8670.8 & \textbf{8641.2} & 8673.4
& 4.14 & 3.00 & 3.00 \\
& & & $(0.2,0.2)$
& 0.0 & \textbf{99.2} & 0.8
& 8863.3 & \textbf{8809.8} & 8832.2
& 4.96 & 3.00 & 3.00 \\

\cmidrule(l){2-13}

& \multirow{8}{*}{$10000$}
& \multirow{2}{*}{$(2,2)$}
& $(0.1,0.1)$
& 36.1 & \textbf{63.9} & 0.0
& 83344.5 & \textbf{83337.8} & 83388.4
& 3.03 & 3.00 & 3.00 \\
& & & $(0.2,0.2)$
& 0.0 & \textbf{100.0} & 0.0
& 83949.3 & \textbf{83860.2} & 83910.3
& 4.35 & 3.00 & 3.00 \\

& & \multirow{2}{*}{$(2,5)$}
& $(0.1,0.1)$
& 0.0 & \textbf{100.0} & 0.0
& 86020.3 & \textbf{85920.0} & 85970.5
& 5.30 & 3.00 & 3.00 \\
& & & $(0.2,0.2)$
& 0.0 & \textbf{100.0} & 0.0
& 88568.1 & \textbf{88451.5} & 88497.6
& 5.53 & 3.00 & 3.00 \\

& & \multirow{2}{*}{$(5,2)$}
& $(0.1,0.1)$
& 0.0 & \textbf{80.1} & 19.9
& 82756.0 & \textbf{82672.1} & 82685.3
& 3.77 & 3.00 & 3.00 \\
& & & $(0.2,0.2)$
& 0.0 & \textbf{97.2} & 2.8
& 82416.9 & \textbf{82239.9} & 82265.8
& 6.62 & 3.00 & 3.00 \\

& & \multirow{2}{*}{$(5,5)$}
& $(0.1,0.1)$
& 0.0 & 13.7 & \textbf{86.3}
& 85376.0 & 85269.1 & \textbf{85248.5}
& 5.34 & 3.00 & 3.00 \\
& & & $(0.2,0.2)$
& 0.0 & 0.0 & \textbf{100.0}
& 87043.2 & 86919.5 & \textbf{86808.8}
& 6.89 & 4.23 & 3.00 \\

\midrule

\multirow{24}{*}{10} & \multirow{8}{*}{100}
& \multirow{2}{*}{$(2,2)$}
& $(0.1,0.1)$
& \textbf{63.3} & 27.1 & 9.6
& \textbf{5219.8} & 5237.0 & 5239.3
& 1.02 & 1.01 & 1.24 \\
& & & $(0.2,0.2)$
& 25.5 & \textbf{62.9} & 11.6
& 5267.4 & \textbf{5242.3} & 5274.8
& 1.02 & 1.01 & 1.29 \\

& & \multirow{2}{*}{$(2,5)$}
& $(0.1,0.1)$
& 0.5 & \textbf{88.8} & 10.7
& 5421.9 & \textbf{5331.2} & 5355.7
& 1.04 & 1.02 & 1.22 \\
& & & $(0.2,0.2)$
& 0.0 & \textbf{91.6} & 8.4
& 5612.7 & \textbf{5479.8} & 5482.5
& 1.09 & 1.08 & 1.12 \\

& & \multirow{2}{*}{$(5,2)$}
& $(0.1,0.1)$
& 31.7 & \textbf{48.7} & 19.6
& 5204.6 & \textbf{5160.8} & 5236.5
& 1.05 & 1.03 & 1.41 \\
& & & $(0.2,0.2)$
& 0.4 & \textbf{77.6} & 22.0
& 5221.1 & \textbf{5160.9} & 5184.3
& 1.05 & 1.15 & 1.35 \\

& & \multirow{2}{*}{$(5,5)$}
& $(0.1,0.1)$
& 0.1 & \textbf{65.1} & 34.8
& 5396.2 & \textbf{5295.1} & 5324.9
& 1.05 & 1.04 & 1.25 \\
& & & $(0.2,0.2)$
& 0.0 & \textbf{80.6} & 19.4
& 5576.1 & \textbf{5248.0} & 5404.6
& 1.20 & 1.18 & 1.19 \\

\cmidrule(l){2-13}

& \multirow{8}{*}{$1000$}
& \multirow{2}{*}{$(2,2)$}
& $(0.1,0.1)$
& 2.0 & \textbf{97.9} & 0.1
& 48946.3 & \textbf{48900.6} & 48931.9
& 3.00 & 3.00 & 3.00 \\
& & & $(0.2,0.2)$
& 0.0 & \textbf{99.1} & 0.9
& 49377.2 & \textbf{49164.4} & 49189.0
& 3.00 & 3.00 & 3.00 \\

& & \multirow{2}{*}{$(2,5)$}
& $(0.1,0.1)$
& 0.0 & \textbf{99.6} & 0.4
& 50544.2 & \textbf{50108.8} & 50135.0
& 4.00 & 3.00 & 3.00 \\
& & & $(0.2,0.2)$
& 0.0 & \textbf{67.4} & 32.6
& 51977.9 & \textbf{51441.8} & 51447.0
& 4.00 & 3.00 & 3.00 \\

& & \multirow{2}{*}{$(5,2)$}
& $(0.1,0.1)$
& 0.0 & 38.3 & \textbf{61.7}
& 48641.0 & 48351.3 & \textbf{48337.1}
& 3.00 & 3.00 & 3.00 \\
& & & $(0.2,0.2)$
& 0.0 & 4.1 & \textbf{95.9}
& 48810.0 & 47870.7 & \textbf{47837.5}
& 4.19 & 3.00 & 3.00 \\

& & \multirow{2}{*}{$(5,5)$}
& $(0.1,0.1)$
& 0.0 & 0.0 & \textbf{100.0}
& 50237.5 & 49797.3 & \textbf{49567.8}
& 4.00 & 3.00 & 3.00 \\
& & & $(0.2,0.2)$
& 0.0 & 0.0 & \textbf{100.0}
& 51201.8 & 50630.3 & \textbf{50050.5}
& 4.01 & 3.01 & 3.00 \\

\cmidrule(l){2-13}

& \multirow{8}{*}{$10000$}
& \multirow{2}{*}{$(2,2)$}
& $(0.1,0.1)$
& 0.0 & 4.4 & \textbf{95.6}
& 479640.1 & 478751.8 & \textbf{478720.3}
& 3.01 & 3.00 & 3.00 \\
& & & $(0.2,0.2)$
& 0.0 & 0.0 & \textbf{100.0}
& 483073.4 & 481444.4 & \textbf{481344.3}
& 5.41 & 3.00 & 3.00 \\

& & \multirow{2}{*}{$(2,5)$}
& $(0.1,0.1)$
& 0.0 & 0.0 & \textbf{100.0}
& 492426.4 & 491034.1 & \textbf{490950.2}
& 4.01 & 3.00 & 3.00 \\
& & & $(0.2,0.2)$
& 0.0 & 0.0 & \textbf{100.0}
& 506074.6 & 504113.2 & \textbf{503779.1}
& 5.33 & 3.00 & 3.00 \\

& & \multirow{2}{*}{$(5,2)$}
& $(0.1,0.1)$
& 0.0 & 0.0 & \textbf{100.0}
& 475221.1 & 473321.8 & \textbf{472865.0}
& 6.06 & 3.00 & 3.00 \\
& & & $(0.2,0.2)$
& 0.0 & 0.0 & \textbf{100.0}
& 470230.1 & 468587.9 & \textbf{467791.8}
& 6.33 & 3.00 & 3.00 \\

& & \multirow{2}{*}{$(5,5)$}
& $(0.1,0.1)$
& 0.0 & 0.0 & \textbf{100.0}
& 488261.1 & 486681.8 & \textbf{485024.0}
& 6.48 & 5.64 & 3.00 \\
& & & $(0.2,0.2)$
& 0.0 & 0.0 & \textbf{100.0}
& 493901.9 & 492296.1 & \textbf{490104.9}
& 7.69 & 5.85 & 3.00 \\

\bottomrule
\end{tabular}%
\end{sidewaystable}

When the sample size increases to $n=1000$, the NM remains
preferred for $p=2$ when both covariance multipliers are closer to one, namely, $(\eta_{\mathrm I},\eta_{\mathrm O})=(0.5,2)$. 
For $p=10$, the DCNM is preferred when the inlier covariance is more strongly deflated, corresponding to $\eta_{\mathrm I}=0.2$. Its selection rates range from $61.7\%$ to $100\%$. 
The CN mixture is preferred in the four settings with
$\eta_{\mathrm I}=0.5$. For the largest sample size, $n=10000$, the DCNM is selected in almost every setting.

The estimated mixture orders provide a complementary view of the performance of the three model families. Because normal and CN components are less flexible than DCN components, NM and CNM may require several components to represent groups generated from DCN distributions. 
For $p=2$, the average number of components selected by NM increases from approximately $3.0$ at $n=100$ to as high as $6.89$ at $n=10000$, while for $p=10$ it reaches $7.69$. 
The corresponding values for CNM remain close to $3.00$ in most
settings, although at $n=10000$ they reach $4.23$ for $p=2$ and $5.64$ and $5.85$ for $p=10$. By contrast, the DCNM generally recovers the data-generating number of outer components, $K_{\mathrm{TRUE}}=3$, for moderate and large sample sizes.

%% file: Proofs.tex
\subsection{Proofs of the main propositions}
\label{supp.proofs}

\begin{proof}[Proof of Proposition~\ref{prop:DCN-moments}]
By the stochastic representation of the multivariate normal scale mixture,
\[
\bX-\bmu=\sqrt{W}\,\bSigma^{1/2}\bU,
\qquad \bU\sim\mathcal{N}_p(\bzero,\bI_p),
\]
where $\bU$ is independent of $W$. Since $W$ has finite support, all
expectations below are finite. Using $\E(\bU)=\bzero$ and independence gives
$\E(\bX)=\bmu$ and
\[
\Cov(\bX)=\E(W)\bSigma^{1/2}\E(\bU\bU^\top)\bSigma^{1/2}
=\nu_1\bSigma.
\]
Because $\bOmega=\nu_1\bSigma$,
\[
(\bX-\bmu)^\top\bOmega^{-1}(\bX-\bmu)
=\frac{W}{\nu_1}\bU^\top\bU.
\]
Consequently,
\[
\Kurt(\bX)=\frac{\E(W^2)}{\nu_1^2}
\E\{(\bU^\top\bU)^2\}.
\]
Since $\bU^\top\bU\sim\chi_p^2$ and
$\E\{(\chi_p^2)^2\}=p(p+2)$, the stated expression follows.
\end{proof}

\begin{proof}[Proof of Proposition~\ref{prop:DCN-identifiability}]
For $\btheta\in\bTheta$, the three component covariance matrices are
$\bOmega_{\mathrm I}=\eta_{\mathrm I}\bSigma$,
$\bOmega_{\mathrm R}=\bSigma$, and
$\bOmega_{\mathrm O}=\eta_{\mathrm O}\bSigma$. Since $\bSigma$ is positive
definite and $0<\eta_{\mathrm I}<1<\eta_{\mathrm O}$,
\[
\bOmega_{\mathrm I}\prec\bOmega_{\mathrm R}\prec\bOmega_{\mathrm O}.
\]
The identifiability of finite mixtures of multivariate Gaussian distributions
\citep{teicher1963identifiability,yakowitz1968identifiability} therefore
implies that the two three-component representations coincide up to a
permutation. The strict covariance ordering forces that permutation to
preserve the inlier, regular, and outlier labels. Hence
$\bSigma=\bSigma'$, and equality of the remaining covariance matrices gives
$\eta_{\mathrm I}=\eta_{\mathrm I}'$ and
$\eta_{\mathrm O}=\eta_{\mathrm O}'$. Equality of the means and mixing
proportions then gives $\bmu=\bmu'$, $\alpha_{\mathrm I}=\alpha_{\mathrm I}'$,
and $\alpha_{\mathrm O}=\alpha_{\mathrm O}'$. Thus
$\btheta=\btheta'$.
\end{proof}

\begin{proof}[Proof of Proposition~\ref{prop:DCNM-identifiability}]
Write each DCN component as a three-component Gaussian mixture by setting
$w_{kj}=\pi_k\alpha_{kj}$ and
$\bOmega_{kj}=\eta_{kj}\bSigma_k$. Gaussian-mixture identifiability
implies that the $3K$ Gaussian subcomponents coincide up to a permutation of
their labels. The separation condition prevents subcomponents belonging to
different outer components from having both the same mean and proportional
covariance matrices. Thus the three subcomponents associated with each outer
component are identified as a group. The ordering
$\bOmega_{k\mathrm I}\prec\bOmega_{k\mathrm R}\prec\bOmega_{k\mathrm O}$
identifies their inlier, regular, and outlier labels. After a relabeling
$k\mapsto\kappa(k)$, the component-specific means, covariance matrices, and
relative covariance multipliers coincide. Finally,
$\pi_{\kappa(k)}'\alpha_{\kappa(k)j}'=\pi_k\alpha_{kj}$; summing over $j$
gives $\pi_{\kappa(k)}'=\pi_k$, and hence
$\alpha_{\kappa(k)j}'=\alpha_{kj}$. This proves the claim.
\end{proof}

%% file: StandardErrors.tex
\subsection{Empirical information matrix for the DCN model}
\label{supp.standard-errors}

The empirical information matrix is computed from the free scalar parameter
vector
\[
\bpsi=\left(\alpha_{\mathrm I},\alpha_{\mathrm O},\bmu^\top,
\operatorname{vech}(\bSigma)^\top,\eta_{\mathrm I},\eta_{\mathrm O}\right)^\top.
\]
At convergence, let $\widehat{\nu}_{ij}$ denote the posterior probability
that observation $\bx_i$ belongs to component $j$. For a generic parameter
vector, define
\[
q_i(\btheta)=\sum_{j\in\mathcal J}\widehat{\nu}_{ij}
\left[\log\alpha_j-\frac p2\log(2\pi)-\frac p2\log\eta_j
-\frac12\log|\bSigma|-\frac{\delta_i(\bx_i,\bmu;\bSigma)}{2\eta_j}\right].
\]
The posterior probabilities are held fixed when the score contributions are
computed. With $\bG$ denoting the duplication matrix,
\[
\nabla_{\bpsi}q_i(\bpsi)=\left(
\frac{\partial q_i}{\partial\alpha_{\mathrm I}},
\frac{\partial q_i}{\partial\alpha_{\mathrm O}},
\left(\frac{\partial q_i}{\partial\bmu}\right)^\top,
\left(\frac{\partial q_i}{\partial\operatorname{vech}(\bSigma)}\right)^\top,
\frac{\partial q_i}{\partial\eta_{\mathrm I}},
\frac{\partial q_i}{\partial\eta_{\mathrm O}}\right)^\top,
\]
where
\[
\frac{\partial q_i}{\partial\alpha_{\mathrm I}}=
\frac{\widehat{\nu}_{i\mathrm I}}{\alpha_{\mathrm I}}-
\frac{\widehat{\nu}_{i\mathrm R}}{\alpha_{\mathrm R}},\qquad
\frac{\partial q_i}{\partial\alpha_{\mathrm O}}=
\frac{\widehat{\nu}_{i\mathrm O}}{\alpha_{\mathrm O}}-
\frac{\widehat{\nu}_{i\mathrm R}}{\alpha_{\mathrm R}},
\]
\begin{align*}
\frac{\partial q_i}{\partial\bmu}
&=\omega_i(\btheta)\bSigma^{-1}(\bx_i-\bmu),\\
\frac{\partial q_i}{\partial\operatorname{vech}(\bSigma)}
&=\frac12\bG^\top\operatorname{vec}\!\left\{
\omega_i(\btheta)\bSigma^{-1}(\bx_i-\bmu)(\bx_i-\bmu)^\top\bSigma^{-1}
-\bSigma^{-1}\right\}.
\end{align*}
with
$\omega_i(\btheta)=\widehat{\nu}_{i\mathrm I}/\eta_{\mathrm I}
+\widehat{\nu}_{i\mathrm R}+\widehat{\nu}_{i\mathrm O}/\eta_{\mathrm O}$.
For $j\in\{\mathrm I,\mathrm O\}$,
\[
\frac{\partial q_i}{\partial\eta_j}=
\frac{\widehat{\nu}_{ij}}{2\eta_j^2}
\left[\delta_i(\bx_i,\bmu;\bSigma)-p\eta_j\right].
\]
The empirical information matrix and the covariance approximation are
\[
\bI_{\mathrm e}(\widehat{\bpsi})=
\sum_{i=1}^n\nabla_{\bpsi}q_i(\widehat{\bpsi})
\nabla_{\bpsi}q_i(\widehat{\bpsi})^\top,
\qquad
\widehat{\operatorname{Cov}}(\widehat{\bpsi})=
\bI_{\mathrm e}(\widehat{\bpsi})^{-1},
\]
provided that the empirical information matrix is nonsingular. The estimated
standard error of $\widehat{\psi}_r$ is the square root of the $r$th diagonal
entry of this covariance approximation. The fixed multiplier
$\eta_{\mathrm R}=1$ has no associated standard error; the standard error of
$\alpha_{\mathrm R}$ can be obtained by the delta method.

%% file: DCN_p10_truth.tex
For the $p=10$ DCN simulations, the true location vector and baseline
covariance matrix are
\begin{equation*}
\fitwidth{$\displaystyle
\bmu=
\begin{pmatrix*}[r]
6.987\\
5.565\\
1.401\\
2.857\\
5.554\\
0.251\\
4.662\\
8.610\\
2.525\\
5.808
\end{pmatrix*}
\quad\text{and}\quad
\bSigma=
\begin{pmatrix*}[r]
1.233 & -0.253 & 0.274 & -0.333 & 0.409 & 0.004 & 0.098 & 0.393 & -0.376 & -0.082\\
-0.253 & 1.135 & -0.141 & -0.075 & -0.044 & 0.018 & -0.035 & -0.357 & -0.091 & 0.433\\
0.274 & -0.141 & 1.005 & -0.206 & 0.071 & -0.365 & 0.139 & 0.254 & -0.247 & -0.167\\
-0.333 & -0.075 & -0.206 & 1.224 & -0.234 & 0.146 & 0.134 & -0.168 & 0.150 & -0.141\\
0.409 & -0.044 & 0.071 & -0.234 & 1.492 & 0.019 & 0.264 & 0.073 & 0.234 & -0.078\\
0.004 & 0.018 & -0.365 & 0.146 & 0.019 & 1.238 & 0.325 & -0.203 & 0.172 & 0.294\\
0.098 & -0.035 & 0.139 & 0.134 & 0.264 & 0.325 & 1.928 & -0.176 & 0.379 & 0.607\\
0.393 & -0.357 & 0.254 & -0.168 & 0.073 & -0.203 & -0.176 & 1.196 & -0.167 & -0.215\\
-0.376 & -0.091 & -0.247 & 0.150 & 0.234 & 0.172 & 0.379 & -0.167 & 1.539 & 0.066\\
-0.082 & 0.433 & -0.167 & -0.141 & -0.078 & 0.294 & 0.607 & -0.215 & 0.066 & 1.650
\end{pmatrix*}.
$}
\end{equation*}

%% file: Table_model_comparison_supp.tex
\begin{sidewaystable}[!ht]
\centering
\caption{Detailed model comparison for the DCN simulations: selection
proportions (\%) and mean BIC values for the normal (N), contaminated normal
(CN), and DCN models.}
\label{tab:model_comparison_supp}
\scriptsize
\setlength{\tabcolsep}{1.8pt}
\renewcommand{\arraystretch}{1.0}
\setlength{\tabcolsep}{1.2pt}
\begin{tabular}{cc|l|cc|cc|cc|cc}
\toprule
\multirow{3}{*}{$p$} & \multirow{3}{*}{$n$} &
\multirow{3}{*}{Metric} &
\multicolumn{8}{c}{$(\eta_{\mathrm I}^{\ast},\eta_{\mathrm O})$} \\
\cline{4-11}
& & &
\multicolumn{2}{c|}{$(0.5,2)$} &
\multicolumn{2}{c|}{$(0.5,5)$} &
\multicolumn{2}{c|}{$(0.2,2)$} &
\multicolumn{2}{c}{$(0.2,5)$} \\
\cline{4-11}
& & &
$\alpha_{\mathrm I}=\alpha_{\mathrm O}{=}0.1$ & $\alpha_{\mathrm I}=\alpha_{\mathrm O}{=}0.2$ &
$\alpha_{\mathrm I}=\alpha_{\mathrm O}{=}0.1$ & $\alpha_{\mathrm I}=\alpha_{\mathrm O}{=}0.2$ &
$\alpha_{\mathrm I}=\alpha_{\mathrm O}{=}0.1$ & $\alpha_{\mathrm I}=\alpha_{\mathrm O}{=}0.2$ &
$\alpha_{\mathrm I}=\alpha_{\mathrm O}{=}0.1$ & $\alpha_{\mathrm I}=\alpha_{\mathrm O}{=}0.2$ \\
\midrule
\multirow{18}{*}{2} & \multirow{6}{*}{100}
& N (\%) & 95.6 & 88.8 & 37.3 & 9.7 & 91.6 & 57.6 & 27.5 & 2.3 \\
& & CN (\%) & 4.4 & 10.9 & 62.2 & 90.1 & 8.3 & 41.7 & 70.9 & 92.8 \\
& & DCN (\%) & 0 & 0.3 & 0.5 & 0.2 & 0.1 & 0.7 & 1.6 & 4.9 \\
& & BIC (N) & 529.7 & 537.6 & 576.2 & 620.8 & 521.7 & 525.0 & 571.4 & 611.7 \\
& & BIC (CN) & 537.0 & 543.2 & 569.8 & 604.8 & 527.7 & 525.5 & 562.9 & 587.4 \\
\bottomrule
\end{tabular}
\end{sidewaystable}

%% file: Table_icl_supp.tex
\begin{sidewaystable}[!ht]
\centering
\setlength{\tabcolsep}{2.5pt}
\renewcommand{\arraystretch}{0.85}
\caption{Percentages of BIC-based selections of the number of DCN components over $1000$ replications for $p=2$ and $p=10$. 
The data-generating model has $K_{\mathrm{TRUE}}=3$ components, and the columns corresponding to $K=3$ are shown in bold. 
}
\label{tab:icl_supp}

\begin{tabular}{rccrrrrcrrrr}
\toprule
 & & & \multicolumn{4}{c}{$p=2$} & &
\multicolumn{4}{c}{$p=10$} \\
\cmidrule(lr){4-7} \cmidrule(lr){9-12}
$n$ & $(\eta_{\mathrm I}^{\ast},\eta_{\mathrm O})$
& $(\alpha_{\mathrm I},\alpha_{\mathrm O})$
& $K=1$ & $K=2$ & $K=3$ & $K=4$
& & $K=1$ & $K=2$ & $K=3$ & $K=4$ \\
\midrule

\multirow{8}{*}{100}
& \multirow{2}{*}{$(2,2)$}
& $(0.1,0.1)$
& 0.1 & 3.7 & \textbf{95.9} & 0.3
& & 87.5 & 1.8 & \textbf{3.7} & 7.0 \\
& & $(0.2,0.2)$
& 0.1 & 3.9 & \textbf{95.7} & 0.2
& & 88.8 & 1.0 & \textbf{4.0} & 6.3 \\

& \multirow{2}{*}{$(2,5)$}
& $(0.1,0.1)$
& 0.6 & 8.8 & \textbf{90.1} & 0.4
& & 89.8 & 0.9 & \textbf{2.7} & 6.5 \\
& & $(0.2,0.2)$
& 2.3 & 12.1 & \textbf{84.3} & 1.3
& & 88.6 & 0.6 & \textbf{3.4} & 7.4 \\

& \multirow{2}{*}{$(5,2)$}
& $(0.1,0.1)$
& 0.0 & 2.1 & \textbf{97.3} & 0.6
& & 83.1 & 2.5 & \textbf{5.3} & 9.1 \\
& & $(0.2,0.2)$
& 0.0 & 1.1 & \textbf{98.9} & 0.0
& & 81.2 & 8.7 & \textbf{1.8} & 8.3 \\

& \multirow{2}{*}{$(5,5)$}
& $(0.1,0.1)$
& 0.5 & 5.4 & \textbf{93.6} & 0.5
& & 80.7 & 3.8 & \textbf{6.1} & 9.5 \\
& & $(0.2,0.2)$
& 0.5 & 6.2 & \textbf{92.2} & 1.1
& & 79.2 & 7.1 & \textbf{2.4} & 11.4 \\

\midrule

\multirow{8}{*}{$1000$}
& \multirow{2}{*}{$(2,2)$}
& $(0.1,0.1)$
& 0.0 & 0.0 & \textbf{100.0} & 0.0
& & 0.0 & 0.0 & \textbf{99.6} & 0.4 \\
& & $(0.2,0.2)$
& 0.0 & 0.0 & \textbf{100.0} & 0.0
& & 0.0 & 0.0 & \textbf{100.0} & 0.0 \\

& \multirow{2}{*}{$(2,5)$}
& $(0.1,0.1)$
& 0.0 & 0.0 & \textbf{100.0} & 0.0
& & 0.0 & 0.0 & \textbf{99.7} & 0.3 \\
& & $(0.2,0.2)$
& 0.0 & 0.0 & \textbf{100.0} & 0.0
& & 0.0 & 0.0 & \textbf{99.9} & 0.1 \\

& \multirow{2}{*}{$(5,2)$}
& $(0.1,0.1)$
& 0.0 & 0.0 & \textbf{100.0} & 0.0
& & 0.0 & 0.0 & \textbf{99.7} & 0.3 \\
& & $(0.2,0.2)$
& 0.0 & 0.0 & \textbf{100.0} & 0.0
& & 0.0 & 0.0 & \textbf{99.8} & 0.2 \\

& \multirow{2}{*}{$(5,5)$}
& $(0.1,0.1)$
& 0.0 & 0.0 & \textbf{100.0} & 0.0
& & 0.0 & 0.0 & \textbf{99.7} & 0.3 \\
& & $(0.2,0.2)$
& 0.0 & 0.0 & \textbf{100.0} & 0.0
& & 0.0 & 0.0 & \textbf{99.5} & 0.5 \\

\midrule

\multirow{8}{*}{$10000$}
& \multirow{2}{*}{$(2,2)$}
& $(0.1,0.1)$
& 0.0 & 0.0 & \textbf{100.0} & 0.0
& & 0.0 & 0.0 & \textbf{100.0} & 0.0 \\
& & $(0.2,0.2)$
& 0.0 & 0.0 & \textbf{100.0} & 0.0
& & 0.0 & 0.0 & \textbf{100.0} & 0.0 \\

& \multirow{2}{*}{$(2,5)$}
& $(0.1,0.1)$
& 0.0 & 0.0 & \textbf{100.0} & 0.0
& & 0.0 & 0.0 & \textbf{100.0} & 0.0 \\
& & $(0.2,0.2)$
& 0.0 & 0.0 & \textbf{100.0} & 0.0
& & 0.0 & 0.0 & \textbf{100.0} & 0.0 \\

& \multirow{2}{*}{$(5,2)$}
& $(0.1,0.1)$
& 0.0 & 0.0 & \textbf{100.0} & 0.0
& & 0.0 & 0.0 & \textbf{100.0} & 0.0 \\
& & $(0.2,0.2)$
& 0.0 & 0.0 & \textbf{100.0} & 0.0
& & 0.0 & 0.0 & \textbf{100.0} & 0.0 \\

& \multirow{2}{*}{$(5,5)$}
& $(0.1,0.1)$
& 0.0 & 0.0 & \textbf{100.0} & 0.0
& & 0.0 & 0.0 & \textbf{100.0} & 0.0 \\
& & $(0.2,0.2)$
& 0.0 & 0.0 & \textbf{100.0} & 0.0
& & 0.0 & 0.0 & \textbf{100.0} & 0.0 \\

\bottomrule
\end{tabular}
\end{sidewaystable}

%% file: References.bib
@book{ritter2015robust,
  author    = {Ritter, Gerhard},
  title     = {Robust Cluster Analysis and Variable Selection},
  series    = {Chapman \& Hall/CRC Monographs on Statistics \& Applied Probability},
  volume    = {137},
  publisher = {CRC Press},
  year      = {2015}
}

@article{punzo2026modelling,
  author  = {Punzo, Antonio and Bekker, Andri{\"e}tte and
             Otto, Arnoldus F. and Nagar, Priyanka and Tortora, Cristina},
  title   = {Modelling and detecting mild and gross anomalies in circular data
             via double-contaminated models},
  journal = {arXiv preprint arXiv:2606.29524},
  year    = {2026},
  url     = {https://arxiv.org/abs/2606.29524}
}

@article{punzo2017robust,
  author  = {Punzo, Antonio and McNicholas, Paul D.},
  title   = {Robust Clustering in Regression Analysis via the Contaminated {G}aussian Cluster-Weighted Model},
  journal = {Journal of Classification},
  volume  = {34},
  number  = {2},
  pages   = {249--293},
  year    = {2017},
}

@article{biernacki2014stable,
  author  = {Biernacki, Christophe and Lourme, Alexandre},
  title   = {Stable and Visualizable {G}aussian Parsimonious Clustering Models},
  journal = {Statistics and Computing},
  volume  = {24},
  number  = {6},
  pages   = {953--969},
  year    = {2014},
}

@article{punzo2016hmm,
  author  = {Punzo, Antonio and Maruotti, Antonello},
  title   = {Clustering Multivariate Longitudinal Observations: The Contaminated {G}aussian Hidden {M}arkov Model},
  journal = {Journal of Computational and Graphical Statistics},
  volume  = {25},
  number  = {4},
  pages   = {1097--1116},
  year    = {2016},
}

@article{mcnicholas2008,
  author  = {McNicholas, Paul D. and Murphy, Thomas B.},
  title   = {Parsimonious {G}aussian Mixture Models},
  journal = {Statistics and Computing},
  volume  = {18},
  number  = {3},
  pages   = {285--296},
  year    = {2008},
}

@article{banfield1993,
  author  = {Banfield, Jeffrey D. and Raftery, Adrian E.},
  title   = {Model-Based {G}aussian and Non-{G}aussian Clustering},
  journal = {Biometrics},
  volume  = {49},
  number  = {3},
  pages   = {803--821},
  year    = {1993},
}

@article{Cele:Gova:Gaus:1995,
  author  = {Celeux, Gilles and Govaert, Gérard},
  title   = {{G}aussian Parsimonious Clustering Models},
  journal = {Pattern Recognition},
  volume  = {28},
  number  = {5},
  pages   = {781--793},
  year    = {1995},
}

@article{maruotti2017timevarying,
  author  = {Maruotti, Antonello and Punzo, Antonio},
  title   = {Model-based time-varying clustering of multivariate longitudinal data with covariates and outliers},
  journal = {Computational Statistics \& Data Analysis},
  volume  = {113},
  pages   = {475--496},
  year    = {2017},
}

@article{mazza2020mixtures,
  author  = {Mazza, Angelo and Punzo, Antonio},
  title   = {Mixtures of multivariate contaminated normal regression models},
  journal = {Statistical Papers},
  volume  = {61},
  pages   = {787--822},
  year    = {2020},
}

@article{punzo2021hmrm,
  author  = {Punzo, Antonio and Ingrassia, Salvatore and Maruotti, Antonello},
  title   = {Multivariate hidden {M}arkov regression models: Random covariates and heavy-tailed distributions},
  journal = {Statistical Papers},
  volume  = {62},
  pages   = {1519--1555},
  year    = {2021},
}

@Manual{quantmod,
  title  = {quantmod: Quantitative Financial Modelling Framework},
  author = {Jeffrey A. Ryan and Joshua M. Ulrich},
  year   = {2026},
  note   = {R package version 0.4.29},
  url    = {https://CRAN.R-project.org/package=quantmod}
}

@article{punzo2018contaminatedmixt,
  author  = {Punzo, Antonio and Mazza, Angelo and McNicholas, Paul D.},
  title   = {ContaminatedMixt: An {R} Package for Fitting Parsimonious Mixtures of Multivariate Contaminated Normal Distributions},
  journal = {Journal of Statistical Software},
  volume  = {85},
  pages   = {1--25},
  year    = {2018},
}

@article{Scrucca2016,
  author  = {Scrucca, Luca and Fop, Michael and Murphy, T. Brendan
             and Raftery, Adrian E.},
  title   = {{mclust} 5: Clustering, Classification and Density
             Estimation Using {G}aussian Finite Mixture Models},
  journal = {The R Journal},
  year    = {2016},
  volume  = {8},
  number  = {1},
  pages   = {289--317},
  url     = {https://journal.r-project.org/articles/RJ-2016-021/}
}

@book{Scrucca2023,
  author    = {Scrucca, Luca and Fraley, Chris and Murphy, T. Brendan
               and Raftery, Adrian E.},
  title     = {Model-Based Clustering, Classification, and Density
               Estimation Using {mclust} in {R}},
  publisher = {Chapman and Hall/CRC},
  year      = {2023},
  isbn      = {978-1032234953},
  url       = {https://mclust-org.github.io/book/}
}

@Manual{RCoreTeam,
  title        = {R: A Language and Environment for Statistical Computing},
  author       = {{R Core Team}},
  organization = {R Foundation for Statistical Computing},
  address      = {Vienna, Austria},
  year         = {2024},
  url          = {https://www.R-project.org/}
}

@book{farcomeni2015robust,
  author    = {Farcomeni, Alessio and Greco, Luca},
  title     = {Robust Methods for Data Reduction},
  publisher = {CRC Press},
  address   = {Boca Raton},
  year      = {2015}
}

@article{farcomeni2020robust,
  author  = {Farcomeni, Alessio and Punzo, Antonio},
  title   = {Robust model-based clustering with mild and gross outliers},
  journal = {TEST},
  year    = {2020},
  volume  = {29},
  number  = {4},
  pages   = {989--1007},
}

@article{akkaya2005robust,
  author  = {Akkaya, Ay{\c{s}}en D. and Tiku, Moti L.},
  title   = {Robust estimation and hypothesis testing under short-tailedness and inliers},
  journal = {TEST},
  volume  = {14},
  number  = {1},
  pages   = {129--150},
  year    = {2005},
}

@article{akkaya2008short,
  author  = {Akkaya, Ay{\c{s}}en D. and Tiku, Moti L.},
  title   = {Short-tailed distributions and inliers},
  journal = {TEST},
  volume  = {17},
  number  = {2},
  pages   = {282--296},
  year    = {2008},
}

@incollection{falkenhagen2019likelihood,
  author    = {Falkenhagen, Undine and K{\"o}ssler, Wolfgang and Lenz, Hans-Joachim},
  title     = {A likelihood ratio test for inlier detection},
  booktitle = {Stochastic Models, Statistics and Their Applications},
  series    = {Springer Proceedings in Mathematics \& Statistics},
  volume    = {294},
  pages     = {351--359},
  publisher = {Springer},
  year      = {2019},
}

@article{andrews2012model,
  author  = {Andrews, Jeffrey L. and McNicholas, Paul D.},
  title   = {Model-based clustering, classification, and discriminant analysis via mixtures of multivariate $t$-distributions},
  journal = {Statistics and Computing},
  volume  = {22},
  number  = {5},
  pages   = {1021--1029},
  year    = {2012},
}

@article{li2005clustering,
  author  = {Li, Jia},
  title   = {Clustering Based on a Multi-layer Mixture Model},
  journal = {Journal of Computational and Graphical Statistics},
  volume  = {14},
  number  = {3},
  pages   = {547--568},
  year    = {2005},
}

@article{dizio2007mixture,
  author  = {Di Zio, Marco and Guarnera, Ugo and Rocci, Roberto},
  title   = {A mixture of mixture models for a classification problem: The unity measure error},
  journal = {Computational Statistics \& Data Analysis},
  volume  = {51},
  number  = {5},
  pages   = {2573--2585},
  year    = {2007},
}

@article{baudry2010combining,
  author  = {Baudry, Jean-Patrick and Raftery, Adrian E. and Celeux, Gilles
            and Lo, Kenneth and Gottardo, Rapha{\"e}l},
  title   = {Combining mixture components for clustering},
  journal = {Journal of Computational and Graphical Statistics},
  volume  = {19},
  number  = {2},
  pages   = {332--353},
  year    = {2010},
}

@article{punzo2016parsimonious,
  author  = {Punzo, Antonio and McNicholas, Paul D.},
  title   = {Parsimonious Mixtures of Multivariate Contaminated Normal Distributions},
  journal = {Biometrical Journal},
  volume  = {58},
  number  = {6},
  pages   = {1506--1537},
  year    = {2016},
}

@article{punzo2021multiple,
  author  = {Punzo, Antonio and Tortora, Cristina},
  title   = {Multiple scaled contaminated normal distribution and its application in clustering},
  journal = {Statistical Modelling},
  volume  = {21},
  number  = {4},
  pages   = {332--358},
  year    = {2021},
}

@book{mclachlan2000finite,
  author    = {McLachlan, Geoffrey J. and Peel, David},
  title     = {Finite Mixture Models},
  publisher = {John Wiley \& Sons},
  address   = {New York},
  year      = {2000},
  series    = {Wiley Series in Probability and Statistics},
}

@article{efron1978broad,
  author  = {Efron, Bradley and Olshen, Richard A.},
  title   = {How Broad Is the Class of Normal Scale Mixtures?},
  journal = {The Annals of Statistics},
  volume  = {6},
  number  = {5},
  pages   = {1159--1164},
  year    = {1978},
}

@incollection{lee2019scalemixture,
  author    = {Lee, Sik-Yum and McLachlan, Geoffrey J.},
  title     = {Scale Mixture Distribution},
  booktitle = {Wiley StatsRef: Statistics Reference Online},
  year      = {2019},
}

@article{mardia1970measures,
  author  = {Mardia, K. V.},
  title   = {Measures of Multivariate Skewness and Kurtosis with Applications},
  journal = {Biometrika},
  volume  = {57},
  number  = {3},
  pages   = {519--530},
  year    = {1970},
}

@article{punzobagnato2022mss,
  author  = {Punzo, Antonio and Bagnato, Luca},
  title   = {Multiple Scaled Symmetric Distributions in Allometric Studies},
  journal = {The International Journal of Biostatistics},
  volume  = {18},
  number  = {1},
  pages   = {219--242},
  year    = {2022},
}

@article{punzobagnato2022dsnm,
  author  = {Punzo, Antonio and Bagnato, Luca},
  title   = {Dimension-Wise Scaled Normal Mixtures with Application to Finance and Biometry},
  journal = {Journal of Multivariate Analysis},
  volume  = {191},
  pages   = {105020},
  year    = {2022},
}

@article{teicher1963identifiability,
  author  = {Teicher, Henry},
  title   = {Identifiability of Finite Mixtures},
  journal = {The Annals of Mathematical Statistics},
  volume  = {34},
  number  = {4},
  pages   = {1265--1269},
  year    = {1963},
}

@article{yakowitz1968identifiability,
  author  = {Yakowitz, Sidney J. and Spragins, John D.},
  title   = {On the Identifiability of Finite Mixtures},
  journal = {The Annals of Mathematical Statistics},
  volume  = {39},
  number  = {1},
  pages   = {209--214},
  year    = {1968},
}

@article{meng1993maximum,
  author  = {Meng, Xiao-Li and Rubin, Donald B.},
  title   = {Maximum Likelihood Estimation via the {ECM} Algorithm: A General Framework},
  journal = {Biometrika},
  volume  = {80},
  number  = {2},
  pages   = {267--278},
  year    = {1993},
}

@article{wu1983convergence,
  author  = {Wu, C. F. Jeff},
  title   = {On the Convergence Properties of the {EM} Algorithm},
  journal = {The Annals of Statistics},
  volume  = {11},
  number  = {1},
  pages   = {95--103},
  year    = {1983},
}

@article{hubertandarabie85,
  author  = {Hubert, Lawrence and Arabie, Phipps},
  title   = {Comparing Partitions},
  journal = {Journal of Classification},
  volume  = {2},
  number  = {1},
  pages   = {193--218},
  year    = {1985},
}

@article{punzo2020high,
  title={High-dimensional unsupervised classification via parsimonious contaminated mixtures},
  author={Punzo, Antonio and Blostein, Martin and McNicholas, Paul D},
  journal={Pattern Recognition},
  volume={98},
  pages={107031},
  year={2020},
  publisher={Elsevier}
}

@article{fraley2002model,
  author  = {Fraley, Chris and Raftery, Adrian E.},
  title   = {Model-Based Clustering, Discriminant Analysis, and Density Estimation},
  journal = {Journal of the American Statistical Association},
  volume  = {97},
  number  = {458},
  pages   = {611--631},
  year    = {2002},
}

@article{schwarz1978estimating,
  author  = {Schwarz, Gideon},
  title   = {Estimating the Dimension of a Model},
  journal = {The Annals of Statistics},
  volume  = {6},
  number  = {2},
  pages   = {461--464},
  year    = {1978},
}

@article{dempster1977maximum,
  author  = {Dempster, A. P. and Laird, N. M. and Rubin, D. B.},
  title   = {Maximum Likelihood from Incomplete Data via the {EM} Algorithm},
  journal = {Journal of the Royal Statistical Society: Series B},
  volume  = {39},
  number  = {1},
  pages   = {1--38},
  year    = {1977}
}

@incollection{tukey1960survey,
  author    = {Tukey, John W.},
  title     = {A survey of sampling from contaminated distributions},
  booktitle = {Contributions to Probability and Statistics: Essays in Honor of Harold Hotelling},
  editor    = {Olkin, Ingram and Ghurye, S. G. and Hoeffding, Wassily and Madow, William and Mann, Henry B.},
  pages     = {448--485},
  publisher = {Stanford University Press},
  address   = {Stanford, CA},
  year      = {1960}
}

@article{bekaert2014,
  title={The {VIX}, the variance premium and stock market volatility},
  author={Bekaert, Geert and Hoerova, Marie},
  journal={Journal of Econometrics},
  volume={183},
  number={2},
  pages={181--192},
  year={2014},
  publisher={Elsevier}
}
